\pdfoutput=1

\PassOptionsToPackage{dvipsnames}{xcolor}
\PassOptionsToPackage{breaklinks,colorlinks,citecolor=blue,urlcolor=blue}{hyperref}

\documentclass[apj,twocolumn]{openjournal}
\usepackage{amsmath}
\usepackage{booktabs}
\usepackage{multirow}
\usepackage{color}
\usepackage{soul}
\usepackage{orcidlink}

\usepackage[dvipsnames]{xcolor} %

\usepackage[breaklinks,colorlinks,citecolor=blue,urlcolor=blue]{hyperref}

\defcitealias{Shen2018}{S18}

\renewcommand{\arraystretch}{1.2}  
\usepackage{listings}
\usepackage{color}
\definecolor{dkgreen}{rgb}{0,0.6,0}
\definecolor{gray}{rgb}{0.5,0.5,0.5}
\definecolor{mauve}{rgb}{0.58,0,0.82}
\definecolor{golden}{rgb}{0.86,0.65,0.01}
\begin{document}

\title{OpenWD: An open-source code for white dwarf atmospheres and model spectra}

\author{Kareem El-Badry$^{1}$\orcidlink{0000-0002-6871-1752},
Cheyanne Shariat$^{1}$\orcidlink{0000-0003-1247-9349},
Geoffrey Mo$^{1,2}$\orcidlink{0000-0001-6331-112X},
Lisa Blomberg$^{1}$\orcidlink{0009-0004-4475-2121},
Natsuko Yamaguchi$^{1}$\orcidlink{0000-0001-6970-1014},
Joe Smith$^{1}$\orcidlink{0009-0008-3226-6205},
Baybars K\"ulebi$^{3,4}$\orcidlink{0000-0002-2291-057X},
and Nicole Allard$^{5,6}$\orcidlink{0000-0001-6220-6221}\vspace{5pt}}

\affiliation{$^{1}$Department of Astronomy, California Institute of Technology, 1216 E. California Blvd., Pasadena, CA 91125, USA\\
$^{2}$The Observatories of the Carnegie Institution for Science, 813 Santa Barbara St., Pasadena, CA 91101, USA\\
$^{3}$Barcelona Supercomputing Center (BSC-CNS), Pla\c{c}a Eusebi G\"uell 1--3, 08034 Barcelona, Spain\\
$^{4}$Galtea AI, Barcelona, Spain\\
$^{5}$LIRA, Observatoire de Paris, Universit\'e PSL, Sorbonne Universit\'e, CNRS, 61 Avenue de l'Observatoire, 75014 Paris, France\\
$^{6}$Institut d'Astrophysique de Paris, UMR 7095, CNRS, Universit\'e Paris VI, 98bis Boulevard Arago, 75014 Paris, France}
\email{Corresponding author: kelbadry@caltech.edu}

\begin{abstract}
White dwarf (WD) atmosphere models underpin essentially all observational study of WDs. Several codes for calculating WD atmospheres and synthetic spectra currently exist, but they are specialized to particular spectral types and, in nearly all cases, are not publicly available. We present \textsc{OpenWD}, a modular, open-source code for calculating WD model atmospheres and synthetic spectra for almost any type of WD. \textsc{OpenWD} uses a shared numerical framework and iterative solver to obtain a self-consistent atmospheric structure in hydrostatic, radiative--convective, and (where needed) statistical equilibrium. Most modules assume local thermodynamic equilibrium (LTE), in which the ionization and excitation of each species follow from the local temperature and density; in the hottest atmospheres, \textsc{OpenWD} instead solves for them in non-LTE (NLTE). Modules for individual spectral types provide opacities, line lists, and model atoms appropriate for different composition and temperature regimes. \textsc{OpenWD} currently supports hydrogen-, helium-, metal-polluted, hot NLTE, metal-dominated, carbon-rich, and magnetic atmospheres, with test problems for DA, DB, DAB/DBA, DZ/DAZ/DBZ, DO/DAO, PG~1159, D6, warm and hot DQ, sdB, and DAH stars. We test these modules against published model grids and observed spectra of about 55 stars. \textsc{OpenWD} generally reproduces the reference models and observed spectra well, while also exposing regimes where uncertainties in line broadening, dense-matter physics, atomic data, convection, and NLTE treatments remain important. The largest discrepancies are in the Balmer line cores of cool DAs without 3D corrections, the strongest metal lines of cool DZs, and magnetic WDs with fields above $\sim$100\,MG. We release grids of model atmospheres and synthetic spectra, including DA, DB, and sdB grids; additional grids can be calculated with the public code. We hope \textsc{OpenWD} will become a community resource that grows as it is applied to new problems.

\keywords{white dwarfs  -- stars: atmospheres -- radiative transfer -- methods: numerical}

\end{abstract}

\maketitle

\section{Introduction}
\label{sec:intro}
White dwarfs (WDs) are the compact remnants left by the evolution of the great majority of stars.\footnote{Approximately 97\% of stars end their lives as WDs, a fact pointed out by approximately 97\% of papers about WDs.} A typical WD packs a mass of $\sim 0.6\,M_\odot$ within a radius comparable to that of Earth and has an interior supported primarily by electron degeneracy pressure. Lacking a sustained energy source, it gradually cools and fades as it radiates its stored thermal energy. Because WDs cool in a predictable way, their population demographics encode a record of stellar and Galactic history. They are also valuable probes of stellar evolution and laboratories for matter under conditions inaccessible on Earth \citep[e.g.][]{Fontaine2001,Althaus2010}.

All the observationally accessible information about a WD's physical properties is transmitted to us through its atmosphere. 
The spectrum formed in the atmosphere encodes the temperature, surface gravity, chemical composition, surface magnetic field, and projected rotation velocity in absorption and emission lines. When combined with evolutionary models, these quantities also constrain the WD's mass, radius, distance, age, accretion rate, evolutionary state, and interior structure \citep[e.g.][]{Koester2010,JuraYoung2014,Ferrario2015}. Inferring physical quantities from a WD spectrum requires a model for the thermodynamic structure and emergent radiation produced for a proposed set of stellar parameters.

A WD is an austere object, but not a simple one. High surface gravity in WDs drives rapid gravitational settling, usually producing an atmosphere dominated by hydrogen or helium. Processes including convective mixing, accretion, radiative levitation, and winds can complicate this picture and change the appearance of a WD's spectrum \citep[e.g.][]{Bedard2024}.  The resulting spectral taxonomy of WDs is complex, reflecting both different physical properties and evolutionary states \citep{Sion1983,Wesemael1993}: DA stars show hydrogen lines; DB and DO stars show neutral and ionized helium lines, respectively; DQ stars show atomic or molecular carbon; DZ stars show other metals; and DC stars show no strong optical features.\footnote{D stands for degenerate.} Concatenated spectral classifications describe mixed properties, as in DAB, DBA, and DAO stars. Rarer spectroscopic classes, such as PG~1159 and LP 40-365 stars, bear the name of the prototypical object \citep{WernerHerwig2006, Raddi2019}; ``D6'' stars are named after a proposed model for their formation \citep{Shen2018b, Shen2018}.\footnote{``Dynamically driven double-degenerate double-detonation.'' Only one of the six Ds stands for degenerate.} Several of these spectral classes have metal-dominated atmospheres and spectra that scarcely resemble those of ordinary DAs and DBs. Because the composition and ionization state of a WD change over time, WDs can change between spectral classes, sometimes several times, as they evolve.

The observational diversity of WD spectra has historically divided WD atmosphere calculations among several specialized codes and research groups. Models for ``normal'' DA and DB WDs have been developed and refined over several decades \citep[e.g.][]{BergeronSafferLiebert1992,Beauchamp1999,Tremblay2009,Koester2010,Bergeron2011,Tremblay2011,KoesterKepler2015}. Extensions to cool WDs, whose dense atmospheres require molecular and collision-induced opacities and non-ideal physics, have been developed in parallel \citep[e.g.][]{BergeronRuizLeggett1997,KowalskiSaumon2006,Blouin2018DZ,Blouin2019IV,Saumon2022}, as have models for carbon-rich DQs \citep{Dufour2005,Dufour2007,Dufour2008,KoesterKepler2019DQ,Kilic2024DAQ} and metal-polluted DZs \citep{ZeidlerKT1986,KoesterWolff2000,Dufour2007,Koester2010,Blouin2018DZ}. %
Hot DO and PG~1159 stars have generally been analyzed with dedicated NLTE codes and large model atoms \citep{HubenyLanz1995,Werner2003TMAP,WernerHerwig2006}, while magnetic WDs, which require polarized radiative transfer and field-dependent atomic data, are modeled separately again \citep{Euchner2002,Ferrario2015}.

There are sound physical reasons for this specialization: the physics that must be included and the approximations that are appropriate for a cool, convective DA are quite different from those required for a $10^5\,$K PG~1159 star or a strongly magnetic DAH. Nevertheless, specialization has resulted in different interfaces, conventions, atomic data, and numerical assumptions being used for problems that share a substantial common foundation, and it has made it difficult to analyze homogeneously the heterogeneous sets of WD spectra now mass-produced by wide-field surveys.

At the time of writing, several grids of DA and DB/DBA model atmospheres and spectra are publicly available \citep[e.g.][]{Koester2010,Tremblay2011,Bergeron2011, Cukanovaite2021}, as are open-source packages that interpolate precomputed WD grids \citep[e.g.][]{Chandra2020,Lam2022,Munday2024, BadenasAgusti2024}. To our knowledge, however, there is no publicly available code that calculates WD atmospheres and synthetic spectra from scratch.\footnote{Here, ``from scratch'' means from atomic data, equations of state, and line-profile tables, most of which were themselves calculated by others.} Several general-purpose stellar atmosphere and spectrum-synthesis codes are also publicly available \citep[e.g.][]{Kurucz1970,HubenyLanz2017,Wheeler2023, Ting2026, Kochukhov2026}, but none of these is well suited for the dense, high-gravity conditions present in the atmospheres of most WDs. While such codes have occasionally been adapted for specific classes of WDs \citep[e.g.][]{Bohlin2020}, none is currently suitable as a unified WD code, because the physics required to predict realistic WD spectra changes substantially with effective temperature and composition.

A grid of pre-calculated models is useful when its tabulated assumptions match the problem at hand, but it cannot admit a new species or opacity or aid a user beyond its boundaries. For such cases, a researcher must usually either accept the fixed choices of an available grid or seek a collaboration with one of the few groups maintaining a private atmosphere code. This arrangement has produced many useful results, but it restricts independent verification and makes methodological experimentation needlessly difficult. A paper may describe the governing equations and principal opacity sources, yet consequential details remain in the implementation. In the course of this work, we realized that the vast majority of papers describing WD spectral modeling do not provide enough details to be reproducible based on publicly available data. For example, {\it dozens} of papers published in the last decade include a statement to the effect of ``we use the latest version of the \citet{Koester2010} atmosphere code''. Since that code is actively developed, and in any case was only described in broad strokes in 2010, it is not practical for a reader to determine what physical assumptions, atomic data, or numerical methods were used to generate the models. Nor is it generally possible to reproduce the calculations independently. 

These limitations are understandable consequences of how atmosphere codes have been developed! Such codes are complex, often developed over decades, and are maintained by groups without dedicated support for software writing or long-term maintenance. Moreover, efforts {\it have} been made to document the relevant physics and distribute model products,\footnote{e.g. see the \href{https://uni-tuebingen.de/de/41621}{T\"ubingen}, \href{https://warwick.ac.uk/fac/sci/physics/research/astro/people/tremblay/modelgrids/}{Warwick}, and \href{https://www.astro.umontreal.ca/~bergeron/CoolingModels/}{Montreal} model pages.} and publicly available WD model grids are often accompanied by summaries of the adopted physics and input data. Indeed, the code introduced here could not have been constructed without the detailed descriptions, atomic data, and benchmark calculations in the literature. The main difficulty is not that the necessary information was never documented, but that after decades of development, the documentation is distributed across many papers, conference proceedings, and out-of-date or defunct webpages. Reconstructing which assumptions and input data underly a particular model is thus difficult.

This leads us to \textsc{OpenWD}, an open-source atmosphere and spectrum-synthesis code intended to make WD spectral models scrutable\footnote{Scrutable: capable of being understood through study (consider the inverse).} and reproducible. While it is not possible to apply the same physical approximations to every WD, it is useful to provide a modular numerical framework in which the relevant physics and approximations can be selected explicitly. Shared components solve the equation of state, hydrostatic structure, radiative transfer, and energy balance, while spectral-type modules add the species, line profiles, NLTE model atoms, and other physics required for a particular regime.  The code is callable from Python, with some components implemented in C, and each module includes example calculations and comparisons with published grids or observed spectra. This paper develops and tests modules for hydrogen-, helium-, mixed, metal-polluted, hot NLTE, metal-dominated, carbon-rich, and magnetic atmospheres, including DA, DB, DAB, DZ, DO, DAO, PG~1159, D6, hot DQ, sdB, and DAH test problems. We anticipate that future work will develop additional test problems. \textsc{OpenWD} is inspired in part by the MESA code \citep[Modules for Experiments in Stellar Physics;][]{Paxton2011, Paxton2013, Paxton2015, Paxton2018, Paxton2019, Jermyn2023}, which revolutionized stellar and binary evolution modeling by making it possible for anyone with an internet connection to calculate their own stellar models. While it seems unlikely that a WD spectral modeling code will have quite such wide-reaching impact, our hope is that \textsc{OpenWD} will make it similarly straightforward for anyone to calculate their own WD spectrum.\footnote{As with MESA models, we provide no guarantee that the resulting spectrum will be accurate.}

The remainder of this paper is organized as follows. Section~\ref{sec:atm} describes the physical constraints that define a self-consistent atmosphere, the numerical method used to solve them (Section~\ref{sec:numerical_solution}), and the treatment of spectral lines and line lists (Sections~\ref{sec:line_profiles} and~\ref{sec:line_lists}). Section~\ref{sec:modules} presents several individual spectral-type modules as test problems, emphasizing both the physics included and the regimes in which comparisons with independent calculations or observations reveal limitations. Section~\ref{sec:grids} describes the model grids released with this paper, Section~\ref{sec:architecture} explains how the code is structured, and Section~\ref{sec:discussion} discusses caveats and plans for future development. Appendices~\ref{app:lyman_unified} and~\ref{app:da_3d} describe  unified line profiles for strong lines and compare one- and three-dimensional Balmer profiles of cool DAs. The code is available at \url{https://github.com/kareemelbadry/OpenWD}.

\begin{figure*}[t]
    \centering
    \includegraphics[width=0.98\textwidth]{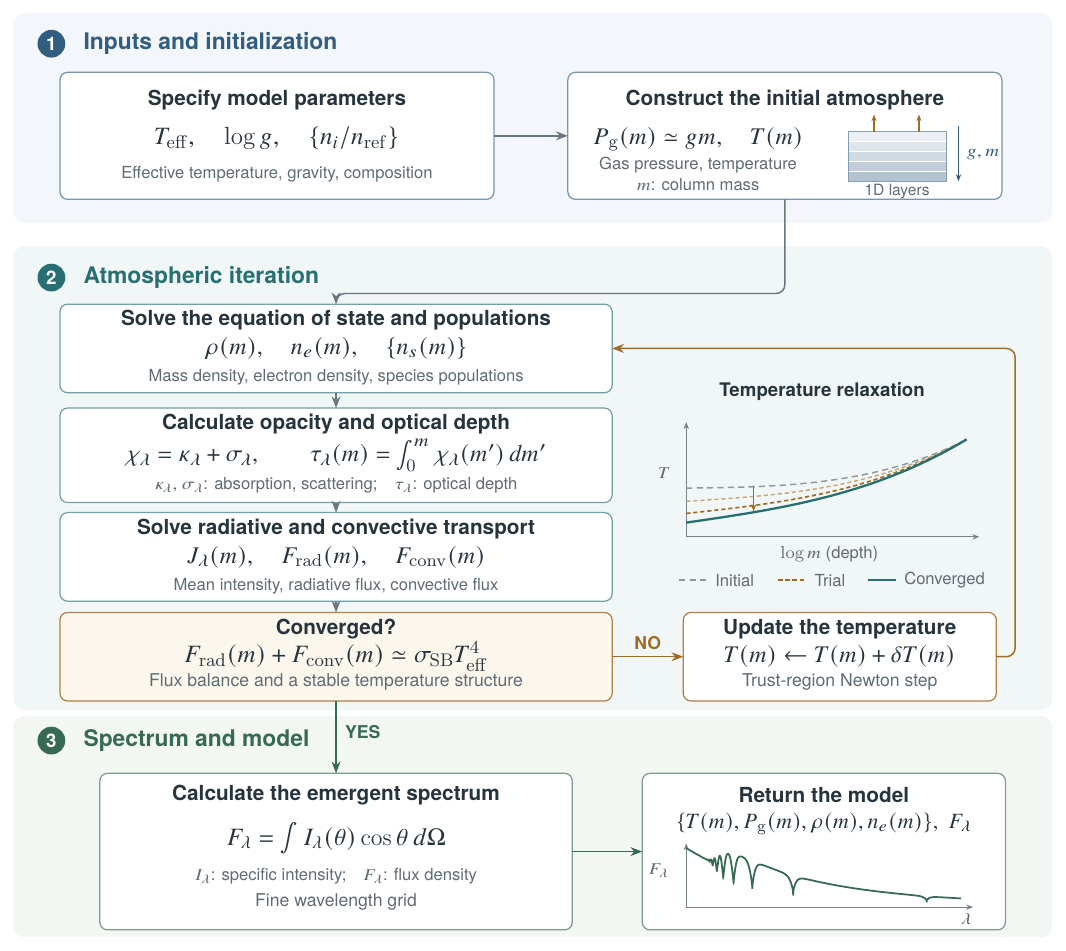}
    \caption{Schematic overview of how \textsc{OpenWD} calculates model atmospheres and spectra. The code takes atmospheric parameters and abundances as inputs. It begins with an approximate atmosphere structure -- from a gray atmosphere or a previous calculation with different parameters -- and iteratively solves the constraints described in Section~\ref{sec:atm}  until the atmosphere converges. Finally, it calculates the emergent spectrum on a finer wavelength grid.}
    \label{fig:openwd_workflow}
\end{figure*}

\section{Atmospheric structure}
\label{sec:atm}
Predicting a WD spectrum requires determining a self-consistent vertical atmospheric structure: the temperature, gas pressure, mass density, electron number density, and species and level populations as functions of depth, subject to the physical constraints described below. Because the radiation field affects both the energy balance and, in NLTE, the level populations, the radiative-transfer equation is solved repeatedly during the atmospheric iteration. Once the structure has converged, radiative transfer is solved again on a generally finer wavelength grid to calculate the emergent spectrum.

The atmosphere is calculated on a discretized one-dimensional, plane-parallel grid in column mass. The grid is initially spaced in Rosseland optical depth from $\tau_{\rm R}\lesssim10^{-8}$ to $\gtrsim10^{2}$, with points concentrated around the photosphere. We recommend the \texttt{production} setting (80--100 depth points) for science calculations; the \texttt{standard} setting (40 points) is useful for faster tests. During the atmospheric iteration, frequency-dependent opacity and radiative transfer are evaluated on a nonuniform wavelength grid. A base grid of typically 300--600 logarithmically spaced continuum wavelengths covers the
far-UV through the infrared; for most calculations it spans $100-100\,000\,\text{\AA}$, with a shorter-wavelength extension for the hottest models. Additional points are inserted around important bound--free edges and the cores and wings of strong lines. For metal-rich atmospheres, the cumulative line opacity is included using direct opacity sampling on a nonuniform wavelength grid \citep{Sneden1976,Johnson1976}. These refinements generally increase the structural grid to several thousand wavelength points. The opacity and emissivity are recomputed at every atmospheric iteration. After convergence, the emergent spectrum is calculated on a separate, usually much finer, user-specified wavelength grid.

A key challenge is that the atmospheric variables are strongly coupled: the opacity depends on the ionization and excitation state, which both depend on temperature and density; the radiation field depends on the opacity, and the temperature is constrained by energy conservation. We adjust the atmospheric structure iteratively until all constraints are satisfied within a specified tolerance. 

The principal constraints are as follows.
\begin{enumerate}
\item \textit{Hydrostatic equilibrium}. We define the vertical coordinate $z$ to increase outward and the column mass above height $z$ as
\begin{equation}
    m(z)=\int_z^\infty \rho(z')\,dz',
    \qquad dm=-\rho\,dz.
\end{equation}
Here $\rho$ is the mass density. Hydrostatic equilibrium can then be written
\begin{equation}
    \frac{dP_{\rm g}}{dm}=g-g_{\rm rad},
\end{equation}
where $P_{\rm g}$ is the gas pressure and $g_{\rm rad}$ is the radiative acceleration. Most of the  calculations presented here -- with the exception of PG 1159 stars -- neglect radiative acceleration, giving
\begin{equation}
    \frac{dP_{\rm g}}{dm}=g.
\end{equation}
Because the atmosphere is geometrically thin, $g$ can generally be treated as constant. Integration then gives
\begin{equation}
    P_{\rm g}(m)=P_{\rm g}(0)+gm\simeq gm,
\end{equation}
where the final approximation neglects the pressure at the upper boundary.

\item \textit{Equation of state and level populations}. At each depth, the equation of state is solved at specified temperature, gas pressure, and composition. The equation of state provides the thermodynamic closure relating $P_{\rm g}$, $T$, $\rho$, and the number densities of the constituent particles. Schematically,
\begin{align}
    P_{\rm g}
    &= k_{\rm B}T\left(n_e+\sum_s n_s\right)+P_{\rm nonideal},\\
    \rho&=\sum_s m_s n_s,
\end{align}
where $n_s$ and $m_s$ are the number density and mass of species $s$. The electron contribution to the mass density is neglected. The term $P_{\rm nonideal}$ represents corrections to the ideal-gas pressure.

In the atmosphere calculation, $T$, $P_{\rm g}$, and the elemental composition are specified at each depth. The EOS is then solved together with particle conservation and charge neutrality to determine $\rho$, $n_e$, and the number densities of the different species. In LTE, the internal excitation and ionization populations are determined using the Boltzmann and Saha equations.

In NLTE, level populations instead obey the statistical-equilibrium equations
\begin{equation}
    \sum_{j\ne i}\left(n_jP_{ji}-n_iP_{ij}\right)=0,
\end{equation}
where $P_{ij}=R_{ij}+C_{ij}$ is the total transition-rate coefficient, in $\mathrm{s}^{-1}$, from level $i$ to level $j$, and $R_{ij}$ and $C_{ij}$ are radiative and collisional rate coefficients. Because the radiative rates depend on the radiation field, the statistical-equilibrium and transfer equations are solved iteratively, subject to particle- and charge-conservation constraints.

At the densities encountered in white-dwarf atmospheres, interactions with nearby particles perturb and eventually dissolve highly excited atomic states. In the hydrogen and helium calculations, these non-ideal effects are treated using the occupation-probability formalism of \citet{Hummer1988}. 

\item \textit{Opacity, emissivity, and scattering}. At each wavelength and depth, we calculate the mass absorption coefficient $\kappa_\lambda$, the mass scattering coefficient $\sigma_\lambda$, and the thermal emission coefficient per unit mass $\eta_\lambda^{\rm th}$. The total mass extinction coefficient is
\begin{equation}
    \chi_\lambda=\kappa_\lambda+\sigma_\lambda.
\end{equation}
The included processes depend on composition and may include bound--bound, bound--free, free--free, negative-ion, molecular, and collision-induced absorption, together with electron and Rayleigh scattering. In LTE, Kirchhoff's law gives $\eta_\lambda^{\rm th}=\kappa_\lambda B_\lambda(T)$, where $B_\lambda$ is the Planck function. In NLTE, the opacity and emissivity associated with explicitly treated transitions are evaluated separately from the level populations.

\item \textit{Radiative transfer}. For the scalar, nonmagnetic calculations, the monochromatic plane-parallel transfer equation is
\begin{equation}
    \mu\frac{\partial I_\lambda}{\partial\tau_\lambda}
    =I_\lambda-S_\lambda,
    \qquad
    d\tau_\lambda=\chi_\lambda\,dm,
\end{equation}
where $\theta$ is the angle between a ray and the outward surface normal and $\mu=\cos\theta$, with $\mu>0$ corresponding to outward propagation. The quantities $I_\lambda$ and $S_\lambda$ are the specific intensity and source function, respectively. For coherent, isotropic scattering, the source function is
\begin{equation}
    S_\lambda=
    \frac{\eta_\lambda^{\rm th}+\sigma_\lambda J_\lambda}
         {\chi_\lambda}.
\end{equation}
The mean intensity and monochromatic flux are
\begin{equation}
    J_\lambda=\frac{1}{2}\int_{-1}^{1}I_\lambda\,d\mu,
    \qquad
    F_\lambda=2\pi\int_{-1}^{1}I_\lambda\mu\,d\mu.
\end{equation}
We solve for the angle-dependent intensity at three Gauss--Legendre angles during the structure iteration and four for the emergent spectrum. We impose no incident radiation at the upper boundary, treating any optical depth above the first grid point as a single layer with that point's source function, and a thermalized lower boundary.

\item \textit{Energy balance}. A stationary atmosphere must carry the same total flux at every depth:
\begin{align}
    F_{\rm rad}(m)+F_{\rm conv}(m)
    &=\int_0^\infty F_\lambda(m)\,d\lambda+F_{\rm conv}(m) \\
    &=\sigma_{\rm SB}T_{\rm eff}^{4}.
\end{align}
Here $F_{\rm conv}$ is the flux carried by convection, $\sigma_{\rm SB}$ is the Stefan--Boltzmann constant, and $T_{\rm eff}$ is the effective temperature. At the surface, the convective flux vanishes, so the integrated emergent flux is $\sigma_{\rm SB}T_{\rm eff}^{4}$.

A complementary local measure of energy balance is obtained from the angular moment of the radiative-transfer equation:

\begin{equation}
    \frac{dF_{\rm rad}}{dm}
    =
    4\pi\int_0^\infty
    \left[\kappa_\lambda J_\lambda-
    \eta_\lambda^{\rm th}\right]\,d\lambda.
    \label{eq:radiative_heating}
\end{equation}
The integral is the net rate of radiative heating per unit mass. In a purely radiative layer, flux conservation requires $dF_{\rm rad}/dm=0$, so the net radiative heating must vanish. In LTE, Kirchhoff's law gives
$\eta_\lambda^{\rm th}=\kappa_\lambda B_\lambda(T)$, reducing this condition
to
\begin{equation}
    \int_0^\infty \kappa_\lambda
    \left[J_\lambda-B_\lambda(T)\right]\,d\lambda=0.
\end{equation}
In NLTE, the emissivity must instead be calculated from the explicit level populations.

Convective transport is treated with the local ML2 mixing-length formalism of \citet{Bergeron1992}. We adopt $\alpha=0.7$ for hydrogen-rich atmospheres, consistent with the calibration of one-dimensional DA models discussed by \citet{Tremblay2013}. Here $\alpha$ is the ratio of the mixing length $\ell$ to the pressure scale height $H_{\rm P}$. For helium-rich and mixed-composition atmospheres, we adopt $\alpha=1.25$, following the optical–ultraviolet calibration of DB models by \citet{Beauchamp1999} and \citet{Bergeron2011}. Convection is suppressed in some hot and magnetic calculations. The internal energy and thermodynamic derivatives required by the convection calculations are supplied by the EOS.
\end{enumerate}

\subsection{Numerical solution}
\label{sec:numerical_solution}

The constraints above form a coupled nonlinear system, which \textsc{OpenWD} solves with a shared trust-region Newton solver \citep{NocedalWright2006}. Modules for each spectral type supply the EOS, level populations, opacity, and emissivity, while the shared solver controls the temperature variables, residuals, step acceptance, and convergence tests. For every trial temperature structure, the module re-solves the EOS and level populations, recomputes the opacity and emissivity, and re-solves the transfer equation again. %

For the LTE modules, the residual on depth interface $k$ is the fractional error in the total flux,
\begin{equation}
    r_k =
    \frac{F_{{\rm rad},k}+F_{{\rm conv},k}}
    {\sigma_{\rm SB}T_{\rm eff}^{4}}-1,
    \label{eq:adaptive_flux_residual}
\end{equation}
where $F_{{\rm rad},k}$ is computed from a Feautrier solution of the transfer equation \citep{Feautrier1964,Mihalas1978} and $F_{{\rm conv},k}$ is the ML2 flux on the same interface. The unknowns are $\ln T$ at the surface and the logarithmic temperature gradients $d\ln T/d\ln P_{\rm g}$ between adjacent depths. This choice gives smooth temperature corrections and suits efficiently convective layers, where the gradient is close to adiabatic. In the final stage of the solution, the solver adjusts the temperature at each depth point directly, rather than through the surface temperature and the gradients, and each flux residual is combined with the energy balance of the layer between adjacent depth points: its net radiative heating (Equation~\ref{eq:radiative_heating}) plus the change in convective flux across it, relative to the layer's thermal emission.

Each iteration computes a Newton step from the Jacobian of the residuals. Because evaluating the Jacobian is expensive, it is recomputed only every few iterations; in between, it is updated using the change in the residuals produced by the previous step \citep{Broyden1965}. The step is limited to a maximum change in $\ln T$ (the trust radius) and shortened if necessary; it is accepted only if it reduces a merit function that combines the root-mean-square and maximum residuals. The trust radius grows after successful full steps and shrinks after rejected ones.

For a model started from a gray atmosphere, convective layers are first relaxed toward the ML2 temperature gradient required to carry the total flux, which quickly builds the nearly adiabatic part of the structure. This stage ends once two successive accepted corrections fall below the temperature tolerance, or after a fixed number of iterations. If the emergent flux of the starting model is far from $\sigma_{\rm SB}T_{\rm eff}^4$, the solver also tries rescaling the whole structure by $\Delta\ln T=-\frac{1}{4}\ln(F_{\rm surf}/\sigma_{\rm SB}T_{\rm eff}^4)$, and half and a quarter of that step, keeping a rescaling only if it reduces both the surface-flux error and the merit function.

Convergence requires the flux error
\begin{equation}
    \epsilon_F=\max_k|r_k|,
\end{equation}
evaluated at every interface including the surface, and the largest temperature change between successive accepted iterations,
\begin{equation}
    \epsilon_T=\max_m\left|\Delta\ln T(m)\right|,
\end{equation}
to fall below their tolerances, which are $\epsilon_T=2$--$3\times10^{-4}$ and $\epsilon_F=2$--$3\times10^{-3}$ by default, depending on the module. Termination of the solver is not by itself taken as convergence. The final model is re-evaluated, and the structure is certified as converged only if the flux error at every depth, the energy balance of every depth cell, and the full, unrestricted Newton temperature correction are all within tolerance, together with checks on the scattering source function and the lower boundary.

The NLTE modules use the same solver. In the DO/DAO module, the level populations are additional unknowns, solved simultaneously with the temperatures (Section~\ref{sec:do_dao}); in the PG~1159 module, the statistical-equilibrium equations are instead solved inside every evaluation of a trial temperature structure (Section~\ref{sec:pg1159}). Some NLTE calculations also use operator splitting, alternating the formal transfer solution, the statistical-equilibrium equations, and a temperature correction \citep[e.g.][]{Werner1986,RybickiHummer1991,HubenyLanz1995}. The populations are then updated by Lambda iteration with Anderson acceleration \citep{Anderson1965}, and the temperature correction is obtained by linearizing the net radiative heating (Equation~\ref{eq:radiative_heating}) in temperature with the radiation field held fixed \citep{AvrettKrook1963,Lucy1964}. This approach is used for trace metals in hot DAs (Section~\ref{sec:do_dao_metals}) and, in the PG~1159 module, for the early stages of the LTE-to-NLTE continuation. %

\subsection{Spectral lines}
\label{sec:line_profiles}
For a bound--bound transition from a lower level $i$ to an upper level $j$, the monochromatic absorption coefficient can be written
\begin{equation}
    \chi_{\nu,ij}^{\rm line}
    = \frac{\pi e^2}{m_{\rm e}c}\,f_{ij}
      \left(n_i-\frac{g_i}{g_j}n_j\right)
      \phi_{ij}(\nu),
    \label{eq:line_absorption}
\end{equation}
where $f_{ij}$ is the absorption oscillator strength, $n_i$ and $n_j$ are the level populations, $g_i$ and $g_j$ are their statistical weights, and $\phi_{ij}$ is the absorption profile. The term proportional to $n_j$ accounts for stimulated emission.  In LTE, equation (\ref{eq:line_absorption}) becomes
\begin{equation}
    \chi_{\nu,ij}^{\rm line}
    = \frac{\pi e^2}{m_{\rm e}c}\,f_{ij} n_i
      \left[1-\exp\left(-\frac{h\nu_{ij}}{kT}\right)\right]
      \phi_{ij}(\nu).
\end{equation}
The corresponding mass absorption coefficient is $\kappa_{\nu,ij}^{\rm line}=\chi_{\nu,ij}^{\rm line}/\rho$. The spontaneous emissivity is
\begin{equation}
    \eta_{\nu,ji}^{\rm line}
    = \frac{h\nu_{ij}}{4\pi\rho}\,n_j A_{ji}\psi_{ji}(\nu),
    \label{eq:line_emissivity}
\end{equation}
where $A_{ji}$ is the Einstein coefficient and $\psi_{ji}$ is the emission profile. In LTE these expressions obey Kirchhoff's law. We assume complete redistribution; i.e., after an atom absorbs a photon, the frequency of the photon it subsequently re-emits is statistically independent of the frequency of the absorbed photon. This implies $\psi_{ji}=\phi_{ij}$.

Profiles are normalized such that
\begin{equation}
    \int_{0}^{\infty}\phi_{ij}(\nu)\,d\nu=1.
\end{equation}
Profiles are evaluated in frequency, where the Doppler and impact widths are defined, and converted to the wavelength grid on which the transfer equation is solved. The equivalent profiles satisfy $\phi_\lambda\,d\lambda=\phi_\nu\,|d\nu|$, and hence $\phi_\lambda=(c/\lambda^2)\phi_\nu$.

The line profile $\phi_{ij}(\nu)$ depends on temperature, the densities and identities of the perturbers, and, for magnetic models, the field strength and orientation. Thermal motions produce a Doppler core, radiative damping produces a natural Lorentzian width, and collisions with electrons, ions, and neutral particles produce pressure broadening.

For the strongest lines, we use tabulated line profiles based on detailed plasma calculations. Broad hydrogen and helium lines use detailed Stark calculations \citep[e.g.][]{Tremblay2009}; neutral-hydrogen collisions affect the Balmer wings of cool DA stars \citep[e.g.][]{Barklem2000}, and transient quasi-molecules produce asymmetric Lyman wings and satellite features \citep[e.g.][]{Allard1999,Pelisoli2015}. For most metal lines, we use Voigt profiles. The particular tables and interpolation procedures adopted for each atmospheric composition are described in the corresponding test section.

\subsection{Line lists}
\label{sec:line_lists}

\textsc{OpenWD} uses wavelengths, transition probabilities, and line widths from several literature sources, with different default line lists used for different modules. Table~\ref{tab:line_lists} summarizes the defaults. All line lists are publicly available and distributed with the code. 

\textit{Hydrogen and helium:} H~I and He~II lines use exact shell-averaged hydrogenic oscillator strengths. He~II profiles use the tables of \citet{SchoningButler1989} where available. He~I wavelengths and $LS$-term oscillator strengths, including the ground-state resonance series, come from the NIST Atomic Spectra Database \citep{NISTASD}.  Neutral-hydrogen widths come from \citet{Barklem2000Metals}.

\textit{Metals in LTE:} \textsc{OpenWD}’s baseline metal line list is the Atomic Line List v3 \citep[hereafter ALL;][]{vanHoof2018}, which provides level energies and Einstein $A$ coefficients in the Stout format of the Cloudy database \citep{Lykins2015}.  Some transitions are missing from ALL but clearly detected in spectra of observed objects we use for validation. We supplement ALL with transitions from the Kurucz line list \citep{Kurucz2011}, selected by an atomic-data criterion applied to the neutral and singly ionized ions of C, N, O, Na, Mg, Al, Si, P, S, Ca, Ti, Cr, Mn, Fe, and Ni. A Kurucz transition is added only if (1) both of its levels have observed energies and match levels already in the ALL atom, so that no new levels are introduced; (2) both levels lie below the ionization limit; and (3) its oscillator strength is corroborated to within a factor of ten by an independent source: a NIST evaluation of grade C or better \citep{NISTASD}, measured branching fractions \citep{Ward2023}, or an independent atomic-structure calculation \citep{AggarwalKeenan2014, PehlivanRhodin2024}.\footnote{Including orthogonal-operator calculations for Fe~II and Cr~II distributed by SRON, \url{https://ftp.sron.nl/pub/tonr/orth/}.} This adds about 20{,}000 absorption lines, mostly of Cr~II and Fe~II, with smaller numbers of Si~I, Si~II, S~I, Ti~I, and C~I lines. In tests against UV and optical spectra of polluted WDs, the supplement improves the agreement in several line-rich regions without degrading the overall fit for any object.

Every ALL transition that matches a Kurucz transition takes its electron-impact Stark constant from the Kurucz per-ion files. Fe~IV--VII and Ni~IV--VII lines of the hot trace-metal models come from Kurucz's measured-level lists, with extreme-ultraviolet resonance transitions from his measured-level files for level pairs the lists leave unconnected (Section~\ref{sec:do_dao_metals}). Elements and ions that ALL lacks or covers only sparsely are collated from other sources: Zn~IV--V \citep{Rauch2014Zn} and Cu~IV--VI \citep{Rauch2020Cu}; Nb~III \citep{Nilsson2010Nb} and Nb~IV from NIST; Sr~I--V and Zr~III--IV from \citet{Kurucz2011}; and Ge~III, Y~III, and Sn~IV from \citet{Naslim2011} and \citet{Biswas2018}.

\textit{NLTE model atoms:} NLTE modules use complete model atoms. The He~I, C, and O atoms come from TLUSTY \citep{HubenyLanz2017} and the T\"ubingen Model-Atom Database \citep[TMAD;][]{RauchDeetjen2003}, whose larger synthesis atoms also supply the PG~1159 formal-solution C and O lines (Section~\ref{sec:pg1159}); photoionization cross sections from the Opacity Project \citep{Cunto1993}, partly through the SIROCCO distribution of TOPbase \citep{LongKnigge2002}; and collision strengths from CHIANTI \citep{DelZanna2021}.  

\textit{Molecules.} The C$_2$ Swan bands in DQ models use the Hornkohl/Parigger line list \citep{Parigger2015} scaled to the absolute band strength of \citet{Brooke2013C2}. We supplement this list outside its vibrational and rotational coverage with the ExoMol 8states list \citep{Yurchenko2018C2,McKemmish2020C2}, which also supplies the other C$_2$ systems and the partition function. It lacks the Deslandres--d’Azambuja (C$^1\Pi_g$--A$^1\Pi_u$) system \citep{Deslandres1905, Furtenbacher2016}, for which we build band envelopes from the Einstein coefficients of \citet{LinoDaSilva2024}, computed with the transition moments of \citet{Babb2019C2}.

The DA and DAZ modules can add the far-ultraviolet H$_2$ Lyman (B--X) and Werner (C--X) lines in cool hydrogen-atmosphere WDs \citep{Xu2013H2}. The line data are taken from the Kurucz \texttt{h2bx} and \texttt{h2cx} files. Only transitions between levels with laboratory-measured energies contribute opacity, but all listed transitions enter the upper-level decay rates. The B and C levels decay radiatively in about 1\,ns, much faster than collisions in the line-forming layers, so the lines take a fluorescent source function from the statistical equilibrium of each upper level (as opposed to assuming LTE), with radiative dissociation rates from \citet{Abgrall2000} and electron collision rates from \citet{vanRegemorter1962}.

\textit{Magnetic hydrogen.} Above 1\,MG, we take the DAH Balmer component wavelengths and strengths from H2db  \citep{SchimeczekWunner2014,Schimeczek2021}; below 1\,MG, we use standard Zeeman triplets (Section~\ref{sec:dah}).

\begin{table*}
\centering
\caption{Default line data in each \textsc{OpenWD} module.}
\label{tab:line_lists}
\begin{tabular}{p{2.6cm}p{4.3cm}p{9.6cm}}
\toprule
Module & Species & Line data \\
\midrule
DA & H~I Lyman--Brackett & Exact hydrogenic oscillator strengths \\
DA, DAZ & H$_2$ Lyman and Werner bands (optional) & Kurucz \texttt{h2bx}/\texttt{h2cx} files \citep{Kurucz2011, Abgrall1993a, Abgrall1993b}; dissociation rates from \citet{Abgrall2000} \\
DB, DAB & He~I, He~II & He~I from \citet{NISTASD}; hydrogenic He~II \\
DZ, DBZ, DAZ & C--Ni, I–IV & ALL \citep{vanHoof2018}; Kurucz Cr~II and Si~II supplements and Stark constants \citep{Kurucz2011}; neutral-H widths from \citet{Barklem2000Metals} \\
DQ & C~I--IV; C$_2$ & ALL; Swan \citep{Parigger2015,Brooke2013C2}; ExoMol 8states \citep{Yurchenko2018C2,McKemmish2020C2}; C--A bands \citep{LinoDaSilva2024,Babb2019C2} \\
DO, DAO & H~I, He~I, He~II (NLTE) & TLUSTY atoms \citep{HubenyLanz2017}; hydrogenic H~I and He~II \\
DA/DAO + metals & C, N, O, Al, Si, P, S; Fe, Ni IV--VII & ALL atoms; Kurucz measured-level lists and EUV supplements \citep{Kurucz2011} \\
PG~1159 & C~III--V, O~III--VII; trace F--Fe & TMAD atoms \citep{RauchDeetjen2003} on ALL fine-structure levels; ALL for trace elements \\
D6 & I–III ions of all elements & ALL; Kurucz O~I 6258--6271\,\AA{} multiplet \\
Warm/hot DQ & C~I--III; H~I; He~I & ALL with NIST transition probabilities \citep{NISTASD} and C~I oscillator strengths of \citet{Li2021CI}; added C~I $2s2p^3\,{}^3D^{\rm o}$--$nf$ lines; measured or semiclassical C~I and C~II Stark widths \citep{KonjevicWiese1990,Konjevic2002,LarbiTerzi2012,FreudensteinCooper1978}; H~I and He~I as DA and DB \\
DAH & H~I Balmer (optional: $n=2\to2$, Paschen, Brackett) & H2db \citep{SchimeczekWunner2014,Schimeczek2021} above 1\,MG; Zeeman triplets below \\
sdB & C, N, O, Si, S (NLTE); other metals & ALL; Kurucz N~II, Sr, Zr; Ge~III, Y~III, Sn~IV \citep{Naslim2011,Biswas2018}; positions from \citet{Dorsch2020} \\
Optional trace metals & Zn~IV--V, Cu~IV--VI, Nb~III--IV & \citet{Rauch2014Zn,Rauch2020Cu,Nilsson2010Nb}; \citet{NISTASD} \\
\bottomrule
\end{tabular}
\end{table*}

\section{Modules and test problems}
\label{sec:modules}

Table~\ref{tab:modules} summarizes the modules presented in this section, the physical regime in which each has been tested, and its principal limitations.

\begin{table*}
\centering
\caption{Summary of \textsc{OpenWD} modules presented in this paper. Runtimes are for single-threaded cold starts on a laptop at the default depth resolution.}
\label{tab:modules}
\footnotesize
\renewcommand{\arraystretch}{1.2}
\setlength{\tabcolsep}{4pt}
\setlength{\cmidrulewidth}{0.2pt}
\newcommand{\R}[1]{\raggedright #1}
\newcommand{\rowrule}{\cmidrule(lr){1-7}}
\newcommand{\grouprule}{\midrule[0.6pt]}
\begin{tabular}{p{1.9cm}p{2.5cm}p{1.9cm}p{2.4cm}p{2.0cm}p{3.3cm}p{1.6cm}}
\toprule
Module & Regime & LTE/NLTE & Composition & Convection & Main caveats & Runtime \\
\midrule
\R{DA \newline {\scriptsize Sec.~\ref{sec:da}}} & \R{$3000$--$40{,}000$\,K} & \R{LTE} & \R{H; H$_2$, H$^-$, H$_3^+$\newline \rule{0pt}{2.4ex}below 12,000\,K} & \R{ML2, $\alpha=0.7$} & \R{1D convection; no NLTE line cores} & \R{5--30\,min} \tabularnewline
\rowrule
\R{DB \newline {\scriptsize Sec.~\ref{sec:db}}} & \R{$5000$--$40{,}000$\,K} & \R{LTE} & \R{He} & \R{ML2, $\alpha=1.25$} & \R{1D convection; approximate dense-He treatment below $\sim$10,000\,K} & \R{5--30\,min} \tabularnewline
\rowrule
\R{DAB/DBA \newline {\scriptsize Sec.~\ref{sec:dab}}} & \R{$9000$--$40{,}000$\,K} & \R{LTE} & \R{H + He} & \R{ML2, $\alpha=1.25$} & \R{no unified H--He line profiles} & \R{3--20\,min} \tabularnewline
\rowrule
\R{DZ, DBZ, DAZ \newline {\scriptsize Sec.~\ref{sec:dz}}} & \R{$4000$--$30{,}000$\,K} & \R{LTE} & \R{He or H + trace metals; dense-He physics when cool} & \R{ML2, $\alpha=1.25$ (He), 0.7 (H)} & \R{metals omitted from EOS thermodynamics; few unified profiles} & \R{10--60\,min} \tabularnewline
\grouprule
\R{DO/DAO \newline {\scriptsize Sec.~\ref{sec:do_dao}}} & \R{$\gtrsim40{,}000$\,K} & \R{NLTE} & \R{He or H + He} & \R{radiative} & \R{restricted model atoms; LTE electron density} & \R{$\sim$2\,h} \tabularnewline
\rowrule
\R{Hot DA/DAO + metals \newline {\scriptsize Sec.~\ref{sec:do_dao_metals}}} & \R{$\sim$50,000\,K} & \R{NLTE metals on fixed host} & \R{H/He + C, N, O, Al, Si, P, S, Fe, Ni} & \R{radiative} & \R{metals not in structure; truncated Fe/Ni atoms} & \R{3--6\,h} \tabularnewline
\rowrule
\R{PG~1159 \newline {\scriptsize Sec.~\ref{sec:pg1159}}} & \R{$75{,}000$--$200{,}000$\,K} & \R{NLTE} & \R{He/C/O + trace F--Fe} & \R{radiative} & \R{looser convergence; uncertain outer-layer temperatures} & \R{1--2\,h} \tabularnewline
\grouprule
\R{D6 \newline {\scriptsize Sec.~\ref{sec:d6}}} & \R{$10{,}000$--$30{,}000$\,K} & \R{LTE} & \R{metal-dominated (C, O, Ne, Mg, \ldots)} & \R{ML2, $\alpha=1.25$} & \R{no molecules or negative ions; limited test suite} & \R{$\sim$2\,h} \tabularnewline
\rowrule
\R{Warm/hot DQ \newline {\scriptsize Sec.~\ref{sec:warm_dq}}} & \R{$12{,}000$--$23{,}000$\,K} & \R{LTE} & \R{C + H and/or He; trace metals} & \R{ML2, $\alpha=1.25$; suppressed above 50\,kG} & \R{no C$_2$ or negative ions; ideal fluid; some strong C~I lines too strong} & \R{1--3\,h} \tabularnewline
\rowrule
\R{DAH \newline {\scriptsize Sec.~\ref{sec:dah}}} & \R{$10{,}000$--$30{,}000$\,K; $B_{\rm p}=6$--440\,MG} & \R{LTE} & \R{H} & \R{ML2, $\alpha=0.7$; suppressed above 50\,kG} & \R{nonmagnetic structure; approximate Stark profiles; Stokes $I$ in the tests ($IQUV$ available)} & \R{5-30 min} \tabularnewline
\rowrule
\R{sdB \newline {\scriptsize Sec.~\ref{sec:sdb}}} & \R{$20{,}000$--$40{,}000$\,K; $\log g=5$--6} & \R{LTE structure, NLTE populations} & \R{H + He + metals} & \R{as DAB} & \R{no radiative levitation or stratification; LTE structure} & \R{15--30\,min} \tabularnewline
\bottomrule
\end{tabular}
\end{table*}

\subsection{Hydrogen atmospheres: DA WDs}
\label{sec:da}
The DA module calculates a chemically homogeneous, hydrogen-dominated LTE atmosphere for specified $T_{\rm eff}$ and $\log g$, followed by an emergent spectrum on a user-supplied wavelength grid. The temperature structure is solved with the adaptive trust-region method described in Section~\ref{sec:numerical_solution}, using conservative Feautrier radiative fluxes and ML2 convection with $\alpha=0.7$. The nonlinear variables are the surface temperature and the temperature gradient between successive pressure points. This choice is particularly useful in the cool, efficiently convective layers, whose stratification is close to adiabatic. Models can be initialized from a gray atmosphere or from a saved nearby solution; all calculations shown below were initialized from gray atmospheres on the final depth grid.

The EOS uses Hummer--Mihalas occupation probabilities for hydrogen levels through $n=40$ \citep{Hummer1988}, with the correlated Q-MHD microfield distribution of \citet{Nayfonov1999}. For neutral perturbers we use the Hummer--Mihalas hard-sphere radius $r_n=r_B n^2a_0$ and adopt $r_B=0.5$, following the factor-of-two radius reduction introduced in the Montreal calculations of cool DA atmospheres \citep{Bergeron1991}.\footnote{The factor of two is empirical. Its longevity is a testament either to its success or to the difficulty of replacing it.} The same occupation probabilities enter the Saha--Boltzmann populations, line survival probabilities, and dissolved-level pseudo-continuum. The default opacity includes H~I bound--free and free--free absorption, H$^-$ bound--free and free--free absorption, electron scattering, and atomic Rayleigh scattering. For models with $T_{\rm eff}\leq12{,}000\,$K, the chemical equilibrium is extended to include H$_2$, H$_2^+$, H$^-$, and H$_3^+$, together with molecular Rayleigh scattering, H$_2$--H$_2$ and H$_2$--H collision-induced absorption \citep{GustafssonFrommhold2003,Richard2012}, H$_2^-$ free--free absorption \citep{Bell1980}, and molecular photodissociation and band opacity. The H$_3^+$ partition function of \citet{NealeTennyson1995} counts all eight proton-spin states, whereas the H$_2$ partition function and the rest of the EOS omit nuclear-spin degeneracy, so we divide it by eight (see below).

Bound--bound opacity includes Ly$\alpha$--Ly21, H$\alpha$--H22, Pa$\alpha$--Pa22, and Br$\alpha$--Br14. Charged-particle broadening and non-ideal line dissolution are based on the hydrogen Stark profiles of \citet{Tremblay2009}. Neutral-hydrogen self broadening is applied by convolving the neutral and Stark profiles so that the oscillator strength is counted only once. All Balmer lines use the Ali--Griem resonance-width approximation \citep{AliGriem1965}. %

Lyman profiles use a separate temperature-dependent prescription because published H--H and H--H$^+$ tables do not cover the full required temperature range. Below $9000\,$K, the charged-particle Stark profiles retain the line cores and the higher Lyman members, while collision-induced opacity is added to the red wing of Ly$\alpha$. For atomic perturbers, we use the quasi-static H--H $X$--$B$ and $b$--$a$ contributions at $6000\,$K from \citet{Rohrmann2011}, with opacity proportional to $n({\rm H})^2/\rho$. When H$_2$ is present, we add the H--H$_2$ red wing of \citet{KowalskiSaumon2006}, scaled as $n({\rm H})n({\rm H}_2)/\rho$. Redward of 130\,nm, we interpolate its 3000 and 6000\,K profiles, as shown by \citet{Sahu2025}, in $1/T$ at the local temperature and continue the profile beyond its 600\,nm end along its terminal logarithmic slope. Closer to the line, where those profiles stop, we join them to the 6000\,K H--H$_2$ profile of \citet{Rohrmann2011}. Between $9000$ and $13{,}000\,$K, we use the fixed Ly$\alpha$ table distributed with TLUSTY205/SYNSPEC51 \citep{HubenyLanz2017}, while higher Lyman members retain their charged-particle Stark profiles. 
At higher temperatures, we use the temperature-dependent unified H--H/H--H$^+$ profiles of Ly$\alpha$ \citep{Allard1998Lya, Allard2004}, Ly$\beta$ \citep{Allard1998Lyb, Allard2000Lyb}, and Ly$\gamma$ \citep{Allard2009Lyg}, selecting for each transition the available calculation nearest the model $T_{\rm eff}$. These unified profiles are described in Appendix~\ref{app:lyman_unified}. The separate-perturber Allard tables do not include electron broadening. We therefore add one half of the Tremblay--Bergeron charged-particle profile as an approximate electron-only contribution.  

\begin{figure*}[t]
    \centering
    \includegraphics[width=0.95\textwidth]{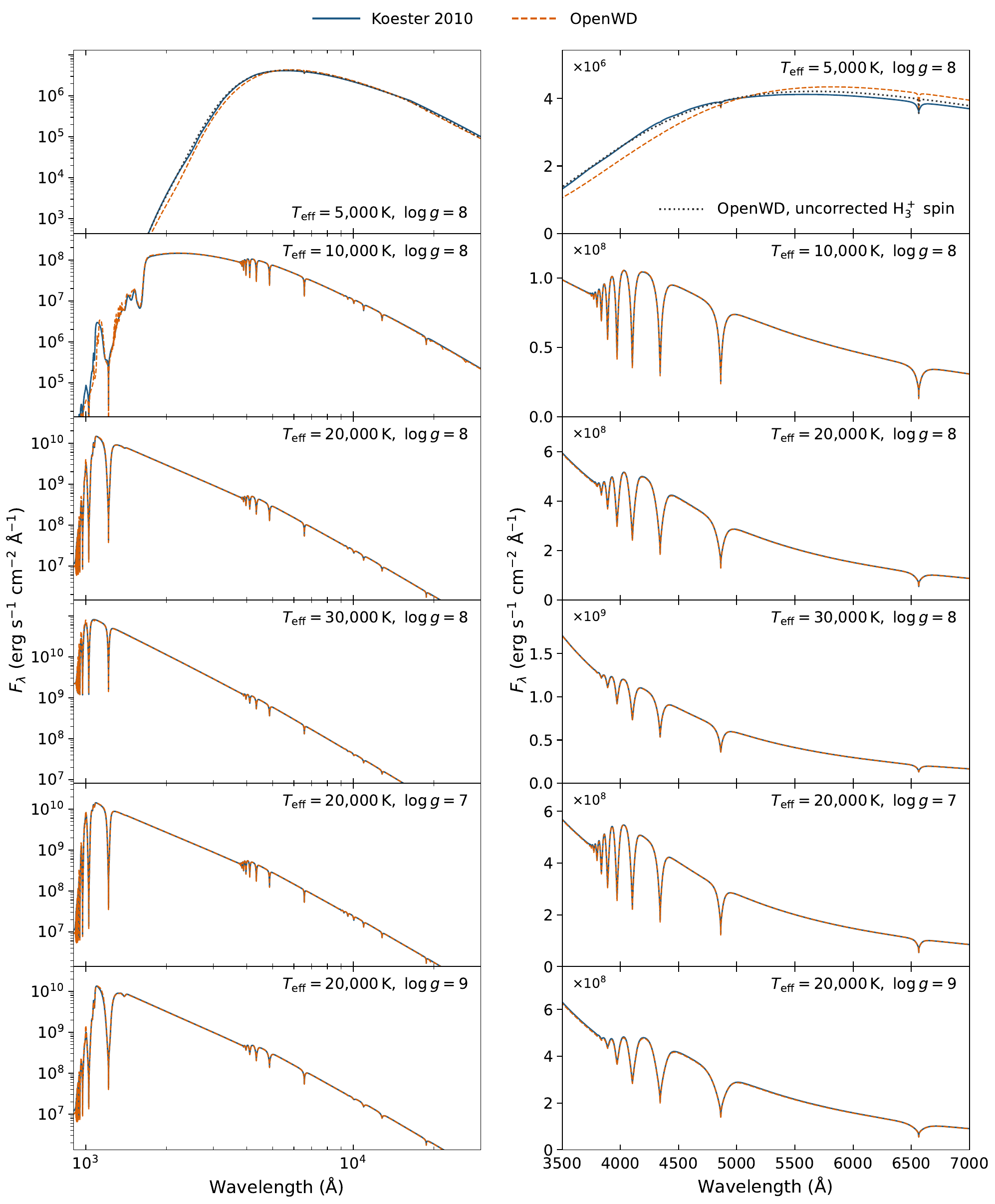}
    \caption{Comparison of pure-hydrogen model spectra calculated with \textsc{OpenWD} (orange dashed curves) and the public \citet{Koester2010} grid (blue curves). Left column shows the UV--IR spectral-energy distributions; right column shows the optical spectrum. The black dotted curve in the top row shows the 5000\,K \textsc{OpenWD} model without the H$_3^+$ nuclear-spin correction (see text for details).}
    \label{fig:da_koester_grid}
\end{figure*}

Figure~\ref{fig:da_koester_grid} compares \textsc{OpenWD} calculations with the public DA grid calculated using the atmosphere code described by \citet{Koester2010} and the hydrogen Stark profiles of \citet{Tremblay2009}. The reference spectra were obtained from the Koester WD-model collection distributed through the SVO Theoretical Spectra service \citep{RodrigoSolano2009}.\footnote{This \href{https://svo2.cab.inta-csic.es/theory/newov2/index.php?models=koester2}{grid} was produced with a version of the \citet{Koester2010} code that is now outdated. Particularly at cool temperatures ($T_{\rm eff} \lesssim 10,000$\,K), there have been significant changes since it was published (D. Koester, private communication).} Agreement between the two sets of models is generally quite encouraging. The largest differences are at 5000\,K, where \textsc{OpenWD} predicts about 20\% less flux than the Koester model at 3500--4000\,\AA\ and 5--7\% more at 6000--9000\,\AA. Most of this difference comes from the H$_3^+$ partition function. Early versions of \textsc{OpenWD}, like most WD atmosphere codes, used the \citet{NealeTennyson1995} partition function without removing its nuclear-spin degeneracy. This overestimated the H$_3^+$ abundance by a factor of eight, and with it the free-electron density and the H$^-$ opacity. \citet{Kowalski2026} suggested that an overabundance of H$_3^+$ in cool hydrogen-atmosphere models could improve agreement between predicted and observed colors of cool WDs, and \citet{Kilic2026} traced it to this spin factor. Without the correction (dotted curve), the 5000\,K \textsc{OpenWD} model agrees with the Koester model to within 2--3\% between 3500 and 12{,}000\,\AA, suggesting that the version of the Koester grid distributed on SVO does not include it.

\subsubsection{Optional 3D line profiles}
\label{sec:3D_line_profiles}

For analysis of the line profiles of cool DAs, \textsc{OpenWD} includes an optional 3D line-profile mode. The atmosphere is first converged in 1D. Before the emergent spectrum is computed, we add the mean 3D minus 1D temperature difference calculated by \citet[][e.g. their Figure~7]{Tremblay2013a} on the Rosseland optical-depth scale and re-integrate the pressure in hydrostatic equilibrium. 
Below $9000\,$K, we apply the correction at all depths. At higher $T_{\rm eff}$, we apply it only at $\tau_{\rm R}\geq10^{-2}$, because the overshoot cooling of the upper layers makes the predicted H$\alpha$ and H$\beta$ cores of warmer DAs deeper than observed, as \citet{Tremblay2013} also found. This switch is empirically motivated and somewhat ad-hoc; we discuss the performance of 1D and 3D line profiles further in Appendix~\ref{app:da_3d}. Outside the temperature range where \citet{Tremblay2013a} provide 3D corrections ($6000$--$13000\,$K), or more than 0.75\,dex from $\log g=8$, the code falls back to 1D line profiles.  

Because the spectrum is synthesized on a corrected structure rather than the one in which radiative equilibrium was solved, spectra calculated in this mode are not strictly flux-conserving and can have emergent flux up to a few percent different from $\sigma T_{\rm eff}^4$. In addition, their far-UV flux is significantly suppressed through the red wing of Ly$\alpha$ \citep{Tremblay2013}. We thus recommend using the 3D line-profile mode only for predicting normalized line profiles; spectral-energy distributions and photometry should use the default models with 1D profiles.

\begin{figure*}[p]
    \centering
    \includegraphics[width=0.93\textwidth]{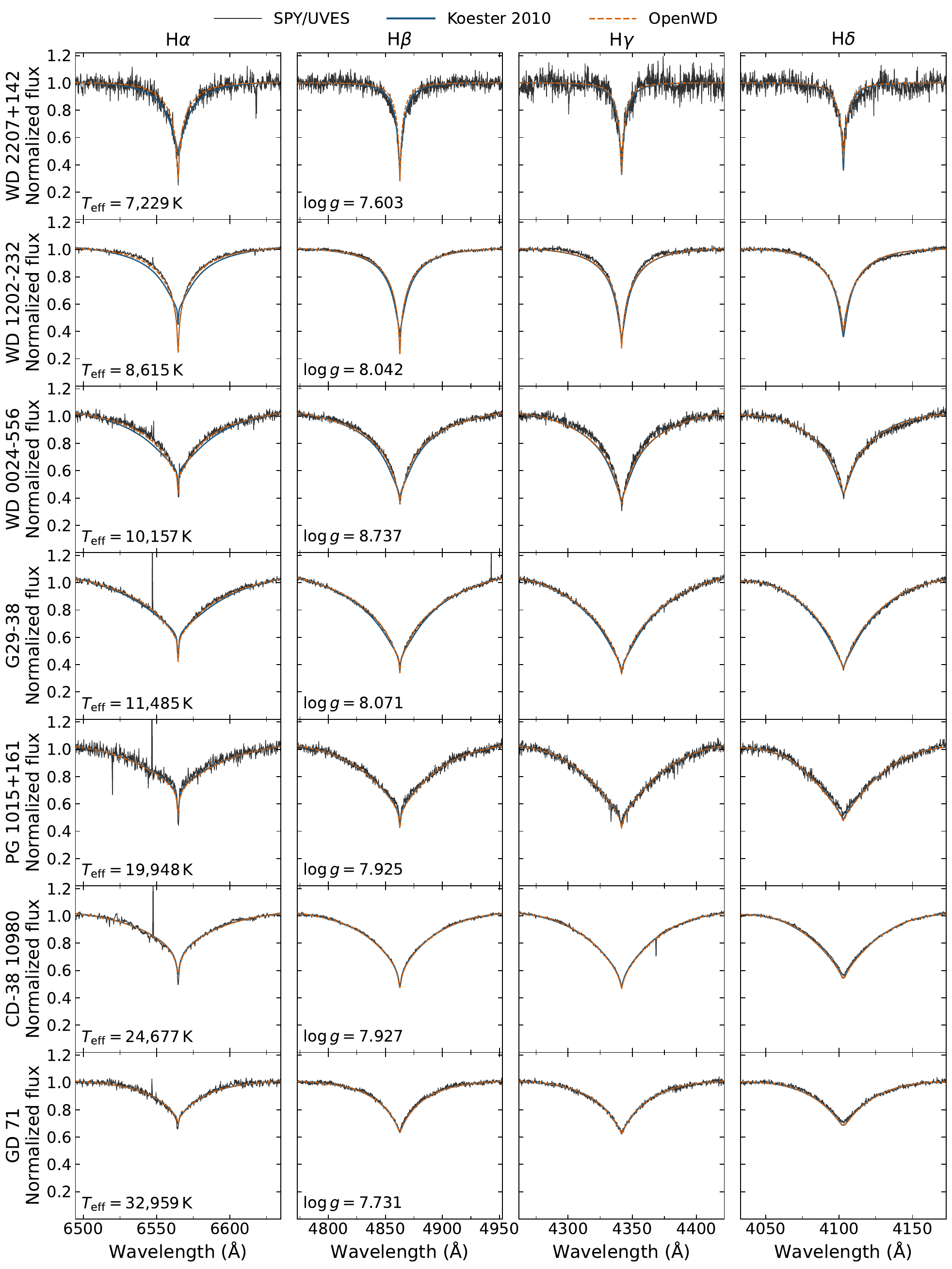}
    \caption{Locally normalized Balmer profiles for seven DA WDs observed by the SPY survey. Gray curves show observations, blue curves show models from the public Koester grid, and orange dashed curves show \textsc{OpenWD} models. \textsc{OpenWD} models use the optional 3D line-profile mode, which improves agreement with the line profiles of the observed cooler stars. 
}
    \label{fig:da_spy_balmer}
\end{figure*}

We validated the 3D line profile mode by comparing predicted Balmer profiles for DAs to high-resolution UVES spectra of observed WDs from the SPY survey \citep{KoesterEtAl2001}. Figure~\ref{fig:da_spy_balmer} shows several such comparisons.\footnote{Two objects shown, G29-38 and PG~1015+161, are DAZ stars, but their trace metals do not materially affect the broad hydrogen profiles shown here.} We adopt the atmospheric parameters reported by \citet{KoesterEtAl2009}, which were themselves obtained with Koester models. For each object, we calculate a converged \textsc{OpenWD} atmosphere and bilinearly interpolate the \citet{Koester2010} grid to the same parameters. Both \textsc{OpenWD} and Koester spectra are convolved to $R=18{,}500$. Observed spectra are median-binned to 0.20~\AA{} for displays. 

At $T_{\rm eff} \gtrsim 10{,}000$\,K, \textsc{OpenWD} and the Koester models predict very similar spectra, both of which match the observed profile well. At lower $T_{\rm eff}$, the line profiles diverge somewhat, particularly for H$\alpha$. In this regime, \textsc{OpenWD} matches the observed profiles better, primarily due to the adoption of 3D temperature corrections. 

\subsubsection{Cool DAs}

At $T_{\rm eff}\lesssim 6000\,$K, the continuum of hydrogen-atmosphere WDs is shaped mainly by the collision-broadened red wing of Ly$\alpha$ in the UV and by H$_2$--H$_2$ collision-induced absorption in the IR. Unlike their helium-rich counterparts (Section~\ref{sec:cool_dB}), hydrogen-atmosphere photospheres remain at modest densities.\footnote{Even at $T_{\rm eff}=3000\,$K and $\log g=8$, the density at $\tau_{\rm R}=2/3$ is only $\approx0.03\,{\rm g\,cm^{-3}}$, compared with $\sim1\,{\rm g\,cm^{-3}}$ for pure helium.} We therefore do not apply dense-fluid corrections to the DA equation of state. To test the cool DA models, we compared \textsc{OpenWD} calculations at $T_{\rm eff}=3000$--$5000\,$K and $\log g=8$ with synthetic photometry from \citet{Blouin2018DZ} and models from \citet{Tremblay2011}. Both were computed before the H$_3^+$ correction described above. Without that correction, \textsc{OpenWD} reproduces the \citet{Tremblay2011} spectra to within about 2\% in every band from $u$ to $K_s$ at 4000 and 5000\,K, and to within about 3\% from $g$ to $K_s$ at 3000\,K. With it, the models are redder: at 4000--5000\,K, the $u$-band flux is about 20\% lower, the $r$, $i$, and $z$ fluxes are 4--10\% higher, and the $H$ and $K_s$ fluxes are up to 16\% lower than in the \citet{Tremblay2011} models. \citet{Kilic2026} found a similar shift in the Montreal models: adding the change in their corrected $0.6\,M_\odot$ cooling track to the \citet{Tremblay2011} colors reproduces our $g-z$ to within 0.01\,mag at 4000--5000\,K. At $3000\,$K, \textsc{OpenWD} predicts about half the GALEX NUV flux of both reference grids, most likely reflecting differences in the treatment of the Ly$\alpha$ red wing. However, this tension is ultimately academic, because all models predict negligible flux in the UV. In the near-infrared at 3000\,K, where the two reference grids differ by about 40\% in $K_s$, \textsc{OpenWD} lies between them.

\subsection{Helium atmospheres: DB WDs}
\label{sec:db}

The DB module calculates a homogeneous, pure-helium LTE atmosphere and emergent spectrum. Its atmospheric structure is solved with the same adaptive trust-region algorithm described for the DA module, but with ML2/$\alpha=1.25$, following the convention adopted in the Montreal DB analyses \citep{Beauchamp1999,Bergeron2011}. The helium EOS simultaneously solves the He~I, He~II, and He~III ionization equilibria and charge neutrality. Hummer--Mihalas occupation probabilities truncate the He~I and He~II partition functions through $n=40$, with the correlated Q-MHD microfield distribution of \citet{Nayfonov1999}. For neutral perturbations we use the Hummer--Mihalas hard-sphere radius $r_n=r_B n_{\rm eff}^2a_0/Z$, where $Z$ is the effective nuclear charge, with $r_B=0.5$ as for hydrogen (Section~\ref{sec:da}). The same occupation probabilities enter the level populations, line survival factors, and dissolved-level pseudo-continua.

The continuum opacity includes He~I and He~II bound--free absorption, He~II/He~III and He$^-$ free--free absorption, the symmetric He--He$^+$ continuum, and dissolved-level opacity. Electron scattering and neutral-He Rayleigh scattering are treated separately in the source function. For He$^-$ free--free absorption we interpolate the tabulation of \citet{John1994} over $1400\leq T\leq10{,}080$\,K and $0.5063\leq\lambda\leq15.1878\,\micron$, and use its long-wavelength asymptote beyond the tabulated wavelengths. At shorter wavelengths or outside this temperature range, we use the Carbon--Gingerich polynomial representation of the calculation by \citet{JohnSeaton1968,CarbonGingerich1969}. The optical He~I spectrum contains 36 transitions represented by the corrected, normalized, Doppler-convolved, line-dissolved ``B25'' tables of \citet{Tremblay2026Theory}, which update the semi-analytical profiles of \citet{Beauchamp1997}. Neutral-He van der Waals broadening is added using the classical prescription of \citet{Unsold1955}. The ground-state He~I resonance series is included in the atmospheric blanketing. For He~II we use the Sch\"oning--Butler profile tables from SYNSPEC where available and hydrogenically scaled unified profiles for the remaining members. Our approximations become unsuitable at $T_{\rm eff}\gtrsim 40,000$\,K, where NLTE effects become important. 

\begin{figure*}[t]
    \centering
    \includegraphics[width=0.95\textwidth]{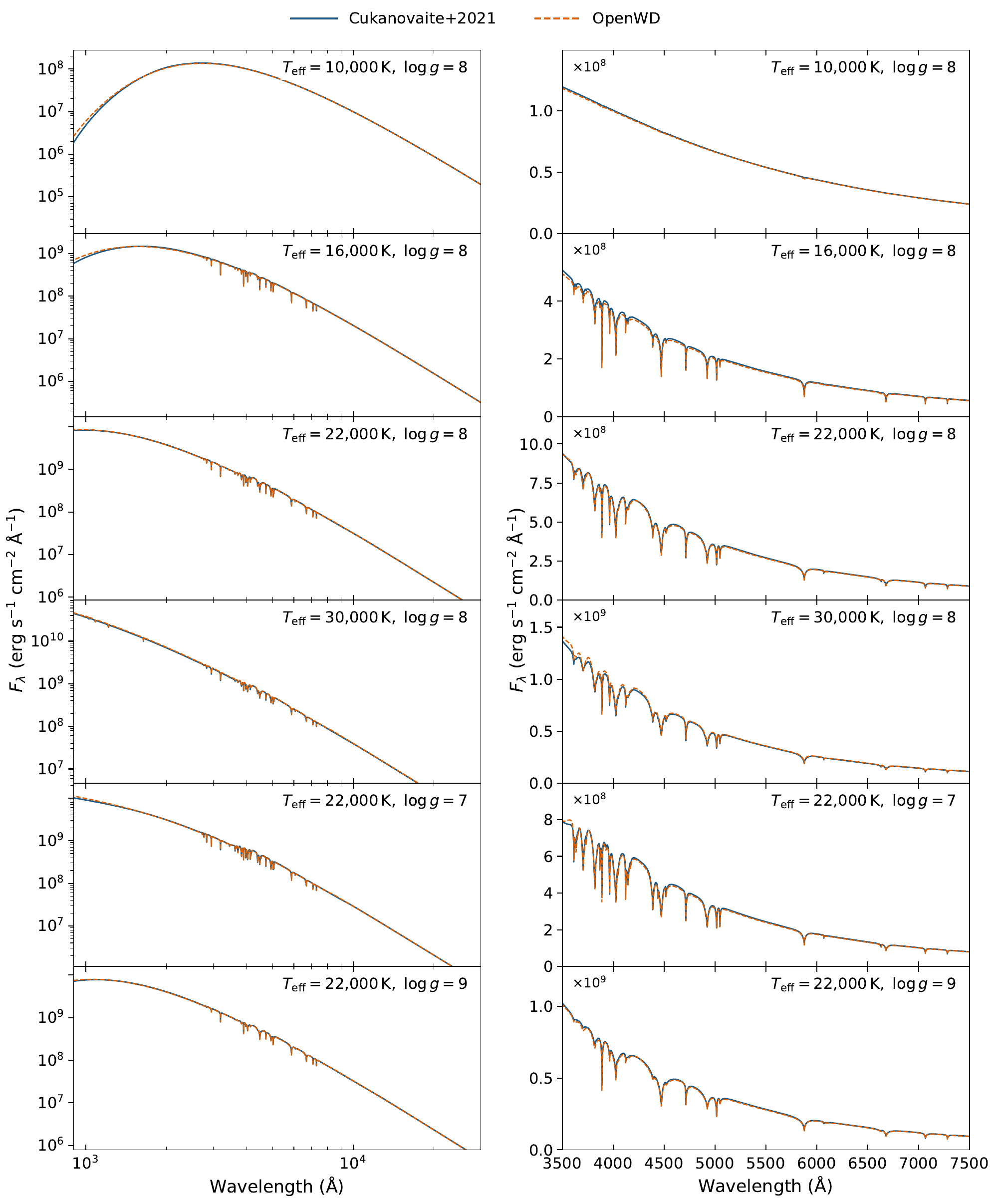}
    \caption{Comparison of DB models calculated with OpenWD (orange dashed curves) and the DB grid from \citet{Cukanovaite2021} (blue curves). Left column shows the 900--30,000~\AA{} UV--IR spectral-energy distribution; right column shows the optical He~I spectrum. OpenWD reproduces the grid reasonably well over a broad range of $T_{\rm eff}$ and $\log g$.}
    \label{fig:db_tremblay_grid}
\end{figure*}

Figure~\ref{fig:db_tremblay_grid} compares OpenWD models with the one-dimensional ML2/$\alpha=1.25$ Montreal/Tremblay pure-helium grid from \citep{Cukanovaite2021}. We select four temperatures at $\log g=8$, spanning the cool convective regime, the maximum strength of the optical He~I spectrum, and the hotter regime where He~I lines become weaker, as well as two additional gravities at $22{,}000\,$K. Agreement is again encouraging.

\begin{figure*}[t]
    \centering
    \includegraphics[width=0.95\textwidth]{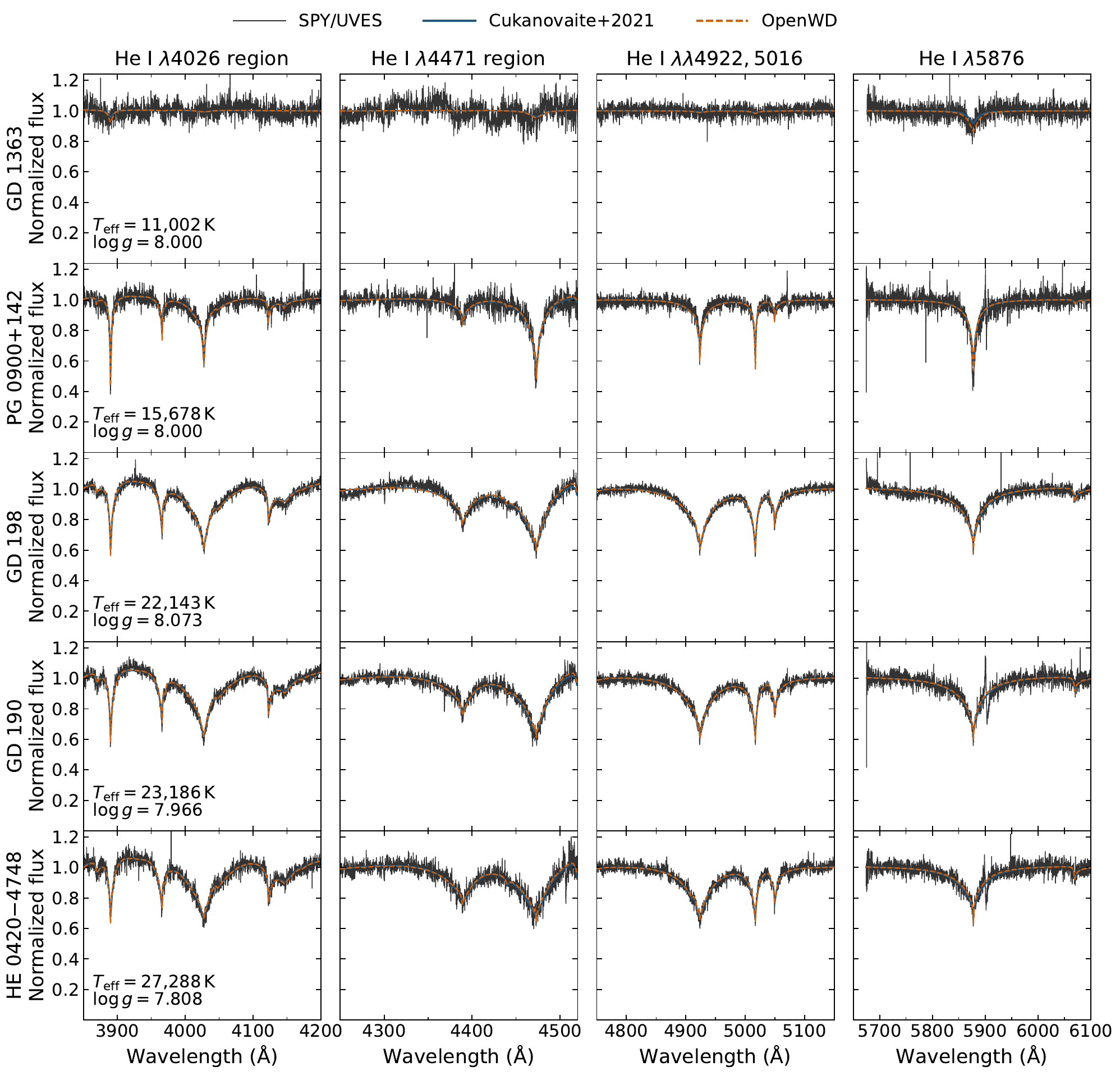}
    \caption{Locally normalized optical He~I profiles for five observed DB WDs (gray), compared with the \citet{Cukanovaite2021} pure-helium grid (blue) and OpenWD models (orange dashed curves). Both sets of models are in fairly good agreement with the data, with the residuals dominated by data artifacts and imperfect normalization. }
    \label{fig:db_spy_helium}
\end{figure*}

Figure~\ref{fig:db_spy_helium} makes the corresponding test against observed line profiles. We use five DB WDs from the SPY UVES sample and adopt the atmospheric parameters reported by \citet{VossEtAl2007}. At each star's exact $T_{\rm eff}$ and $\log g$, we bilinearly interpolate the \citet{Cukanovaite2021} DB grid to the reported parameters and compute an OpenWD model from scratch. Both sets of model spectra are convolved to $R=18{,}500$ and normalized with the same local continuum fit as the observations. The observed sample spans the onset of visible He~I at $11{,}002\,$K, the $15{,}000$--$16{,}000\,$K regime in which neutral broadening and convection are especially important, the broad strong-line regime at $22{,}000$--$23{,}000\,$K, and the hotter weakening regime at $27{,}288\,$K. The agreement of both calculations with the observed line profiles is generally good, with the largest residuals likely dominated by imperfect normalization.

\subsubsection{Cool DBs}
\label{sec:cool_dB}

At low $T_{\rm eff}$, helium-atmosphere photospheres become dense enough that the dilute-gas treatment described above is inadequate (see Section~\ref{sec:cool_dz} for details).  \textsc{OpenWD} then switches\footnote{The switch occurs when a gray-atmosphere estimate of the photosphere is neutral and non-ideal effects change its density by more than 5\%; at $\log g = 8$ this occurs below $T_{\rm eff}\approx 8{,}500\,$K.} automatically to a dense-helium treatment.  In this treatment, the bulk density, internal energy, and adiabatic gradient come from the He-REOS.3 EOS \citep{Becker2014}. The trace ionization (He$^+$ and free electrons) is solved at this density and includes non-ideal chemical-potential corrections from integral-equation fluid calculations, and the ions are divided between bound He$_2^+$ molecular ions and free He$^+$. The continuum adds the dense-fluid correction to He$^-$ free--free absorption described in Section~\ref{sec:cool_dz}, He$_2^+$ bound--free and He--He$^+$ free--free absorption \citep{Stancil1994}, collision-induced absorption in the infrared \citep{Kowalski2014}, and Rayleigh scattering corrected for the dense fluid's structure factor.

\begin{figure}
    \centering
    \includegraphics[width=\columnwidth]{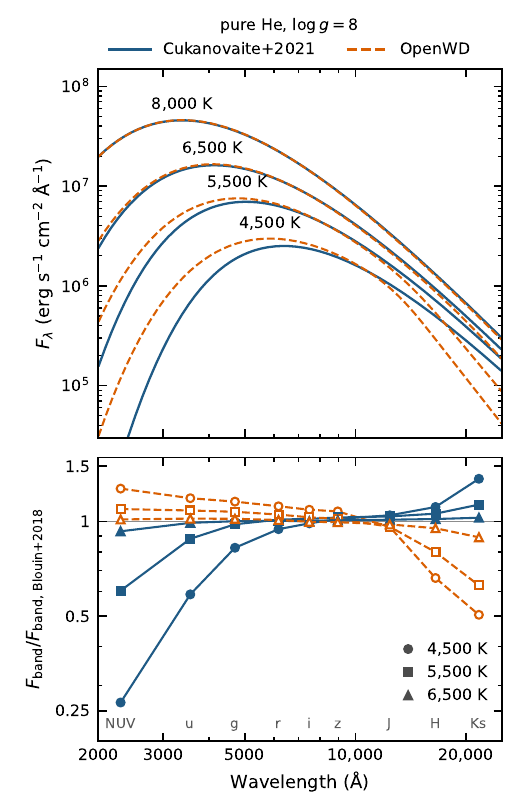}
    \caption{Cool helium-atmosphere models at $\log g=8$. \emph{Top:} spectral energy distributions from \textsc{OpenWD} (orange dashed) and \citet{Cukanovaite2021} (blue solid). \emph{Bottom:} band-averaged flux of each model relative to the dense-fluid models of \citet{Blouin2018DZ}. In the ultraviolet and blue optical, the \textsc{OpenWD} models agree better with \citet{Blouin2018DZ}; in the near-infrared, the \citet{Cukanovaite2021} models do.}
    \label{fig:db_cool_dense}
\end{figure}

Down to $T_{\rm eff}\approx 6{,}500\,$K, our models agree with the 1D models of \citet{Cukanovaite2021} to within a few per cent between 3000\,\AA\ and 1.2\,$\mu$m. At lower $T_{\rm eff}$, \textsc{OpenWD} models become systematically bluer than the \citet{Cukanovaite2021} models. We suspect this is because the \citet{Cukanovaite2021} models assume ideal-gas ionization and omit dense-fluid corrections to the equation of state and opacities. To better understand this disagreement, we also compare with synthetic photometry from the dense-fluid models of \citet{Blouin2018DZ} (Figure~\ref{fig:db_cool_dense}). In the UV and optical, \textsc{OpenWD} agrees better with \citet{Blouin2018DZ}: at 5000\,K, our GALEX NUV and SDSS $u$ magnitudes are within 0.15\,mag of theirs, while the \citet{Cukanovaite2021} models are fainter by 1.0 and 0.3\,mag. In the near-infrared, the \citet{Cukanovaite2021} models agree better with \citet{Blouin2018DZ}: at 5000\,K our $H$ and $K_s$ magnitudes are 0.4 and 0.7\,mag fainter than those of \citet{Blouin2018DZ}, compared with differences of at most 0.25\,mag for \citet{Cukanovaite2021}. Most of the infrared difference with \citet{Blouin2018DZ} comes from the strength of pressure ionization. 

\citet{Blouin2018DZ} adopt the ionization model of \citet{Kowalski2007}, which corresponds to an effective ionization energy of $\approx 16\,$eV near $1\,$g\,cm$^{-3}$, whereas ours is $\approx 19$--$21\,$eV. With the \citet{Kowalski2007} ionization strength, \textsc{OpenWD} reproduces the \citet{Blouin2018DZ} photometry to within 0.1\,mag from the NUV to $K_s$. Observations of the infrared-faint WD LHS~1126 appear to suggest weaker ionization, closer to the \textsc{OpenWD} prediction. However, observations in this regime are scarce, and the dense-helium opacities involved are untested at these densities, so it remains unclear which treatment is more reliable.

\subsection{Mixed hydrogen--helium atmospheres: DAB and DBA WDs}
\label{sec:dab}

The DAB module calculates a homogeneous hydrogen--helium LTE atmosphere for specified $T_{\rm eff}$, $\log g$, and $\log[N({\rm H})/N({\rm He})]$. ``DAB'' and ``DBA'' spectra are handled by the same code; the different labels describe whether hydrogen or helium lines are stronger. The shared, charge-neutral EOS simultaneously solves the H~I, H~II, He~I, He~II, and He~III ionization equilibria, together with H$^-$, H$_2$, H$_2^+$, H$_3^+$, and HeH$^+$ chemical equilibrium. The molecular abundances follow mass-action (Saha-like) dissociation equilibria with ideal-gas equilibrium constants, except that in helium-rich mixtures [$N({\rm He})/N({\rm H})\geq100$] the H$_2$ dissociation equilibrium includes the density- and temperature-dependent shift calculated by \citet{Kowalski2006H2}, applied only within its tabulated range ($2000$--$8000\,$K, $\rho_{\rm He}\leq2\,{\rm g\,cm^{-3}}$).

Both elements contribute self-consistently to the pressure, mass density, thermodynamic derivatives, occupation probabilities, opacity, and temperature structure. We default to the Hummer--Mihalas/Q-MHD non-ideal treatment, and ML2 convection with $\alpha=1.25$. The continuum and line opacity combines the hydrogen and helium physics described in Sections~\ref{sec:da} and~\ref{sec:db}, supplemented at low temperature by H$_2$ photoabsorption and H$_2$--H$_2$, H$_2$--He, and H--He collision-induced absorption. The H$_2$--He coefficients are from \citet{Jorgensen2000}, and the atomic H--He coefficients are from \citet{GustafssonFrommhold2001}. Optical He~I lines use the B25 profiles with Uns\"old neutral-He broadening. Balmer lines include the charged-particle profiles of \citet{Tremblay2009}, neutral-hydrogen self broadening, and an approximate neutral-He impact width. The choice of line profiles for Balmer and Lyman lines exactly follows the DA module (i.e., there are no unified H--He Lyman and Balmer line profiles).

\begin{figure*}[t]
    \centering
    \includegraphics[width=0.95\textwidth]{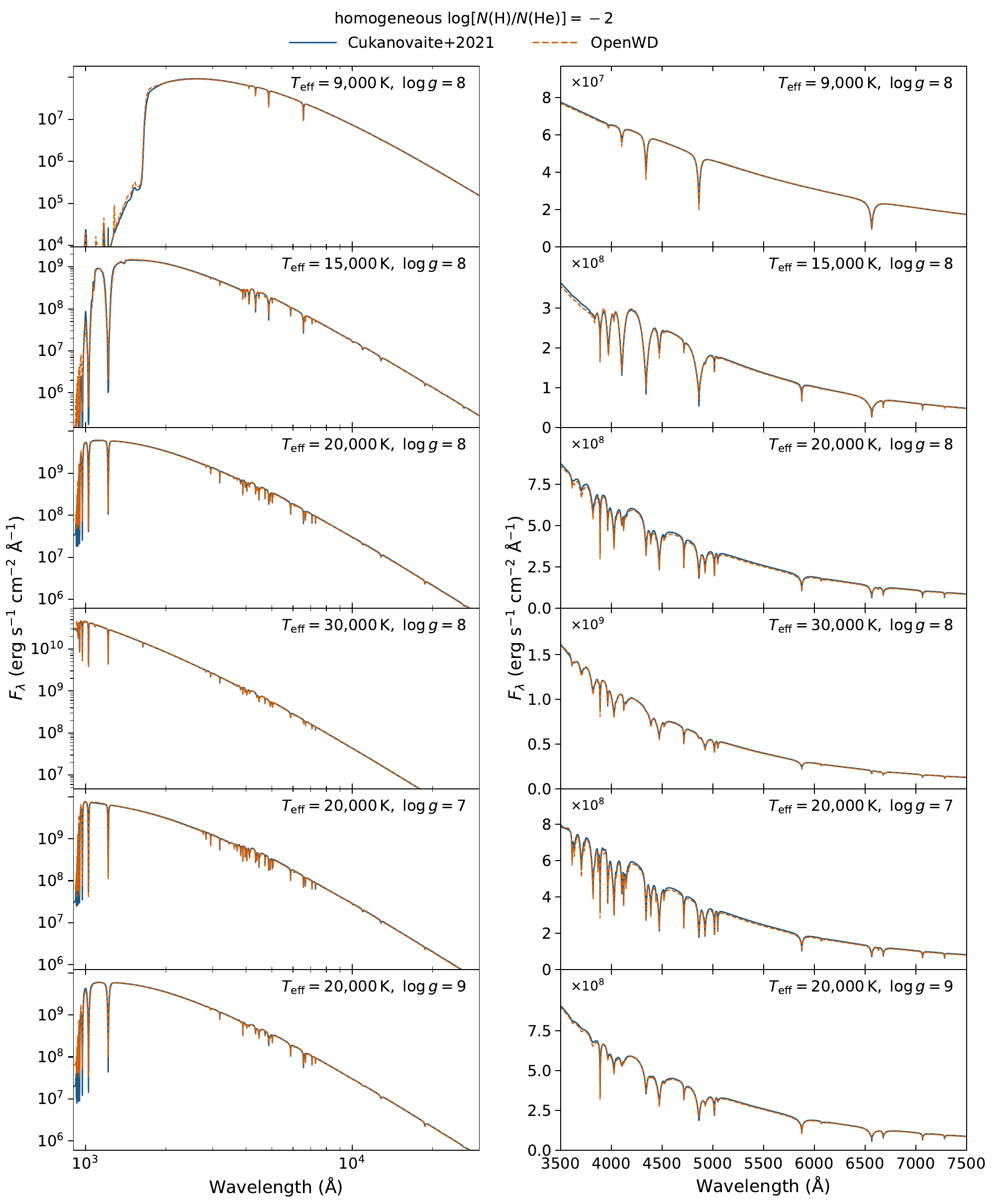}
    \caption{Comparison of mixed hydrogen--helium models at $\log[N({\rm H})/N({\rm He})]=-2$, calculated with OpenWD (orange dashed curves) and the DB/DBA models of \citet{Cukanovaite2021} (blue curves). Left column shows the 900--30,000~\AA{} UV--IR spectral-energy distributions; right column shows optical hydrogen and helium spectra. Agreement between the two sets of models is good over a broad range of $T_{\rm eff}$ and $\log g$.}
    \label{fig:dab_montreal_grid}
\end{figure*}

Figure~\ref{fig:dab_montreal_grid} compares six OpenWD models at $\log[N({\rm H})/N({\rm He})]=-2$ with the DBA models from \citet{Cukanovaite2021}. The sequence spans $9000$--$30{,}000\,$K at $\log g=8$ and $\log g=7$--9 at $20{,}000\,$K. As with the DB models, agreement with the  \citet{Cukanovaite2021} grid is broadly satisfactory.

\subsection{Metal-polluted atmospheres: DZ, DAZ, and DBZ WDs}
\label{sec:dz}

The DZ module extends the hydrogen and helium atmosphere calculation to a homogeneous mixture with user-specified metal abundances, expressed as $\log[N(Z)/N({\rm He})]$ or $\log[N(Z)/N({\rm H})]$. At every trial temperature structure, all included ion stages share a single electron density, and the ionization balance and charge-neutrality equation are solved again. Metal-donated electrons thus affect the continuum opacity, so that metal blanketing and the accompanying redistribution of flux can alter the temperature structure. We use the same adaptive atmosphere solver described in Section~\ref{sec:numerical_solution}, with ML2/$\alpha=0.7$ for hydrogen-dominated models and ML2/$\alpha=1.25$ for helium-dominated models. The metal ionization equilibria are solved together with the host EOS: the occupation-probability hydrogen EOS in hydrogen-dominated models, including H$_2$, H$_2^+$, H$^-$, and H$_3^+$ in cool atmospheres, and the non-ideal helium EOS in helium-dominated models.

Any of C, N, O, F, Ne, Na, Mg, Al, Si, P, S, Ar, Ca, Sc, Ti, V, Cr, Mn, Fe, Co, Ni, Cu, and Zn can currently be included; each element contributes its ions from the neutral atom through charge $+3$ by default. Level energies and transition probabilities come from the ALL database \citep{vanHoof2018}, with the additions described in Section~\ref{sec:line_lists}. Atomic masses and ionization energies come from the NIST Atomic Spectra Database \citep{NISTASD}.

In helium-dominated models, we lower the first ionization potentials of C, Na, Mg, Ca, and Fe by the density- and temperature-dependent depression fitted by \citet{Blouin2018DZ}, evaluated at the local helium density. The fit vanishes at low density, so it matters only in the dense photospheres of cool DZs. The depression enters the Saha equilibrium but does not shift the spectroscopic photoionization threshold.

Metals are left out of the pressure, mass density, heat capacity, adiabatic gradient, and the other thermodynamic derivatives used by the structure and convection solvers; these come from the non-ideal EOS of the dominant constituent. This is a reasonable approximation as long as the pollutants contribute negligibly to the mass and particle pressure. Metal-rich atmospheres require a composition-complete EOS (Section~\ref{sec:d6}).

The metal continuum uses the ground-state photoionization cross sections of \citet{Verner1996}. The final formal solution includes electric-dipole transitions with $f\geq10^{-4}$, up to 20,000 lines. The atmosphere calculation uses a reduced set: 1000 transitions with $f\geq0.01$ for trace-polluted mixtures, rising to 4000 or 8000 when the total metal number fraction exceeds $3\times10^{-5}$ or $10^{-4}$. Lines are ranked by the product of the elemental abundance, the largest LTE fraction of the line's ion over the depths of the initial atmosphere, $g_lf_{lu}$, the lower-level Boltzmann factor $\exp(-E_l/kT_{\rm eff})$, and the Planck function $B_\lambda(T_{\rm eff})$ at the line wavelength. The 1000 highest-ranked lines are modeled with a five-point core-and-wing stencil. The rest are modeled with a three-point core stencil. 

Most metal lines are modeled with Voigt profiles that combine thermal Doppler broadening with Lorentzian widths from radiative damping, quadratic Stark broadening by electron impacts, and van der Waals broadening by the dominant neutral perturber (He in helium-dominated and H in hydrogen-dominated atmospheres).

For most lines, the Lorentzian widths are set as follows. Radiative damping rates are taken from \citet{Kurucz2011} where available and otherwise from the summed radiative decay rates of the upper and lower levels. Electron-impact widths use the Kurucz Stark constants for lines that match a Kurucz transition and otherwise the hydrogenic $n_{\rm eff}^5$ scaling used in SYNSPEC \citep{HubenyLanz2017}. Neutral-perturber widths use the \citet{Unsold1955} approximation, except that in hydrogen-dominated atmospheres the transitions covered by \citet{Barklem2000Metals} use their neutral-H widths and temperature exponents.

A few strong lines are treated individually. The strongest Na~I, Mg~I, Mg~II, and Ca~II lines use measured or semiclassical electron-impact widths \citep{DimitrijevicSahalBrechot1990Na,DimitrijevicSahalBrechot1996Mg, Cvejic2013,Aguilera2014,Vennes2011}. For neutral helium, Ca~II H and K use laboratory widths from \citet{Hammond1975} and Mg~II h and k the ab initio widths of \citet{Allard2016MgII} Mg~I 2852~\AA{} and Ca~I 4227~\AA{} use unified-theory profiles \citep{Allard2018Mg,Blouin2019CaI}. Finally, Ca~II H and K are modeled with a non-LTE source function in the formal solution: part of their resonance extinction is treated as coherent scattering, with collisional destruction from CHIANTI rates \citep{DelZanna2021} and radiative destruction through the infrared triplet. This sharpens the cores without changing the LTE populations or the pressure-broadened wings.

\begin{figure*}[t]
    \centering
    \includegraphics[width=0.95\textwidth]{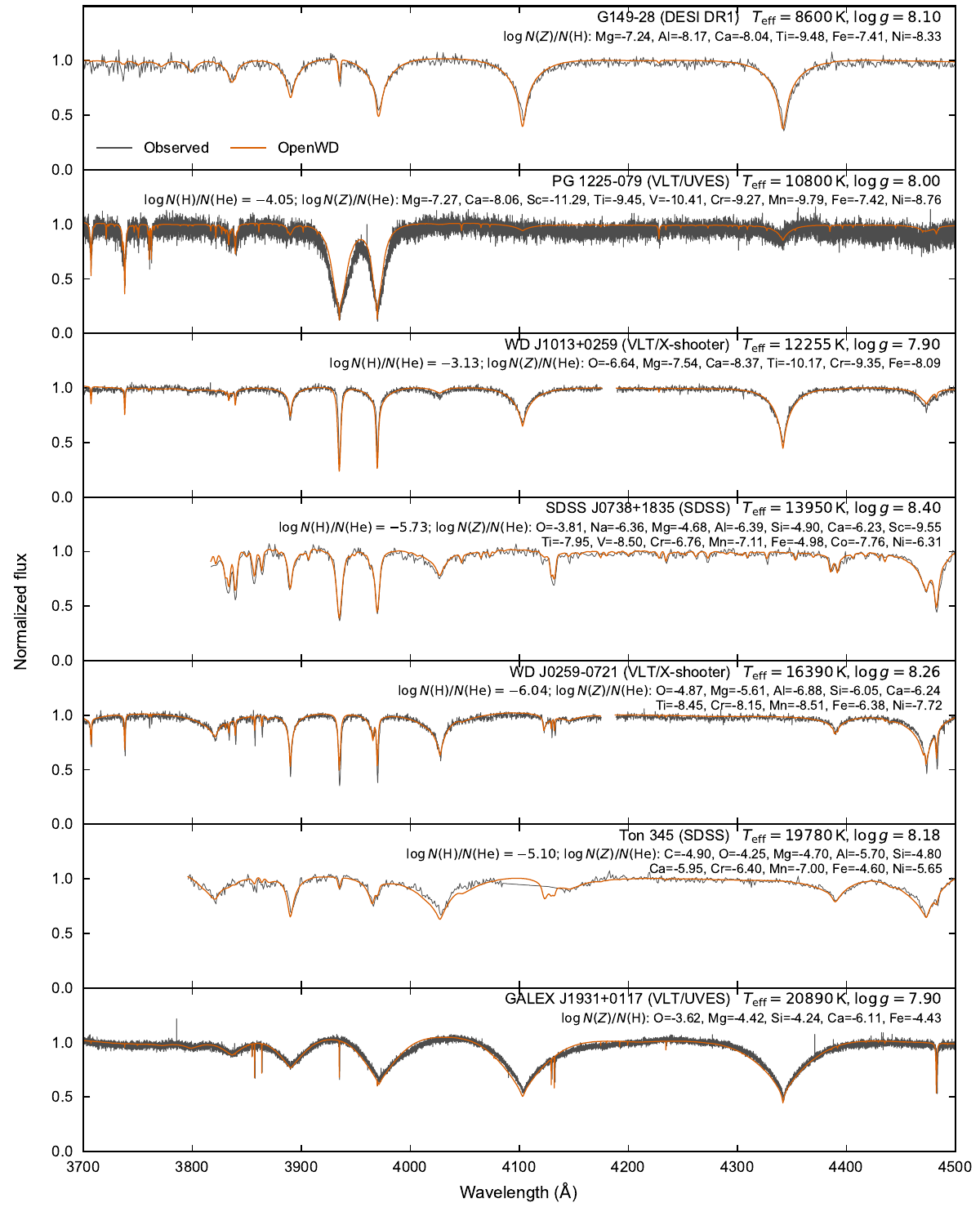}
    \caption{Observed optical spectra (gray) and \textsc{OpenWD} models (orange) for seven metal-polluted WDs, ordered by increasing $T_{\rm eff}$. The atmospheric parameters and abundances are fixed to values reported in the literature (not refit with \textsc{OpenWD}). Agreement is generally encouraging.  }
    \label{fig:dz_observed_validation}
\end{figure*}

Since few DZ WD models are publicly available, we validate \textsc{OpenWD}'s performance by comparing its predicted spectra to spectra of observed DZ WDs that have been analyzed elsewhere. Figure~\ref{fig:dz_observed_validation} compares \textsc{OpenWD} models with observed spectra of seven WDs, using the atmospheric parameters and abundances of G149-28 \citep{Zuckerman2011}, PG~1225-079 \citep{Klein2011}, SDSS~J0738+1835 \citep{Dufour2012}, Ton~345 \citep{Wilson2015}, GALEX~J1931+0117 \citep{Vennes2011}, and WD~J1013+0259 and WD~J0259-0721
\citep{Izquierdo2023}. Text within each panel lists the instrument, adopted $T_{\rm eff}$ and $\log g$, and photospheric number abundances relative to the dominant constituent. Models are convolved to the approximate resolution of each observation: $R=2000$ for DESI, $R=19{,}540$ for the PG~1225-079 UVES spectrum, $R=5453$ for the X-shooter UVB spectra, FWHM $=2.23$ and $2.57$~\AA{} for the SDSS spectra of SDSS~J0738+1835 and Ton~345, and $R=40{,}970$ for the GALEX~J1931+0117 UVES spectrum. \textsc{OpenWD} reproduces most of the observed metal features well: the most conspicuous disagreements between models and data are in the broad Balmer lines of the DAZ WD GALEX~J1931+0117, which are likely due to imperfect continuum normalization. In addition, the strong Ca II H \& K lines in PG~1225-079 are somewhat weaker in the model than in the data. 

\begin{figure*}[t]
    \centering
    \includegraphics[width=0.95\textwidth]{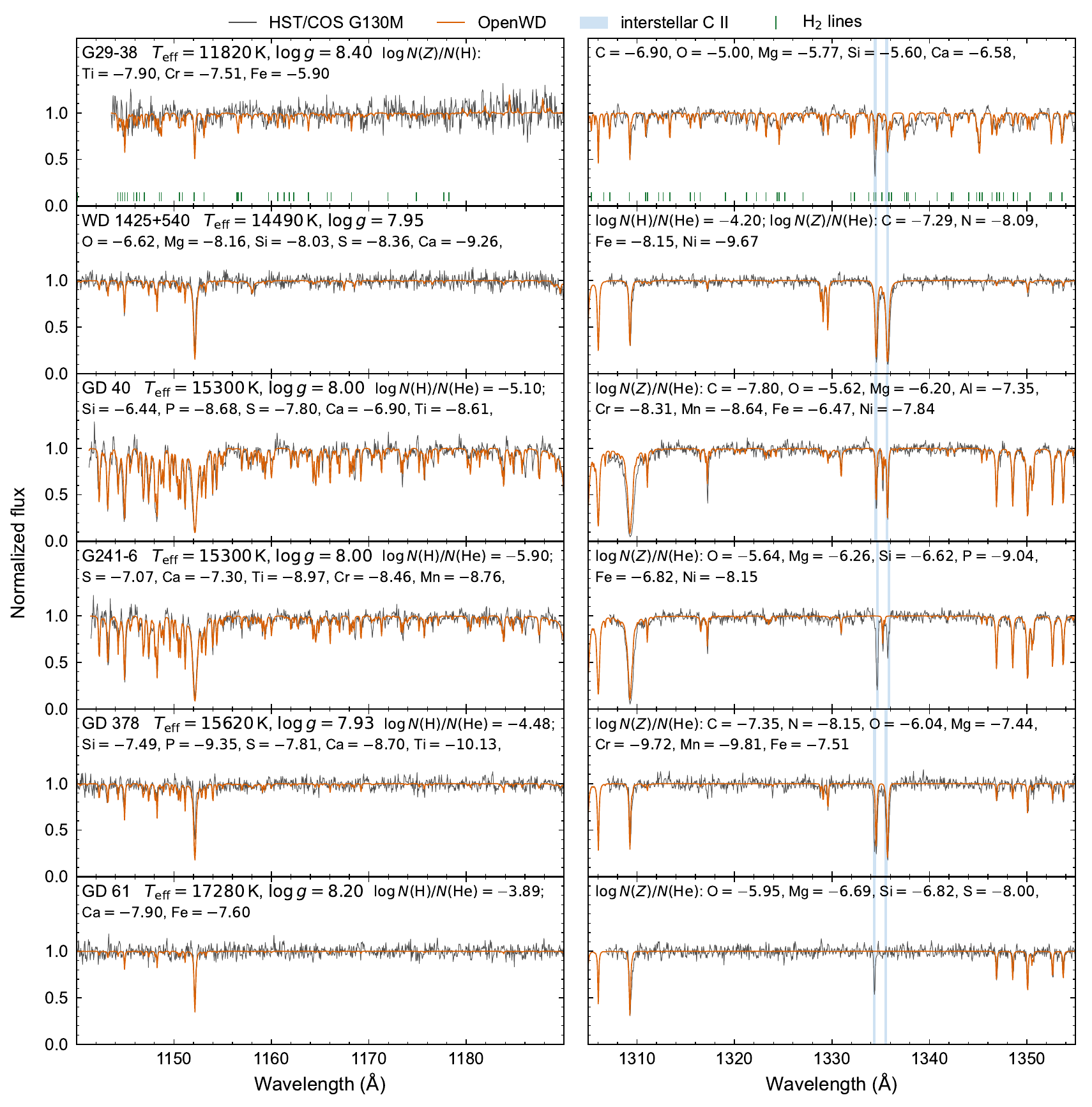}
    \caption{Observed HST/COS G130M far-ultraviolet spectra (gray) and \textsc{OpenWD} models (orange) for six metal-polluted WDs, ordered by increasing $T_{\rm eff}$. Parameters and detected abundances are fixed to the literature values listed in each panel. Blue bands mark interstellar C~II lines, which can blend with photospheric C~II; green ticks in the top panel mark H$_2$ lines in G29-38.}
    \label{fig:dz_uv_validation}
\end{figure*}

Figure~\ref{fig:dz_uv_validation} extends the DZ validation to the far UV, where the density of metal lines is higher than in the optical. The figure shows archival HST/COS G130M spectra of six polluted WDs, again with $T_{\rm eff}$, $\log g$, and the detected abundances fixed to published values: G29-38 \citep{Xu2014}, WD~1425+540 \citep{Xu2017}, GD~40 and G241-6 \citep{Jura2012}, GD~378 \citep{Klein2021}, and GD~61 \citep{Farihi2013}. The models are convolved with the wavelength-dependent COS line-spread function and shifted to each star's photospheric velocity; both data and models are binned to about one resolution element (six pixels).

The two windows shown in the plot cover the Fe, Si, and C line forest near 1150~\AA{} and Si~II~1309, C~II~1335, and Si~II~1346--1350~\AA{}. In the cool DAZ G29-38, most of the narrow model features near 1305--1355~\AA{} are H$_2$ Lyman and Werner lines (Section~\ref{sec:line_lists}; these are due to molecular hydrogen, not metals). Agreement with the data is again generally good. This is also generally true for other regions of the spectra not shown in the Figure. The most significant model-data disagreements we identified are in the wings of the Si II 1260-1265 lines in GD 40 and G241-6, which are stronger in the data than in the model. A similar but weaker tension was identified by \citet{Jura2012}. We regard this as a non-catastrophic failure, since the large number of weaker available Si II lines are still suitable for measuring the Si abundance.  

\subsubsection{Cool DZs}
\label{sec:cool_dz}

Cool DZs ($T_{\rm eff}\lesssim 8000\,$K) have sufficiently dense photospheres that several of the approximations made in the modeling of warmer WDs break down \citep[e.g.][]{KowalskiSaumon2006, Blouin2018DZ}. At high densities, the spacing between neutral atoms and molecules approaches their size, so the gas no longer behaves ideally, and molecules and collision-induced absorption become important opacity sources. Free electrons scatter from many correlated atoms rather than from one at a time, and each absorber interacts with several neighboring perturbers at once, so line profiles computed in the impact or binary-collision limits no longer apply. These effects are strongest in helium-dominated atmospheres, whose low continuum opacity places the photosphere at much higher densities. In cool helium-dominated DZs, the optical spectrum is often shaped by a handful of strong, pressure-broadened metal lines, whose wings can absorb a large fraction of the optical flux. We describe the modeling of these effects in \textsc{OpenWD} below.

\textit{Equation of state.} In helium-dominated models, helium ionization and the ideal pressure come from the Hummer--Mihalas EOS used for DBs (Section~\ref{sec:db}), and the ab initio He-REOS.3 table \citep{Becker2014} supplies only the non-ideal excess over it. The excess Gibbs potential is built from the table's densities on its neutral isotherms ($T\leq20{,}000\,$K), and the density, heat capacity, and adiabatic gradient all follow from this one smooth function. The excess is faded out where helium ionizes and at low pressure. Hydrogen-dominated models, including cool DAZs, keep the DA equation of state (Section~\ref{sec:da}) without dense-fluid corrections, because their higher continuum opacity keeps the photosphere at lower densities.

\textit{He$^-$ free--free absorption.} In a dense fluid, a free electron scatters coherently from many correlated He atoms, which reduces the free--free absorption relative to that of independent electron--atom encounters. Following \citet{Iglesias2002}, we scale the dilute-gas coefficient by a correction factor computed from the static structure factor of the helium fluid, which we obtain with the Rogers--Young closure \citep{RogersYoung1984} for the He--He potential of \citet{RossYoung1986}. %

\textit{Unified line profiles.} At high densities, the wings of the strongest metal lines are formed during close encounters between absorbers and surrounding He atoms, when the transition energy is shifted by the interaction. The impact approximation, which assumes brief, weak collisions, describes only the line core, and the quasi-static approximation describes only the far wings; neither captures the satellite bands that appear where the absorber--He interaction potentials have extrema. The unified theory of pressure broadening \citep{AllardKielkopf1982,Allard1999} treats the core and wings within a single framework, computing the profile directly from the absorber--He interaction potentials and transition dipole moments. We computed unified profiles for Ca~II H and K, Mg~II h and k, and Na~I~D from published ab initio potentials and dipoles \citep{AllardAlekseev2014,Hollands2017,Allard2016Mg,Allard2016MgII,Allard2023NaHe}. 
Mg~I~2852 and Ca~I~4227 use the published profiles of \citet{Allard2018Mg} and \citet{Blouin2019CaI}.

\textit{Level populations.} Neighboring He atoms destroy the most extended metal orbitals, which we describe with the Hummer--Mihalas excluded-volume occupation probability for neutral perturbers \citep{Hummer1988}. We apply it only to Rydberg levels (those larger than the $n^*=4$ orbital of a neutral atom). For compact, low-lying levels, a nearby He atom instead forms a transient quasi-molecule, whose effect is already captured by the pressure-broadened line profile. %

\begin{figure*}[t]
    \centering
    \includegraphics[width=0.95\textwidth]{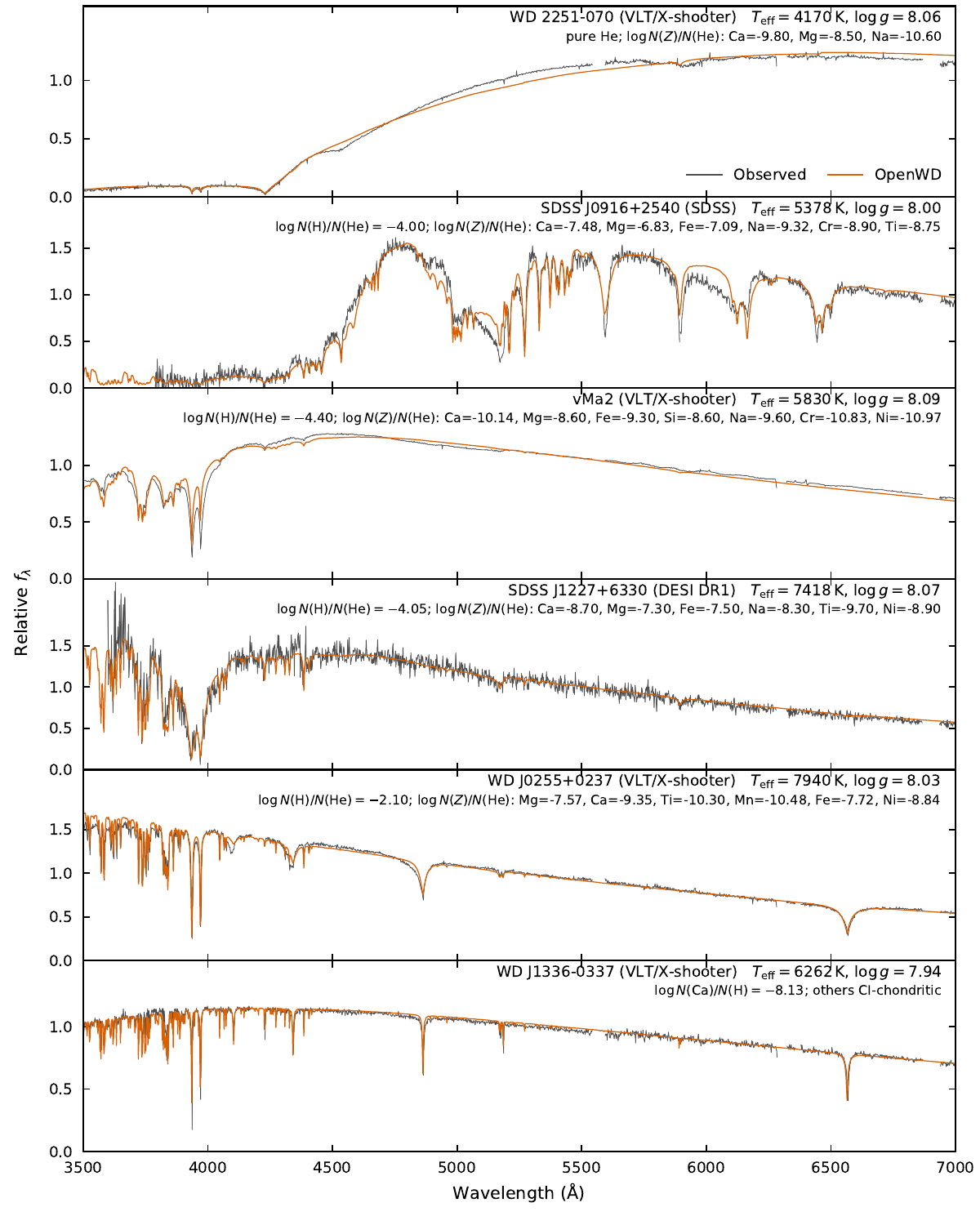}
    \caption{Observed optical spectra (gray) and \textsc{OpenWD} models (orange) for six cool DZs. The first five objects have helium-dominated atmospheres, while the last is hydrogen-dominated. Atmospheric parameters and abundances are fixed to the literature values listed in each panel (Section~\ref{sec:cool_dz}). \textsc{OpenWD} broadly reproduces the shapes of the observed spectra, although many features are imperfectly modeled. }
    \label{fig:dz_cool_validation}
\end{figure*}

We validated the cool DZ module by comparing its predicted optical spectra to observations of about a dozen polluted WDs with $T_{\rm eff}=4000$--8000\,K. Figure~\ref{fig:dz_cool_validation} presents six of these comparisons. As in other validation figures, atmospheric parameters and abundances are fixed to published values, and only the elements listed in each panel are included. Where possible, all parameters for a star are taken from a single analysis: SDSS~J0916+2540 from \citet{Hollands2017}, vMa2 (van Maanen's star) from \citet{OBrien2026}, and WD~J0255+0237 from \citet{Izquierdo2026}. For two stars, no single analysis provides every input, so we combine sources. For WD~2251-070, we adopt the $T_{\rm eff}$, $\log g$, and Ca abundance of \citet{Blouin2019CaI}, whose fit to Ca~I~4227 uses the same unified profile adopted here; that analysis measured only Ca, so we take Mg and Na from \citet{OBrien2026}.\footnote{\citet{OBrien2026} also measured the Ca abundance and found a significantly lower value of -10.6, compared to -9.8 reported by \citet{Blouin2019CaI}.} For SDSS~J1227+6330, we adopt the $T_{\rm eff}$ and $\log g$ of \citet{Coutu2019} and the abundances measured by \citet{Swan2023}. For the cool DAZ WD~J1336-0337, we adopt the photometric $T_{\rm eff}$ and $\log g$ and the Ca abundance of \citet{Kilic2026}, with other metals in CI-chondritic ratios to Ca, as assumed in that analysis.

The models reproduce the overall shapes of the observed spectra, including the strong suppression of the blue flux in the coolest and most metal-rich objects, and the strengths of most metal lines. Many features are not matched in detail at the adopted parameters, particularly the wings of the strongest lines in the coolest and most metal-rich stars. Nevertheless, the agreement is substantially better than with models that omit the dense-helium physics described above.%

\subsection{Hot hydrogen--helium atmospheres: DO and DAO WDs}
\label{sec:do_dao}

The DO/DAO module extends the hydrogen--helium models to hot atmospheres ($T_{\rm eff} \gtrsim 40,000$\,K), where departures from LTE become important. DO models have helium-dominated atmospheres (potentially including metals, but not hydrogen), while DAO models have a hydrogen-helium mixture specified by $\log_{10}[N({\rm H})/N({\rm He})]$. The latter can effectively model hot DAs in the hydrogen-dominated limit.

In LTE, the population of every atomic level follows from the local temperature and density through the Saha and Boltzmann equations. This is a good approximation when collisions, which drive the populations toward thermal equilibrium, dominate the transition rates. In hot WDs, the radiation field in the photosphere is intense and the densities are relatively low, so photoexcitation and photoionization rates can be comparable to or greater than collisional rates. The populations then depend on the radiation field, which is set non-locally by the whole atmosphere. NLTE models replace the Saha--Boltzmann relations with statistical equilibrium: for each explicitly modeled level, the total rate into the level, summed over all radiative and collisional transitions, balances the total rate out. Because the transition rates depend on the radiation field, and the radiation field depends on the populations through opacity and emissivity, the rate equations must be solved together with radiative transfer and the energy equation. \textsc{OpenWD} borrows this basic formulation with NLTE codes such as TLUSTY \citep{HubenyLanz1995,HubenyLanz2017} and TMAP \citep{Werner2003TMAP}, and takes its model atoms and much of its atomic data from TLUSTY.

The temperature and NLTE populations are solved simultaneously with the trust-region algorithm described in Section~\ref{sec:numerical_solution}. Hydrogen and helium share a single radiation field, with overlapping opacity and a single electron-scattering contribution. The temperature at each depth is set by requiring the net radiative heating in Equation~\eqref{eq:radiative_heating} to vanish, with $\eta^{\rm th}_\lambda$ computed from the NLTE level populations. The electron density and gas pressure come from the LTE equation of state at the relevant temperature, without feedback from the NLTE ionization fractions.  

The model atom specifies which levels are treated explicitly. Fine-structure levels of the same configuration and spin are grouped into a \emph{term} (e.g.\ He~I 2p\,$^3$P), and in hydrogenic ions, where states with the same principal quantum number $n$ are nearly degenerate, all states of a given $n$ are grouped into a \emph{shell}. Closely spaced excited levels can be merged into a single \emph{superlevel}. The default He~I atom is TLUSTY's 14-level atom: the five lowest terms (1s$^2$\,$^1$S, 2s\,$^3$S, 2s\,$^1$S, 2p\,$^3$P, and 2p\,$^1$P) are explicit, the $n=3$--5 states form separate singlet and triplet superlevels, and $n=6$--8 form single superlevels combining both spins. He~II is represented by hydrogenic shells through $n=32$, and fully ionized helium (He~III). Mixed H/He models add H~I shells through $n=8$ by default (up to 20 can be selected) and ionized hydrogen (H~II). Hydrogen electron-impact rates use convergent close-coupling cross sections through $n=8$ and TLUSTY/Mihalas prescriptions at larger $n$. He~I collision fits, and the default hydrogenic He~II rates, are adapted from TLUSTY \citep{HubenyLanz2017}. A few transitions with no computed radiation field -- such as high hydrogen lines without tabulated Stark profiles -- have their radiative rates evaluated with the local Planck function, $J_\nu=B_\nu(T)$. Tabulated profiles are again used for strong lines: for He~I, the computer-simulation profiles of \citet{Tremblay2026Theory}; for He~II, the tables of  \citet{SchoningButler1989}; and for hydrogen, the Stark profiles of \citet{Tremblay2009}.
 
Because the NLTE equations are strongly nonlinear, \textsc{OpenWD} first converges the atmospheric structure under LTE and then introduces NLTE gradually, a standard strategy for constructing NLTE models \citep[e.g.][]{Auer1969, HubenyLanz2017}. The NLTE contribution is raised from 0 to 1 in 5-10 steps, with the atmosphere re-converged at each step.

\begin{figure*}[!t]
    \centering
    \includegraphics[width=0.95\textwidth]{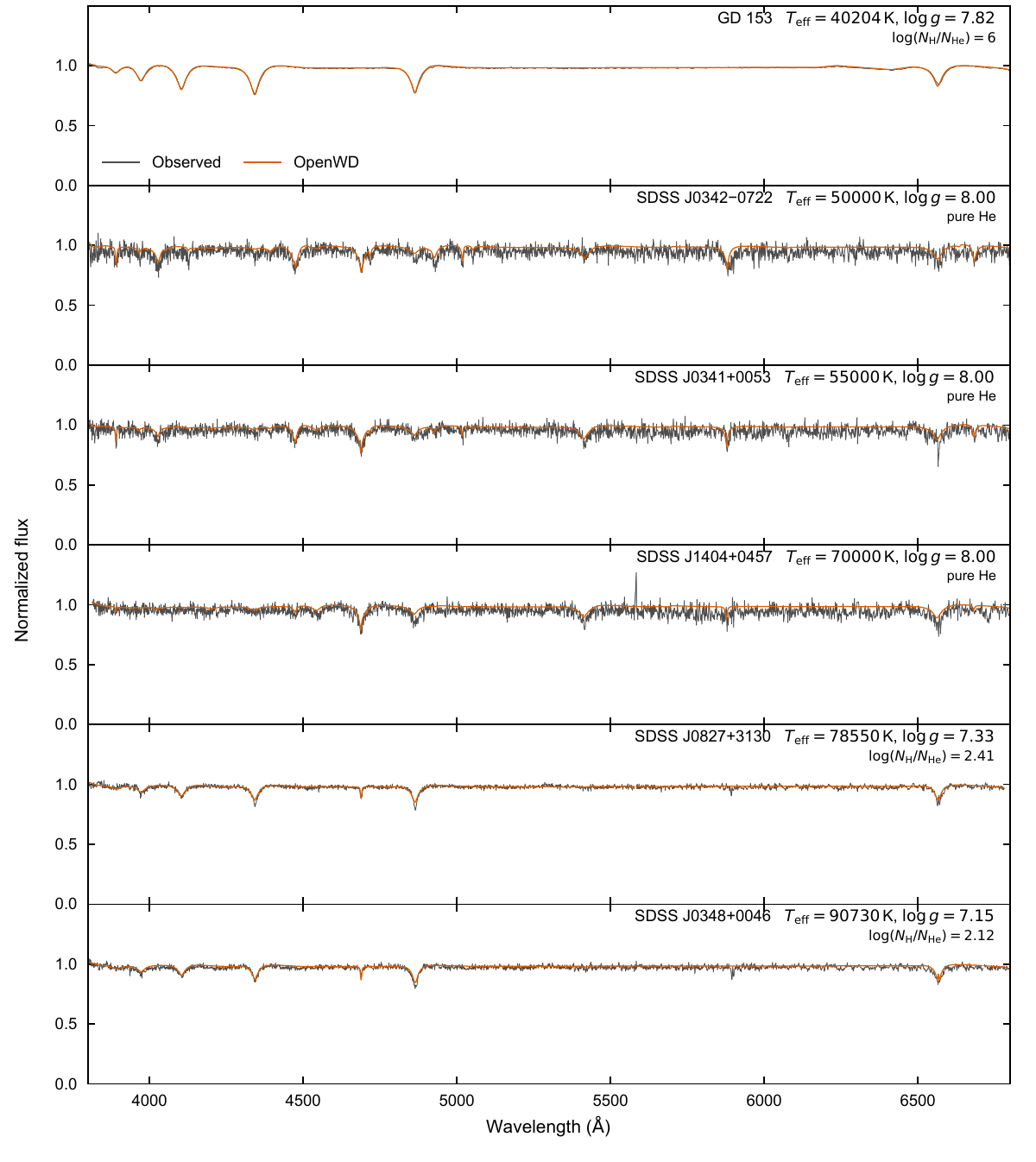}
    \caption{Observed optical spectra (gray) and \textsc{OpenWD} predictions (orange) for six hot DO and DAO WDs, ordered by increasing effective temperature. Atmospheric parameters and abundances are fixed to values reported in the literature. Agreement is generally encouraging.}
    \label{fig:do_dao_observed_validation}
\end{figure*}

We again validate \textsc{OpenWD} by comparing spectra it predicts to observed spectra of WDs that have been previously analyzed in the literature. As with other modules, we do not attempt to re-fit the observed spectra with \textsc{OpenWD}, but simply adopt literature parameters. Figure~\ref{fig:do_dao_observed_validation} presents results for six hot WDs with temperatures spanning $40-90$kK and a range of compositions. Spectra for five objects are taken from SDSS, and one is taken from {\it HST}/STIS. For the DO WDs SDSS~J0342$-$0722, SDSS~J0341+0053, and SDSS~J1404+0457, we take best-fit parameters from \citet{Huegelmeyer2005}. For the DAO WDs SDSS~J0827+3130 and SDSS~J0348+0046, we take parameters from Table 5 of \citet{Tremblay2011}. For the DA WD GD~153, we take parameters from \citet{Bohlin2020}, with $N({\rm H})/N({\rm He})=10^6$ to approximate pure hydrogen. 

The \textsc{OpenWD} models reproduce the observed spectra reasonably well. In a few cases, there are small but significant differences between the observed and modeled line profiles, particularly for H$\beta$. We validated the models using a larger suite of observed DO and DAO WDs than is shown in Figure~\ref{fig:do_dao_observed_validation} and obtained good results in most cases, except in peculiar objects with high-excitation lines \citep[e.g.][]{Werner1995}.

\subsubsection{Trace metals in hot WDs}
\label{sec:do_dao_metals}

Hot WDs often show trace metals in their spectra, particularly in the UV. The DAO module of \textsc{OpenWD} allows metals to be added to a converged H/He atmosphere as trace abundances. This treatment is suitable only at low metal abundances: metal electrons and gas pressure are neglected, and metals do not enter the energy balance. The metal statistical-equilibrium level populations are iterated with a radiation field that includes the host opacity and the metal line and continuum opacity. 

Metal model atoms are built from the ALL data described in Section~\ref{sec:dz}. For C, N, O, Al, Si, P, and S, each atom includes the low-lying levels of every ion from the doubly ionized stage upward; the most highly ionized stage included is represented by its ground level alone. For Fe and Ni, the atoms include every known bound level of the IV--VII ions, with the ground level of Fe or Ni~VIII as the top stage. In total, the metal atoms contain 3804 levels treated in NLTE. %

Fe and Ni lines are taken from the \citet{Kurucz2011} line lists, restricted to transitions between laboratory-measured levels. These lists omit some extreme-UV transitions to the ground term; without them, some excited Fe and Ni levels would have no way to decay radiatively. We therefore add those transitions from Kurucz level files wherever two levels would otherwise be unconnected.

Photoionization from ground levels uses the fits of \citet{Verner1996} and \citet{VernerYakovlev1995}. For excited levels, we use Opacity Project cross sections from TLUSTY model atoms \citep{HubenyLanz2017} for C~III--IV and O~IV--VI, and hydrogenic cross sections otherwise. Collisional excitation by electrons uses CHIANTI collision strengths \citep{DelZanna2021} for C and O, and the approximation of \citet{vanRegemorter1962} for the other elements.

Because the Fe and Ni atoms omit many highly excited levels through which ions also recombine, their total recombination rates computed from the included levels are 3--5 times smaller than the published total rates \citep{ShullVanSteenberg1982,Mazzotta1998,Badnell2006}. We restore the missing recombination as an additional transition directly between the ground levels of the two ions, together with the corresponding inverse (ionization) rate required by detailed balance, so that the ionization balance is not biased toward higher stages.

The metal populations are iterated with Anderson acceleration, as in the operator-split branch (Section~\ref{sec:numerical_solution}), but in logarithmic populations, because those in the outermost layers fall by many orders of magnitude below their LTE values. The rate equations are preconditioned with the diagonal approximate lambda operator of \citet{RybickiHummer1991} in its form for overlapping transitions, in which each line's operator is weighted by that line's share of the total extinction at line centre; without this weighting, the iteration diverges in the dense Fe and Ni line forest. The radiation field is sampled at about $10^6$ wavelengths, enough to resolve the cores of all explicit lines. %

\begin{figure*}[!t]
    \centering
    \includegraphics[width=0.95\textwidth]{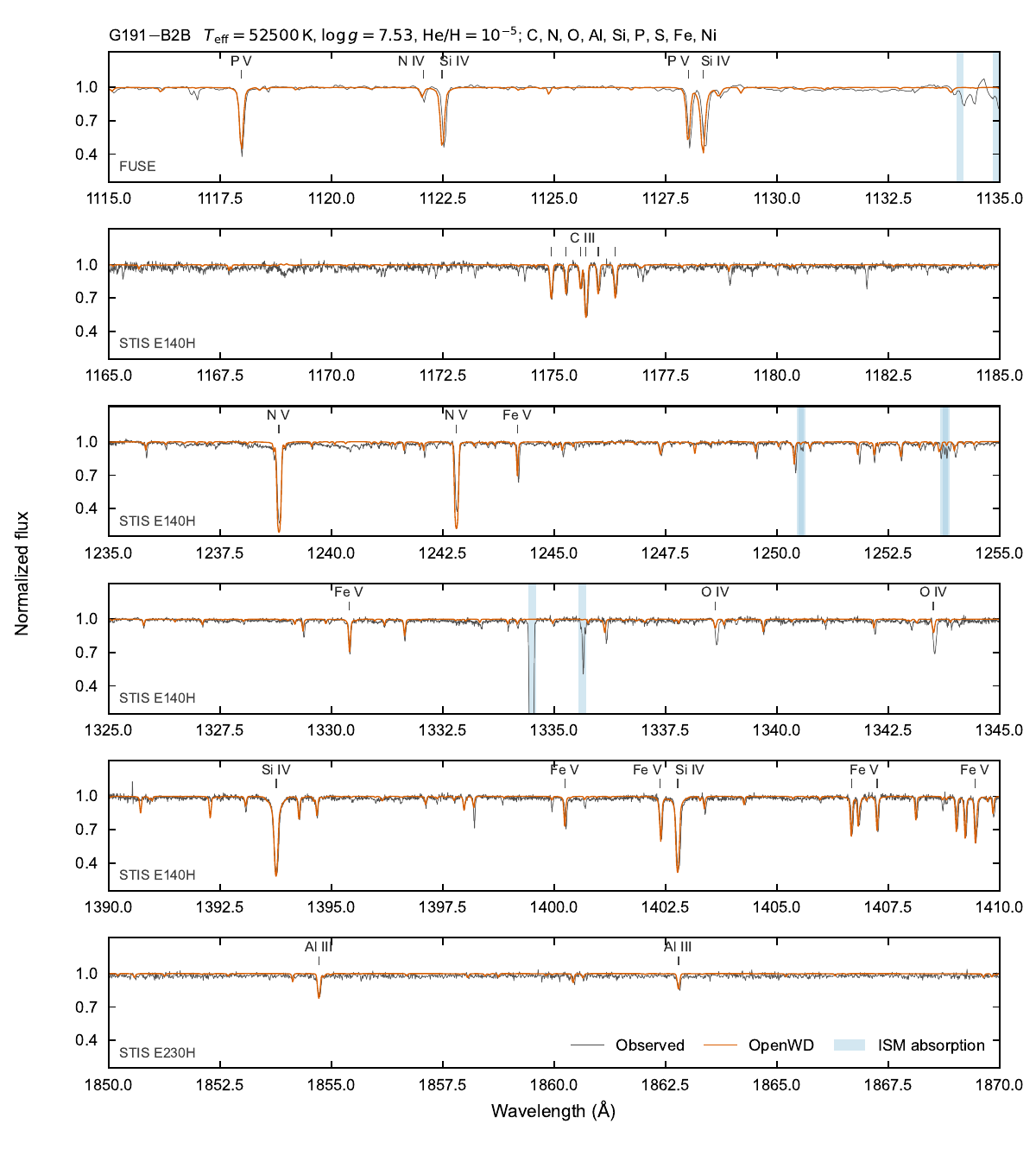}
    \caption{FUSE and HST/STIS E140H and E230H spectra of G191-B2B (gray), compared with an \textsc{OpenWD} model with NLTE trace metals (orange). No parameters are fitted. Blue shading marks interstellar lines identified by \citet{Preval2013}. Labels mark photospheric lines from the same identifications. The model reproduces most of the spectrum well, though the O~IV lines are weaker than observed.  }
    \label{fig:g191b2b_observed_validation}
\end{figure*}

We validated the NLTE trace-metal treatment against G191-B2B, a hot DA with high signal-to-noise, high-resolution UV spectra.\footnote{As an HST calibration standard, G191-B2B has been observed well over a hundred times.} We use the coadded FUSE and HST/STIS E140H and E230H spectra of \citet{Preval2013}, distributed as a MAST High Level Science Product; the FUSE coadd is that of \citet{Barstow2010}. Following \citet{Preval2013}, we adopt $T_{\rm eff}=52{,}500\,$K and $\log g=7.53$ from \citet{Barstow2003}, together with the \citet{Preval2013} abundances of C, N, O, Al, Si, P, S, Fe, and Ni. The host atmosphere has $N({\rm He})/N({\rm H})=10^{-5}$, approximating pure hydrogen. The model is convolved with a Gaussian line-spread function with $R=20{,}000$ for FUSE and $144{,}000$ for STIS. Figure~\ref{fig:g191b2b_observed_validation} compares the model with the observations. The model reproduces the strength of most metal lines well.  The largest disagreement is in O~IV, whose lines are too weak by about a factor of two; as discussed below, this appears to reflect the adopted oxygen abundance rather than the NLTE treatment.

As a check on the method, we compared with a TMAP model spectrum of G191-B2B \citep{Rauch2013}, with $T_{\rm eff}=52{,}000\,$K and $\log g=7.55$ and slightly different abundances from those of \citet{Preval2013}. We computed an \textsc{OpenWD} model with the same parameters and abundances.  At these common abundances, the \textsc{OpenWD} equivalent widths of C~III, O~IV, Al~III, P~V, and Fe~V agree with TMAP to 15--25 per cent. The oxygen abundance of the TMAP model is about three times that of \citet{Preval2013}, and at this abundance both codes reproduce the observed O~IV lines well. The O~IV discrepancy in Figure~\ref{fig:g191b2b_observed_validation} therefore arises mainly from the adopted oxygen abundance.

\subsection{Hot hydrogen-deficient atmospheres: PG~1159 stars}
\label{sec:pg1159}

PG~1159 stars are hot ($T_{\rm eff}\approx75{,}000$--$200{,}000\,$K), hydrogen-deficient pre-WDs and WDs whose atmospheres contain helium, carbon, and oxygen in roughly comparable mass fractions \citep{WernerHerwig2006}. Unlike in the previous section, C and O are not trace absorbers: their bound--free and line opacity, and the NLTE populations that control it, set the atmosphere structure. The PG~1159 module solves the statistical-equilibrium populations of He, C, and O together with the atmosphere structure. The composition is specified by mass fractions and is homogeneous with depth. %

The PG~1159 model atom extends that of the DO/DAO module (Section~\ref{sec:do_dao}). Helium uses the same 14-level He~I atom and rates, with He~II shells through $n=14$ and He~III. Carbon is represented by 97 C~III terms, 54 C~IV terms, and the C~V ground level; oxygen by 47, 83, 105, and 54 terms of O~III--O~VI and the O~VII ground level. As in the DO/DAO atoms, the highest ion of each element is represented by its ground level alone. The C and O terms and their radiative data are taken from the T\"ubingen Model-Atom Database (TMAD; \citealt{RauchDeetjen2003}). We add photoionization cross sections from the Opacity Project, electron-impact collision strengths from CHIANTI \citep{DelZanna2021}, and collisional rates that redistribute population among the angular-momentum states of the same high-$n$ shell. Absorption and emission in each line use the same profile, so the atom recovers LTE exactly in a Planck radiation field.

The rate equations are solved for terms (Section~\ref{sec:do_dao}), but the spectrum is computed from a line list of individual fine-structure levels. Each fine-structure level takes its population from a term only if the two have the same principal quantum number, spin, and orbital angular momentum. With this rule, every strong O~III--O~VII line connects terms allowed by the dipole selection rules. As for trace metals in hot DAs (Section~\ref{sec:do_dao_metals}), other elements (by default F, Ne, Si, P, S, Ar, and Fe) are solved in NLTE after the structure has converged: their populations are computed in the radiation field of the He/C/O atmosphere, and their opacity enters the emergent spectrum but not the structure.

As in the DO/DAO module, the temperature structure is found with the trust-region solver of Section~\ref{sec:numerical_solution}, requiring both radiative equilibrium (Equation~\ref{eq:radiative_heating}) and a constant bolometric flux. Unlike in the DO/DAO module, the rate equations are solved to convergence for each trial temperature structure, and the electron density and gas pressure follow from the resulting NLTE ionization balance. Radiative acceleration can optionally be included in the hydrostatic equilibrium; in our experiments, it only weakly affects the density profile in the photosphere and the emergent spectrum. 

In the upper layers (Rosseland optical depth $\tau_{\rm Ross}\lesssim10^{-3}$), radiative heating and cooling depend only weakly on temperature, so the flux-constancy condition barely constrains the temperature. The trust-region solution therefore leaves these layers near their gray starting temperatures. \textsc{OpenWD} thus refines the upper atmosphere to local radiative equilibrium following the hybrid approach of TMAP \citep{Werner2003TMAP}. %
The pressure structure is held fixed during this step, and the refined model is then solved again with the full coupled equations.

Stark broadening of the C~IV and O~VI lines between high-$n$ levels is dominated by the quasi-static ion microfield. For these hydrogenic lines we sum the individual linear-Stark components, computed from the parabolic-state dipole matrix elements (reproducing the Ly$\alpha$ and H$\alpha$ patterns of \citealt{BetheSalpeter1957}), broaden each with a \citet{Holtsmark1919} distribution, and combine the result with the electron-impact profile.
Electron-impact widths are taken from tabulations where available (C~IV 1548/1551 and 5801/5812\,\AA, the O~V $3p$--$3d$ lines, and O~VI 1032/1038 and 3811/3834\,\AA) and otherwise from the classical estimate used in SYNSPEC. %

By default, PG 1159 calculations begin with a gray atmosphere followed by a local-Planck stage, a half-NLTE bridge that initializes the populations, and finally a full NLTE solution. Convergence requires the bolometric flux to equal $\sigma_{\rm SB}T_{\rm eff}^4$ within 1 per cent at the surface and at every depth through $\tau_{\rm Ross}=100$. The local radiative heating must balance to 0.3 per cent at $10^{-5}\le\tau_{\rm Ross}<10$. The scattering source function must be consistent to $10^{-6}$, and the lower boundary must be screened to 1 per cent. 

\begin{figure*}[t]
    \centering
    \includegraphics[width=0.95\textwidth]{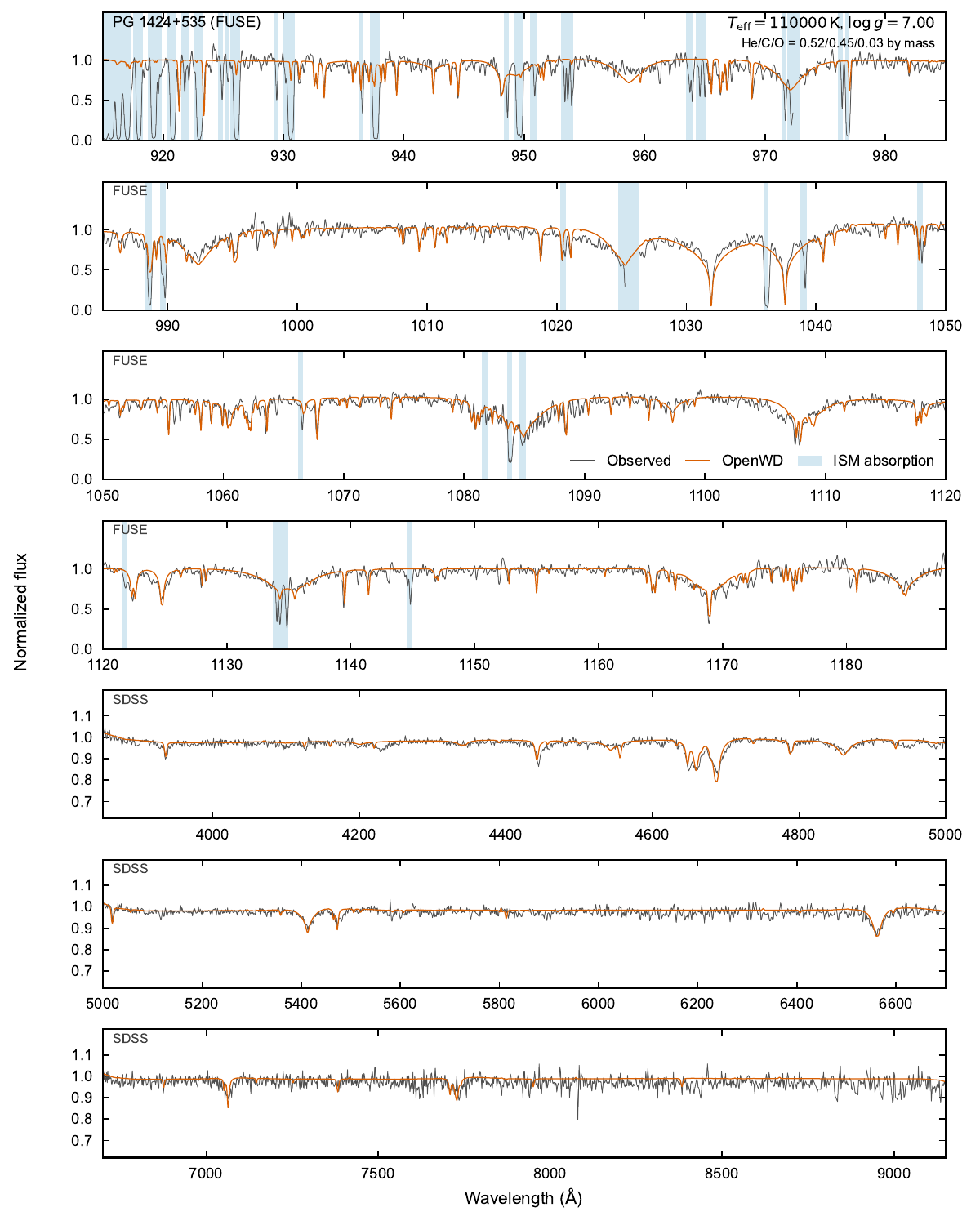}
    \caption{FUSE far-ultraviolet and SDSS optical spectra of PG~1424+535 (gray), compared with the OpenWD PG~1159 model (orange). Blue shading marks interstellar absorption. The stellar parameters and abundances are fixed to the values inferred by \citet{Werner2015}. }
    \label{fig:pg1424_observed_validation}
\end{figure*}

We validated the module by comparing \textsc{OpenWD} predictions to optical and UV spectra of the PG 1159 stars PG~1424+535, PG~1707+427, and the prototype PG~1159-035.\footnote{PG~1159-035 is also the prototype of the GW~Vir pulsators, a particular distinction for a star that is itself a prototype of a spectral class.} Figure~\ref{fig:pg1424_observed_validation} compares the PG~1424+535 model with FUSE far-ultraviolet and SDSS optical spectra. We adopt the parameters of \citet{Werner2015}: $T_{\rm eff}=110{,}000\,$K, $\log g=7.0$, and He/C/O $=0.52/0.45/0.03$ by mass, with their trace F, Ne, Si, P, S, Ar, and Fe abundances. The model reproduces the He~II Lyman-series-analogue lines ($n=2\to k$) and the C~III, C~IV, and O~VI features in the far ultraviolet, and the He~II and C~IV absorption lines in the optical. The largest discrepancies are the O~VI 1032/1038\,\AA{} resonance doublet, whose damping wings are too deep, and the optical He~II 4686\,\AA{} line and some C~IV lines, which are also too deep. Nevertheless, agreement with the data is overall quite encouraging.

\subsection{Hydrogen- and helium-free atmospheres: D6 stars}
\label{sec:d6}

D6 stars are proposed to be hypervelocity survivors of double-detonation Type~Ia supernovae \citep{Shen2018, El-Badry2023, El-Badry2026}. Most D6 stars have no detectable hydrogen or helium in their atmospheres. Only a few D6 stars and related classes of supernova runaways have been subject to detailed spectroscopic modeling \citep{Raddi2019, Werner2024, Hollands2025, Bhat2026}; in fact, being able to model the spectra of known D6 stars was one of our primary motivations for developing \textsc{OpenWD}.

D6 stars cannot use the trace-metal approximation of the DZ module (Section~\ref{sec:dz}), because the metals supply all the electrons, opacity, mass, and heat capacity. In the D6 module, the user specifies $T_{\rm eff}$, $\log g$, and number abundances relative to a reference element (carbon by default), and every element enters the equation of state, opacity, and ML2 convection ($\alpha=1.25$) self-consistently. Partition functions follow the convention of the DZ module. Because the deepest layers ionize C, O, and Ne beyond charge $+2$, these elements include all their ionization stages; minor elements include three.

Without hydrogen or helium, the continuum opacity of D6 atmospheres is dominated by bound--free absorption from carbon and oxygen, including from excited levels, with the relative contributions depending on temperature and composition. %
The continuum therefore uses level-resolved Opacity Project cross sections \citep{Cunto1993}, including those of excited levels, rather than ground-state fits. Cross sections for C~I, O~I, Ne~I, Mg~I--II, Al~II, Si~I--II, S~II, and Fe~II are taken from the TLUSTY model atoms \citep{HubenyLanz2017}, and those for C~II and O~II from the SIROCCO distribution of TOPbase \citep{LongKnigge2002}, with the theoretical thresholds shifted to experimental energies. The remaining ions use the ground-state fits of \citet{Verner1996}. Free--free absorption and electron scattering complete the continuum.

Lines come from ALL \citep{vanHoof2018} for charges 0--2.
Profiles are Voigt functions with measured electron-impact widths where available, and the classical estimate otherwise. For the O~I $3p\,{}^5P$--$nd\,{}^5D$ series we scale the $4d$ width of \citet{DimitrijevicSahalBrechot2025} with $n_{\rm eff}^5$. High C, O, and Mg Rydberg lines are weighted by the ratio of the upper- and lower-level Q-MHD occupation probabilities \citep{Nayfonov1999}, and the dissolved strength is returned as a continuation of the corresponding level-resolved cross section below its edge \citep{Hummer1988}. Line dissolution and this pseudo-continuum apply to the same elements, so no opacity is lost. The strongest resonance lines are sufficiently broad that a profile cut at a fixed number of Lorentz widths would truncate the line wings. Each profile is instead extended until the vertical optical depth of its omitted wing is below $10^{-3}$. In the structure calculation, this condition applies through the whole atmosphere rather than only the photosphere: otherwise a line of a high ion that is weak in the photosphere but strong in the hot interior (e.g.\ C~III 1175.7\,\AA) can change its extent within a single solver step, which makes the deep opacity discontinuous and stalls the solution. %

At the line-forming electron densities, $10^{15}$--$10^{16}\,{\rm cm}^{-3}$, the ion microfield mixes nearly hydrogenic Rydberg levels with their neighboring orbital angular momenta, so their lines have quasi-static linear-Stark profiles that impact widths do not describe; the O~I series merges near $n\approx9$, as the Inglis--Teller relation predicts \citep{InglisTeller1939}.\footnote{Teller later turned his attention to hydrogen under conditions of more immediate terrestrial consequence.} For each such level, we diagonalize the Stark problem within its $n$-manifold using the tabulated energies of each $l$, so that levels with large quantum defects mix only partially. The resulting Stark pattern is averaged over the same correlated microfield distribution as the Q-MHD occupation probabilities \citep{Nayfonov1999}, up to the field at which the level dissolves, and convolved with the impact profile. The oscillator strength is conserved.

Because D6 stars have so many metal lines, the approach used for DZ stars (Section~\ref{sec:dz}) -- only modeling the 1000-8000 most important lines in structure calculations -- would risk underestimating the total line blanketing opacity, particularly in the UV. For D6 stars, the 25,000 highest-ranked lines, selected as in the DZ module, enter both the structure and the formal solution, each on a wavelength grid that resolves its profile.

The module currently assumes LTE and includes no molecules or negative ions. As a result, it is unlikely to perform well for hot D6 stars ($T_{\rm eff} \gtrsim 30000$\,K), such as those analyzed by \citet{Werner2024}; however, such objects can likely be modeled with the PG 1159 module and some modifications. Performance at temperatures below 10000 K is also still untested. We have obtained promising early results fitting the spectra of some D6 and LP 40-365 stars discovered by the search of \citet{El-Badry2026}, which will be presented in future work.

We validated the D6 module by comparing a \textsc{OpenWD} model for the spectrum of J1637+3631 to the GTC/OSIRIS spectrum of that star analyzed by \citet{Hollands2025}. As with other test problems, we adopt the stellar parameters and abundances reported by \citet{Hollands2025}: $T_{\rm eff}=15{,}680\,$K, $\log g=6.30$, and number ratios to carbon O $+0.27$, Ne $-1.86$, Mg $-2.33$, Al $-4.00$, Si $-1.76$, S $-2.84$, Ca $-2.85$, and Fe $-3.00$. The model is convolved to $R=2500$, the approximate resolving power of the GTC R2500U/V/R gratings. The model-data agreement is overall quite encouraging. The fit is still somewhat poorer than that achieved by \citet{Hollands2025}, but we suspect that this owes at least in part to the fact that we have adopted their parameters and abundances without refitting.

\begin{figure*}[t]
    \centering
    \includegraphics[width=\textwidth]{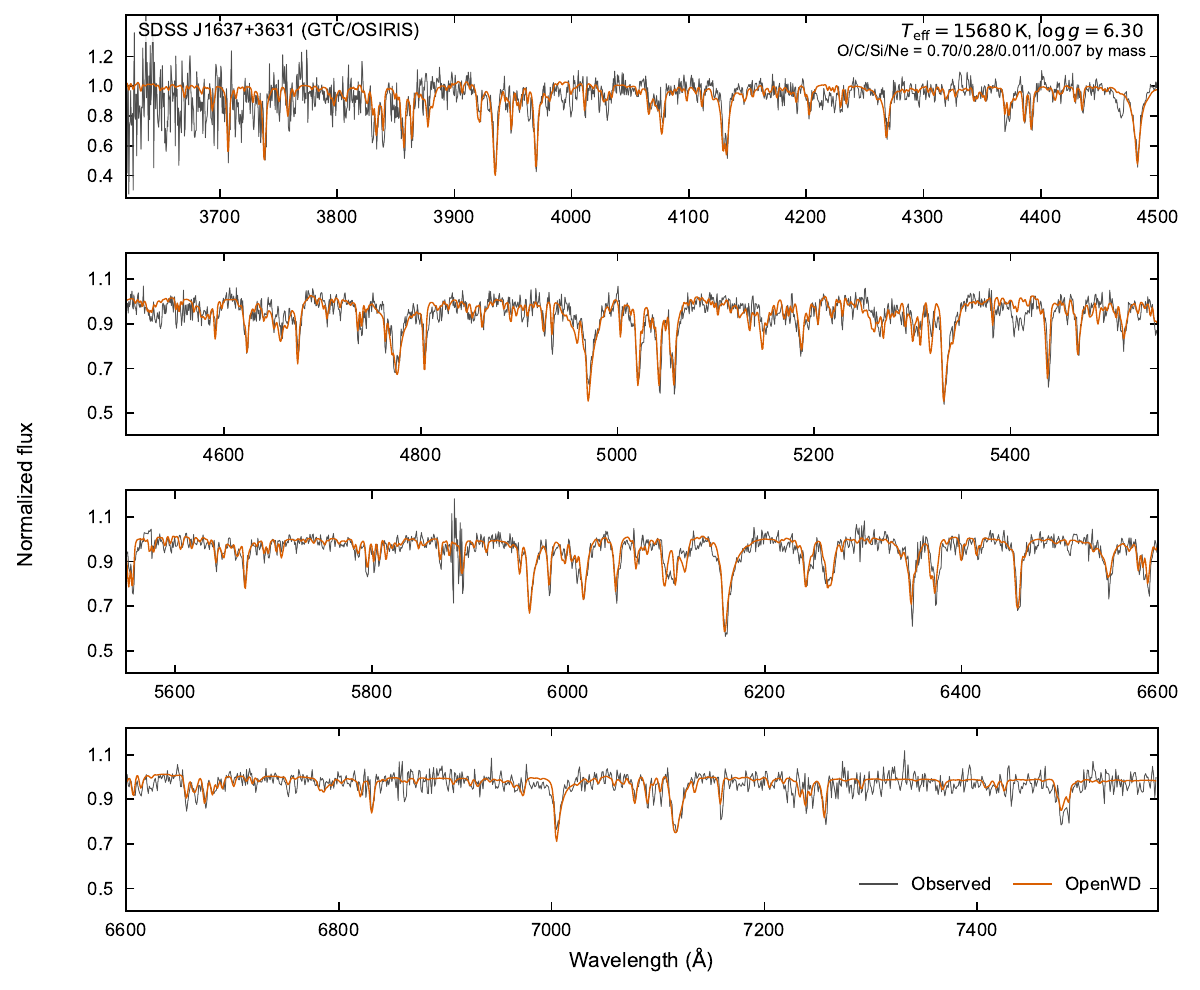}
    \caption{GTC/OSIRIS spectrum of SDSS~J1637+3631 (gray; \citealt{Hollands2025}) compared with the \textsc{OpenWD} D6 calculation (orange) at the fixed parameters and composition of \citet{Hollands2025}. }
    \label{fig:d6_j1637}
\end{figure*}

\subsection{Carbon-rich atmospheres: warm and hot DQ WDs}
\label{sec:warm_dq}

Warm ($T_{\rm eff}\approx10{,}000$--$18{,}000$\,K) and hot ($\approx18{,}000$--$24{,}000$\,K) DQs have carbon-rich atmospheres with atomic C~I and C~II lines \citep{Dufour2007,Dufour2008}, unlike the more common cool DQs, whose spectra show molecular C$_2$ bands. The two classes are probably a single cooling sequence of massive merger remnants, with warm DQs the cooled descendants of hot DQs \citep{Coutu2019}. Many warm DQs show Balmer lines, and the sequence grades continuously into the hydrogen-dominated DAQ class \citep{Hollands2020,Kilic2024DAQ}. Most warm and hot DQs show no He~I lines, and recent analyses model them with helium-free mixtures of carbon and hydrogen \citep{Kilic2024DAQ,Kilic2026Hot}.

As in D6 atmospheres, carbon supplies most of the electrons, opacity, and mass, so the warm DQ module builds on the D6 module (Section~\ref{sec:d6}). The user specifies $T_{\rm eff}$, $\log g$, and $\log N({\rm C})/N({\rm H})$, and optionally the helium and trace-element abundances. Hydrogen and helium are added to the D6 equation of state with the occupation-probability partition functions of the DA and DB modules \citep{Hummer1988,Nayfonov1999}, and they contribute those modules' continuum and line opacities, including the Balmer Stark profiles of \citet{Tremblay2009}. As in D6, the 25,000 highest-ranked lines enter both the structure and the spectrum.

The optical C~I and C~II lines dominate the spectra of these stars, so we revised their atomic data. C~I lines covered by the multiconfiguration Dirac--Hartree--Fock calculation of \citet{Li2021CI} take its oscillator strengths. Other lines take NIST ASD values where available \citep{NISTASD}; for C~II, these replace ALL values for the quartet system that are 4--20 times too large and produce spurious lines near 3877 and 4076\,\AA. Stark widths and shifts are measured for the C~I $3s$--$4p$ multiplets \citep{KonjevicWiese1990,Konjevic2002} and semiclassical for eight C~II multiplets \citep{LarbiTerzi2012}; other C~I lines use the semiclassical approximation of \citet{FreudensteinCooper1978}. Finally, we add the $2s2p^3\,{}^3D^{\rm o}$--$nf$ lines with $n=5$--8, which ALL lacks, extrapolating their levels and oscillator strengths from the $4f$ member. 

\begin{figure*}[t]
    \centering
    \includegraphics[width=0.95\textwidth]{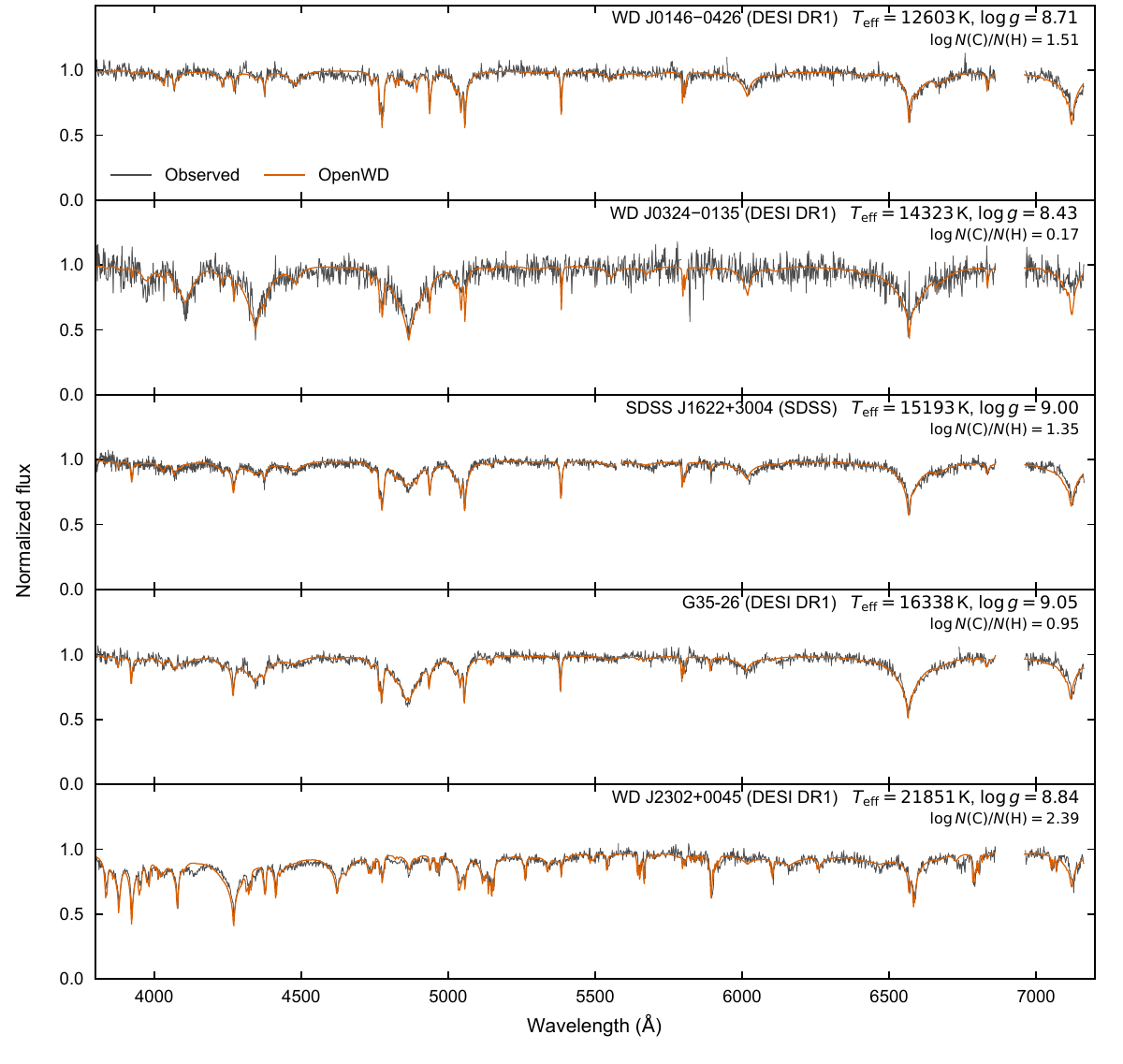}
    \caption{Observed optical spectra (gray) and \textsc{OpenWD} predictions (orange) for five warm and hot DQs, ordered by increasing effective temperature. Atmospheric parameters and abundances are fixed to the values of \citet{Kilic2026Hot}. \textsc{OpenWD} reproduces the C~I, C~II, and Balmer lines across most of the observed spectra. }
    \label{fig:warm_dq_validation}
\end{figure*}

We compared the module's predictions with DESI and SDSS spectra of 14 warm and hot DQs. We adopted the parameters from \citet{Kilic2026Hot}, which span $T_{\rm eff}=12{,}600$--$22{,}600$\,K, $\log g=8.43$--9.05, and $\log N({\rm C})/N({\rm H})=-0.01$ to 3.00; the full comparison is available in the online documentation. Figure~\ref{fig:warm_dq_validation} shows five of these stars. The models reproduce most of the strong lines. The strongest C~I lines (4771, 4932, 5052, and 5380\,\AA) are slightly too strong in most stars cooler than 17,000\,K, and C~II 4267\,\AA\ is too strong in most stars. The same line was predicted too strong in previous models for hot DQs  \citep{Dufour2008} and C~II lines in main-sequence B stars \citep{Alexeeva2019}. The C~I excess changes alike for all lines with the photospheric temperature gradient, so it is degenerate with the published effective temperatures, which were derived with different models. 

\subsection{Magnetic hydrogen atmospheres: DAH WDs}
\label{sec:dah}

The DAH module adds a surface magnetic field to DA models. The inputs are $T_{\rm eff}$, $\log g$, and the field strength and geometry. The field is modeled as a dipole displaced from the stellar center, with inclination $i$ between the magnetic axis and the line of sight, and displacement $(a_x,a_y,a_z)$ in units of the stellar radius. The coordinate system is defined with $z$ along the magnetic axis and the line of sight in the $x$--$z$ plane \citep{VeraRuedaRohrmann2024}; $B_{\rm p}$ is the polar field of the corresponding undisplaced dipole. In the presence of a magnetic field, each line splits into $\pi$ components, with no change in the magnetic quantum number ($\Delta m=0$), and $\sigma^\pm$ components, with $\Delta m=\pm1$. Each component's absorption depends on the angle $\psi$ between the field and the ray: the $\pi$ components absorb in proportion to $\sin^2\psi$, and the $\sigma^\pm$ components in proportion to $(1+\cos^2\psi)/2$. At each surface element, the local field strength sets the component wavelengths and the local field direction sets these angular weights. The emergent intensities are integrated over the visible disk with projected-area weights.

For local fields below $1\,$MG, each line is split into a Zeeman triplet: the $\pi$ component remains at the zero-field wavelength, and the $\sigma^\pm$ components are shifted in frequency by $\Delta\nu=\pm eB/(4\pi m_ec)$. In stronger fields, where the field mixes levels of different $n$ and $l$, component wavelengths and relative strengths are interpolated from the \texttt{H2db} calculations of \citet{SchimeczekWunner2014} using the hydrogen database of \citet{Schimeczek2021}. %
The strong-field calculations include Balmer transitions from $n=3$--12 to $n=2$; higher members are omitted because the database does not cover them in this regime. Optional switches include the finite nuclear mass in the H2db component positions \citep{Wunner1985,PavlovMeszaros1993} and add the $n=2\to2$ components and the H2db components of the Paschen and Brackett lines. As in most other codes \citep[e.g.][]{Jordan1992, Euchner2002,Kulebi2009,Hardy2023, VeraRuedaRohrmann2024}, the magnetic field is not included in the atmospheric structure calculation: the spectrum is computed on a nonmagnetic DA atmosphere at the adopted $T_{\rm eff}$ and $\log g$. Because fields of $\gtrsim$\,50\,kG are expected to inhibit photospheric convection \citep{Tremblay2015,GentileFusillo2018}, convection is turned off when the mean visible field exceeds 50\,kG.

\textsc{OpenWD} offers two treatments of the radiative transfer in the magnetic atmosphere: full polarized transfer of all four Stokes parameters ($IQUV$), and a simpler (default) calculation of the total intensity (Stokes $I$) alone, which uses the angle-weighted $\pi$ and $\sigma^\pm$ opacities described above and neglects polarization. Above $1\,$MG, each surface element re-evaluates the chemical equilibrium on this fixed temperature--pressure structure with a magnetic Saha/Hummer--Mihalas equation of state, which includes Landau quantization of the free charges, the field-dependent bound-state energies, and the centered-motion transverse masses. The zero-field H\,\textsc{i} bound--free opacity of $n=1$--8 is replaced by polarization-resolved photoionization cross sections in the rigid-wavefunction approximation \citep{Rohrmann2026}, continued below each shifted threshold by the dissolved-level treatment. This approximation reproduces the mean behavior of quantum cross sections at fields up to $\sim$100\,MG but becomes inaccurate for stronger fields. Cyclotron absorption is not included.

\begin{figure*}[t]
    \centering
    \includegraphics[width=0.95\textwidth]{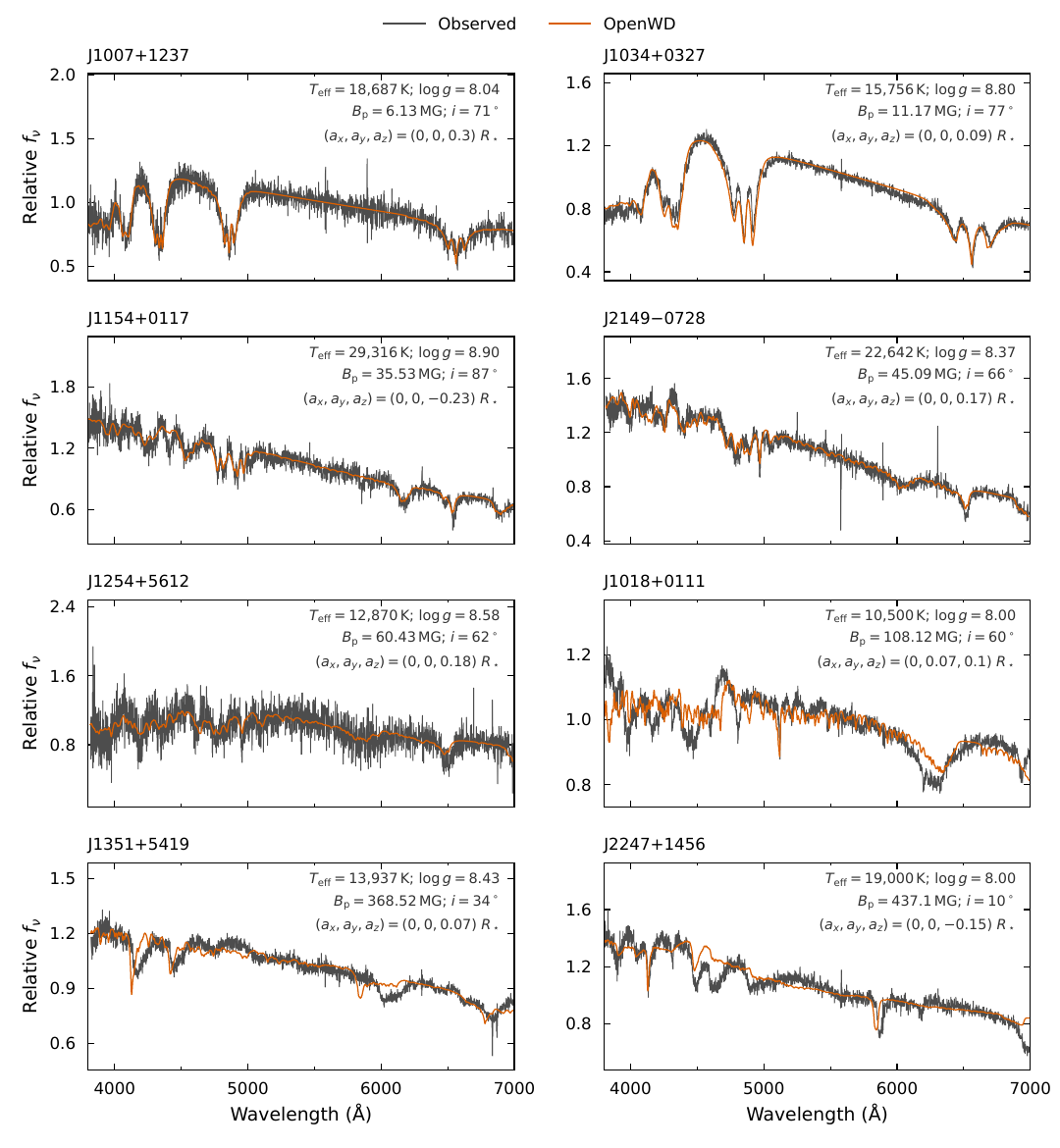}
    \caption{Observed optical spectra (gray) and \textsc{OpenWD} predictions (orange) for eight magnetic hydrogen-atmosphere WDs, in order of increasing field strength $B_{\rm p}$. Labels give the fixed $T_{\rm eff}$, $\log g$, $B_{\rm p}$, inclination, and dipole displacement in units of the stellar radius. Agreement is reasonably good at $B_p \lesssim 100$\,MG, and less good at higher field strengths.}
    \label{fig:dah_observed_validation}
\end{figure*}

We do not use the Balmer profiles of the DA module, which describe the complete zero-field Stark profile of each line and cannot be assigned to individual Zeeman components. Instead, each magnetic component is broadened with the approximate Kurucz/Griem Stark profile \citep{Kurucz1970}, as in \citet{Moss2024}, and the component strengths are normalized so that their sum equals the zero-field line strength. The field thus sets the positions and relative strengths of the components, while the angle-averaged strength of each line is unchanged. As an option, the H$\alpha$ components can instead be broadened with a motional ($\mathbf{v}\times\mathbf{B}$) Stark kernel \citep{PavlovMeszaros1993,Rosato2023}. None of these options is used in Figure~\ref{fig:dah_observed_validation}.

We validated the DAH module by comparing spectra it predicts to observed DAH stars with stellar and magnetic field parameters reported in the literature. Eight such comparisons are shown in Figure~\ref{fig:dah_observed_validation}. Parameters are taken from \citet{VeraRuedaRohrmann2024} for J1018+0111 and J2247+1456, and from \citet{Hardy2023} for the remaining six objects. All observed spectra are from SDSS; for J1034+0327, whose SDSS flux calibration is poor, the spectrum was first recalibrated to SDSS and Pan-STARRS broadband photometry. The sample spans $T_{\rm eff}=10{,}500$--$29{,}316\,$K and $B_{\rm p}=6.13$--$437.1\,$MG. The models are convolved to the instrumental resolution, compared on the observed wavelength sampling, and scaled to the data over 5200--6100\,\AA{}. Each model is multiplied by a low-order polynomial fitted to the observed-to-model flux ratio, which absorbs flux-calibration and reddening errors.

We find that \textsc{OpenWD} broadly reproduces the spectral morphology of stars with $B_{\rm p}\lesssim 100$ MG but becomes less accurate for higher field strengths. At high fields, the spectrum is dominated by ``stationary'' Zeeman components whose wavelengths change little across the range of fields on the visible disk, and whose shapes depend on the simultaneous action of the Stark and Zeeman effects, which our approximate per-component Stark profiles do not capture. %

\subsection{Hot subdwarf B stars}
\label{sec:sdb}

Hot subdwarf B (sdB) stars are core helium-burning stars on the extreme horizontal branch, with $T_{\rm eff}\approx20{,}000$--$40{,}000\,$K and $\log g\approx5$--6.5 \citep{Heber2016}. They are not WDs, but their hydrogen--helium atmospheres resemble those of the hot DA and DAO stars of Section~\ref{sec:do_dao}, at surface gravities two to three orders of magnitude lower. Most sdBs are helium-poor; a minority have intermediate or helium-dominated surfaces. Their metal abundances range from well below solar for some elements to more than $10^4$ times solar for others \citep{Geier2013,Naslim2011,Dorsch2020}; these unusual abundance patterns likely are due partly to radiative levitation.

The self-consistent DO/DAO solver (Section~\ref{sec:do_dao}) does not converge for sdBs. At their lower temperatures and densities, He~III is only a trace ion in the outer layers, and the temperatures of the optically thin layers are only weakly constrained, so the final, full-NLTE stage of the solution becomes nearly singular there. We therefore adopt a hybrid approach that is standard for B stars and sdBs \citep{NievaPrzybilla2007,Schneider2018}. To aid convergence, we precondition the line rates with the diagonal approximate lambda operator of \citet{RybickiHummer1991}. A model is labeled converged when it changes by at most $10^{-4}$ under one further unpreconditioned update.

The temperature and density structure is an LTE H/He atmosphere from the DAB module (Section~\ref{sec:dab}). The NLTE H/He populations and the spectrum are then solved on that fixed structure with the DAO model atoms (Section~\ref{sec:do_dao}), extended to 16 explicit H~I levels. Metals are added with the fixed-host method of Section~\ref{sec:do_dao_metals}, which holds the H/He structure and populations fixed. C, N, O, Si, and S are solved in NLTE. Their ALL atoms include the upper levels of most standard optical sdB lines (e.g.\ 200 C~II and 62 Si~III levels), and CHIANTI collision strengths are used for C~II--IV and O~III. The other measured elements enter as LTE line opacity at the host electron density: Mg, Al, Ar, Fe, and other elements in the ALL data, and elements heavier than Zn, which \textsc{OpenWD} does not take from the ALL. For these we use Kurucz line lists for Sr~II--III and Zr~III--IV \citep{Kurucz2011} and literature oscillator strengths for Ge~III and Y~III \citep{Naslim2011} and Sn~IV \citep{Biswas2018}. Where laboratory wavelengths are inaccurate, we adopt the observed values from \citet{Dorsch2020}. The N~II 3d--4f lines, which the ALL N~II atom lacks, are added from \citet{Kurucz2011} in the same LTE approximation.

\begin{figure*}[t]
    \centering
    \includegraphics[width=\textwidth]{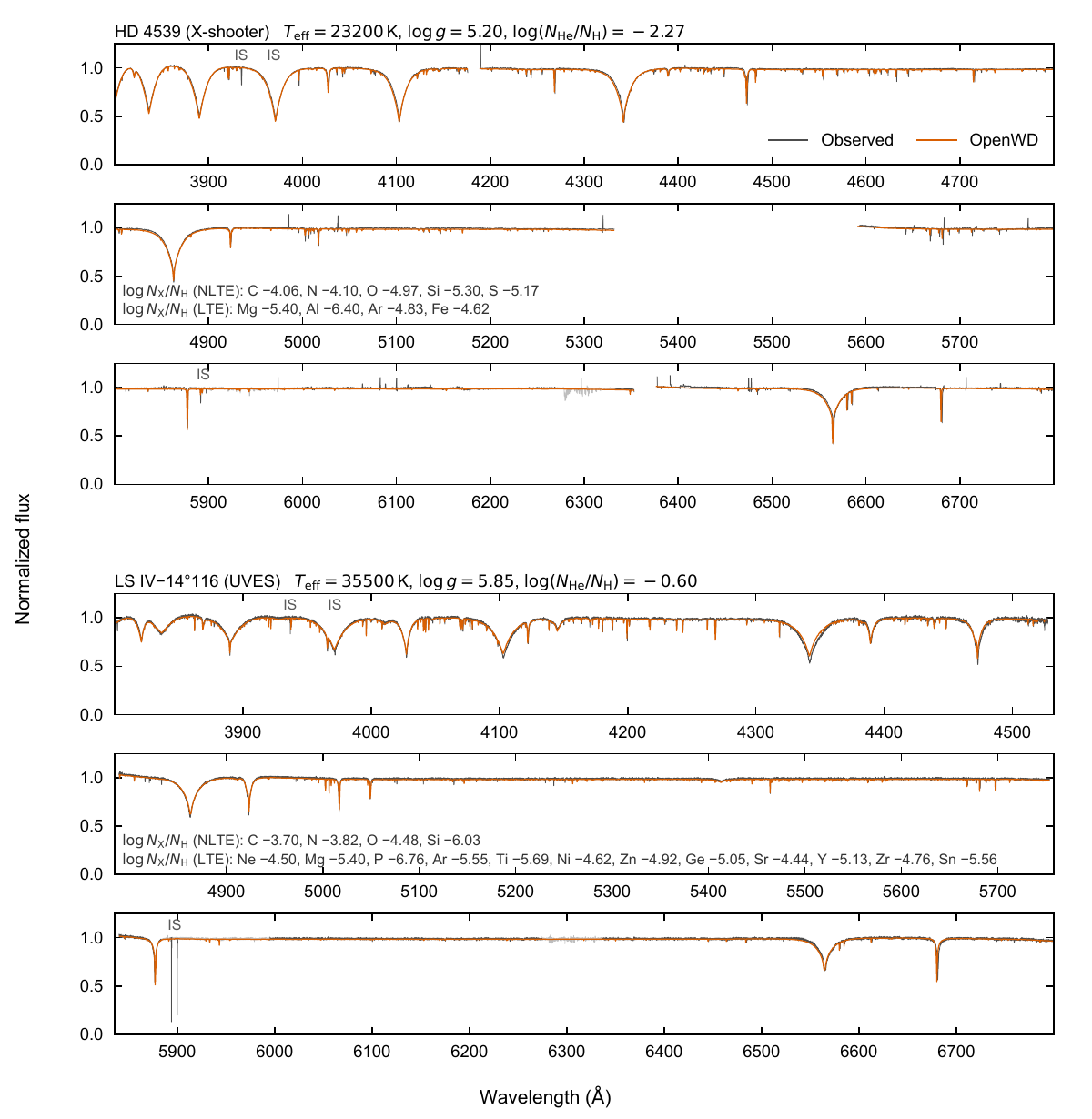}
    \caption{Observed optical spectra (gray) and \textsc{OpenWD} models (orange) of two sdBs. Top three panels show X-shooter spectra of the He-poor star HD~4539; bottom three panels show UVES spectra of the He-rich star LS~IV$-14^{\circ}$116. The adopted parameters and abundances, listed in the figure for each star, are taken from \citet{Schneider2018} and \citet{Geier2013} for HD~4539 and from \citet{Dorsch2020} for LS~IV$-14^{\circ}$116.  Light gray marks telluric bands, and IS marks interstellar Ca~II and Na~D.}
    \label{fig:sdb_observed_validation}
\end{figure*}

We validated the sdB model by comparing its predictions to observed sdBs with stellar parameters and abundances reported in the literature. Figure~\ref{fig:sdb_observed_validation} shows such comparisons for two objects: the helium-poor star HD~4539 and the helium-rich star LS~IV$-14^{\circ}$116. For HD~4539 we adopt $T_{\rm eff}=23{,}200\,$K, $\log g=5.20$, and $\log[N({\rm He})/N({\rm H})]=-2.27$ from the hybrid LTE/NLTE analysis of \citet{Schneider2018}, and metal abundances taken from \citet{Geier2013}. The latter were estimated with an LTE analysis, which is likely acceptable for this relatively cool sdB. For LS~IV$-14^{\circ}$116, we adopt $T_{\rm eff}=35{,}500\,$K, $\log g=5.85$, $\log[N({\rm He})/N({\rm H})]=-0.60$, and metal abundances from  \citet{Dorsch2020}, who analyzed the star with fully NLTE TLUSTY models. We also adopt their measured $v\sin i$ of 9\,km\,s$^{-1}$

The model generally performs well. We do not identify any systematic tensions with the observed data for HD~4539. For LS~IV$-14^{\circ}$116, agreement with the data is again generally good, but the predicted cores of H$\gamma$ and H$\delta$ are somewhat shallower than observed, perhaps because the assumed LTE structure becomes questionable at the $35$\,kK temperature of the star.

\section{Grids}
\label{sec:grids}

Fitting stellar parameters from an observed spectrum benefits from precomputed model grids that can be interpolated instead of generating trial spectra at runtime, which can quickly become expensive (Table \ref{tab:modules}). Grids can be downloaded from the \textsc{OpenWD} GitHub page.

\subsection{WDs}

\begin{figure*}
    \centering
    \includegraphics[width=0.99\linewidth]{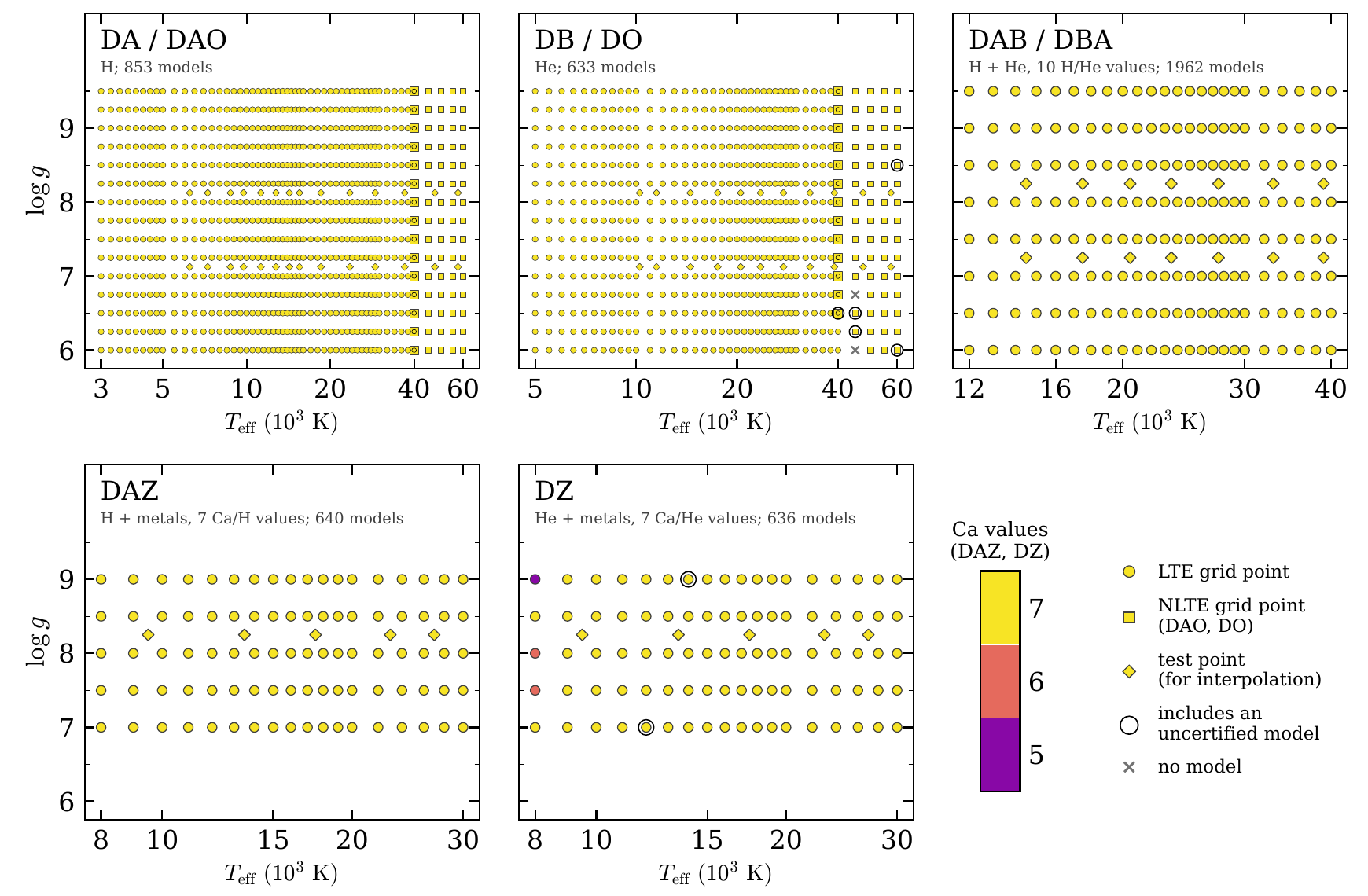}
    \caption{
    Grids of WD spectra. At each $T_{\rm eff}$ and $\log g$, circles mark LTE models and squares mark NLTE models (DAO and DO). Where both exist, at $40{,}000\,$K, a small circle is drawn inside the square. Diamonds mark test points that lie between the grid nodes and can be used to test interpolation. Yellow points have a spectrum at every abundance of the grid; other colors show how many of the seven Ca/He values have a spectrum in the DZ grid. Rings mark points that include a model that did not pass all numerical checks, and crosses mark grid nodes without a model. The grid coverage and range will be updated as \textsc{OpenWD} develops.}
    \label{fig:wd_grid_coverage}
\end{figure*}

\begin{table*}
\centering
\caption{WD grids. The number of models includes the test points between the grid nodes.}
\label{tab:wd_grids}
\footnotesize
\setlength{\tabcolsep}{4pt}
\begin{tabular}{llllll}
\toprule
Grid & Atmosphere & $T_{\rm eff}$ (K) and step & $\log g$ and step & Abundances & Models \\
\midrule
DA & H; LTE & $3000$--$5000$ (250) & $6.0$--$9.5$ (0.25) & -- & 774 \\
 & & $5000$--$16{,}000$ (500) & & & \\
 & & $16{,}000$--$30{,}000$ (1000) & & & \\
 & & $30{,}000$--$40{,}000$ (2000) & & & \\
DAO & H; NLTE & $40{,}000$--$60{,}000$ (5000) & $6.0$--$9.5$ (0.25) & $\log[N({\rm H})/N({\rm He})]=6$ & 79 \\
\addlinespace
DB & He; LTE & $5000$--$10{,}000$ (500) & $6.0$--$9.5$ (0.25) & -- & 558 \\
 & & $10{,}000$--$30{,}000$ (1000) & & & \\
 & & $30{,}000$--$40{,}000$ (2000) & & & \\
DO & He; NLTE & $40{,}000$--$60{,}000$ (5000) & $6.0$--$9.5$ (0.25) & -- & 75 \\
\addlinespace
DAB/DBA & H + He; LTE & $12{,}000$--$30{,}000$ (1000) & $6.0$--$9.5$ (0.5) & $\log[N({\rm H})/N({\rm He})]=-6$ to $+3$ & 1962 \\
 & & $30{,}000$--$40{,}000$ (2000) & & & \\
\addlinespace
DAZ & H + metals; LTE & $8000$--$20{,}000$ (1000) & $7.0$--$9.0$ (0.5) & $\log[N({\rm Ca})/N({\rm H})]=-12$ to $-6$ & 640 \\
 & & $20{,}000$--$30{,}000$ (2000) & & & \\
DZ & He + metals; LTE & $8000$--$20{,}000$ (1000) & $7.0$--$9.0$ (0.5) & $\log[N({\rm Ca})/N({\rm He})]=-12$ to $-6$ & 636 \\
 & & $20{,}000$--$30{,}000$ (2000) & & & \\
\bottomrule
\end{tabular}
\end{table*}

Using OpenWD, we calculate WD grids for hydrogen (DA and DAO), helium (DB and DO), mixed H/He (DAB/DBA), and metal-polluted hydrogen (DAZ) and helium (DZ) atmospheres. Table~\ref{tab:wd_grids} and Figure~\ref{fig:wd_grid_coverage} give their parameter ranges and coverage.\footnote{We plan to expand these grids and update them to incorporate new physics as it is implemented in OpenWD.} The DA and DB grids are LTE (Sections~\ref{sec:da} and \ref{sec:db}) and reach $40{,}000\,$K. Above this, the DAO and DO grids use the NLTE treatment of Section~\ref{sec:do_dao}; the DAO models are hydrogen atmospheres with trace helium, and the DO models are pure helium. The LTE and NLTE grids overlap at $40{,}000\,$K. In the DAB/DBA grid (Section~\ref{sec:dab}), $\log[N({\rm H})/N({\rm He})]$ varies in steps of 1~dex. Of the 558 DB models, 118 cool and/or high-gravity ones use the dense-helium treatment of Section~\ref{sec:cool_dB}. %

The DAZ and DZ grids (Section~\ref{sec:dz}) contain C, O, Na, Mg, Al, Si, Ca, Ti, Cr, Fe, and Ni in the proportions of CI chondrites \citep{Lodders2003}. The pattern is scaled by the calcium abundance, $\log[N({\rm Ca})/N({\rm H})]$ for DAZ and $\log[N({\rm Ca})/N({\rm He})]$ for DZ, which varies from $-12$ to $-6$ in steps of 1~dex; the DZ host atmospheres are pure helium without hydrogen. The abundance pattern is chondritic, so varying individual elements would require additional calculations.

Most spectra are sampled on a grid with resolving power $R=20{,}000$ from $900$ to $10{,}500\,$\AA, with lower resolution to $100\,$\AA\ in the ultraviolet and to $30\,\mu$m in the infrared. The dense-helium DB models, which predict smooth spectra, instead use 4000 log-uniform wavelengths with $R\approx 350$.

The seven grids contain 4724 models, of which 4717 passed the numerical checks of Section~\ref{sec:numerical_solution}. All 774 DA, 79 DAO, 558 DB, 1962 DAB/DBA, and 640 DAZ models passed. Five of the 75 DO models and two of the 636 DZ models satisfy the flux and energy-balance tolerances but not the check on the temperature change in the final iterations; we include them with a flag. The DO grid lacks four low-gravity points, at 40,000$\,$K with $\log g=6.0$ and 6.25 and at 45,000$\,$K with $\log g=6.0$ and 6.75. The DZ grid lacks four points at $8000\,$K.
Users can extend or recompute these grids by changing the parameter ranges, compositions, or included physics.

\subsection{Hot Subdwarfs}

\begin{figure*}
    \centering
    \includegraphics[width=0.99\linewidth]{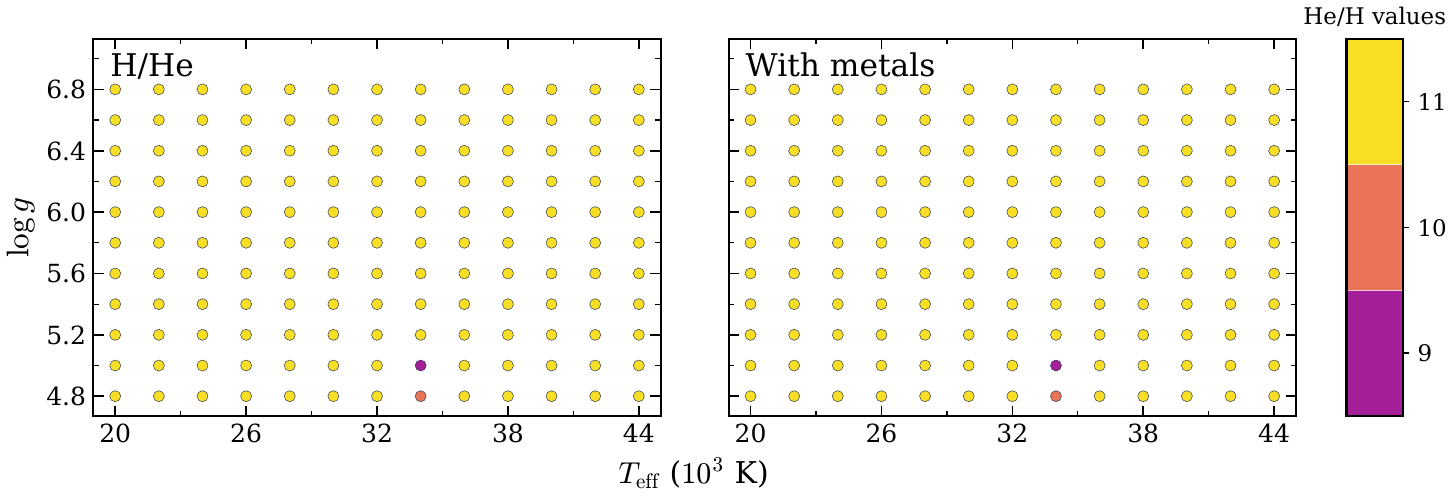}
    \caption{Grids of sdB spectra. At each $T_{\rm eff}$ and $\log g$, yellow points have spectra at all 11 He/H values. The other colors mark points with spectra at 9 or 10 He/H values (1,570/1,573 completed in each grid). The left panel shows H/He spectra. The right panel shows spectra from the same H/He atmospheres with a fixed metal mixture. We treat C, N, O, Si, and S in NLTE and Ca in LTE. The grid coverage and range will be updated as \textsc{OpenWD} develops.}
    \label{fig:sdb_grid_coverage}
\end{figure*}

We also calculate sdB grids using the hybrid LTE/NLTE method described in Section~\ref{sec:sdb}. These cover $20{,}000$--$44{,}000\,$K in steps of $2000\,$K, $4.8\leq\log g\leq6.8$ in steps of $0.2$, and $-5\leq\log[N({\rm He})/N({\rm H})]\leq0$ in steps of $0.5$.

Figure~\ref{fig:sdb_grid_coverage} shows the coverage of our precomputed grids.
Of the 1573 H/He models we ran, 1570 ($99.8\%$) passed the numerical checks. We then calculated spectra with one prescribed metal mixture for each of these atmospheres, treating C, N, O, Si, and S in NLTE and Ca in LTE. The H/He spectra are evaluated at vacuum wavelengths of $3000$--$9200\,$\AA\ in steps of $0.05\,$\AA, and the spectra with metals at $3700$--$7000\,$\AA\ in steps of $0.02\,$\AA.
The grids vary temperature, surface gravity, and helium abundance. The metal-enriched grid uses the same metal abundance pattern throughout -- fitting individual metal abundances requires additional calculations.

\section{Code architecture and computational cost}
\label{sec:architecture}

\textsc{OpenWD} is distributed as a Python package (BSD 3-clause license) that depends only on standard scientific libraries (NumPy, SciPy, Numba, mpmath, and Matplotlib). The most expensive inner loops, namely the formal solution of the transfer equation, the metal-line opacities, and the hydrogen and helium line profiles, are implemented in an optional C extension, which is compiled automatically at installation when a C compiler is available; the code falls back to equivalent, slower Python implementations without it. The atomic data, line-profile tables, and equations of state needed by all modules (about 230\,MB) are bundled with the package.

A user specifies a model by choosing a configuration for the relevant spectral type (e.g.\ DA, DB, PG~1159, etc.) and setting its effective temperature, surface gravity, composition, and any optional physics. A single function, \texttt{run\_model}, then selects the appropriate workflow, such as the dense-helium treatment for cool DBs (Section~\ref{sec:db}). It computes the atmosphere from a cold start and writes the emergent spectrum, the atmospheric structure, any NLTE level populations to a new output directory. It also writes a record of the configuration, the physics selected, and convergence checks.

Typical single-threaded runtimes on a laptop are listed in Table~\ref{tab:modules}. LTE models of DA, DB, DAB, and most DZ atmospheres take minutes to tens of minutes. NLTE models of DO/DAO and PG~1159 stars, NLTE trace metals in hot DAs, and metal- and carbon-dominated D6 and warm DQ atmospheres take one to several hours. Because each model is independent and runs on only one core, grids can be computed in parallel by running many models at once.

The code is accompanied by a test suite of more than 1400 unit and component tests, together with fixed-atmosphere spectral regressions and end-to-end cold-start calculations for each module, which run automatically after a pull request. Installation instructions, worked examples for each spectral type, and descriptions of the available options, limitations, and test suites, are provided in the documentation at \url{https://github.com/kareemelbadry/OpenWD}.

\section{Discussion and Conclusions}
\label{sec:discussion}

\subsection{Origin, Philosophy, and Outlook}

The idea for \textsc{OpenWD} grew out of the EuroWD 2026 conference, where the lack of a general-purpose, public WD atmosphere code was actively discussed. While public grids of WD spectra support many applications, the limited access to the underlying codes has historically made it difficult (or impossible) to calculate new models or change the underlying physics. 
\textsc{OpenWD} brings atmosphere calculations for diverse classes of WDs to a single, open-source platform that researchers can test and extend for new scientific questions. While we supply a few grids, users can calculate spectra for compositions beyond existing grids. 

Perhaps most importantly, \textsc{OpenWD} makes it possible to systematically vary uncertain physical ingredients in models. Several past works have compared parameters inferred with different closed-source codes for the same object \citep[e.g.][]{Williams2024}, revealing systematic differences. But these differences are generally the result of {\it many} different physical and numerical choices, making it impractical to determine the effects of individual parameters. In an open-source code, each parameter and numerical choice can be varied in a controlled way.

\textsc{OpenWD} can currently deliver usable models across a wide range of physical parameters and compositions. For some physically and computationally challenging classes of WDs, such as PG 1159 stars, cool DZs, and WDs with strong magnetic fields, the code may not yet be state-of-the-art (see Section~\ref{sec:caveats}).\footnote{It is, however, likely the best publicly available code that can model any of these classes of objects.} Our hope is that \textsc{OpenWD} will continue to evolve as a one-stop shop serving the WD community, and eventually offer state-of-the-art modules for most or all classes of WDs. The best opportunity for \textsc{OpenWD} to grow is through contributions from its users. New atomic data, physical models, and comparisons with observations or with existing codes can extend the code's capabilities and reveal its limitations. We encourage users to make their input files, code modifications, and numerical settings available on the \textsc{OpenWD} GitHub alongside published results, so that others can reproduce their calculations.

\subsection{Predicting vs. fitting}
\textsc{OpenWD} is a code for predicting the atmosphere structure and spectrum of a WD with a given set of atmospheric parameters and abundances. This is distinct from the problem of fitting observed spectra to obtain their parameters. To fit observed spectra with \textsc{OpenWD}, the user should first generate a grid of model spectra spanning the range of atmospheric parameters and abundances of interest, and then interpolate on this grid when fitting observed spectra. Standard optimization or MCMC methods can then be used for fitting. 

\subsection{Caveats}
\label{sec:caveats}
We highlight some caveats of \textsc{OpenWD} below. 

\begin{itemize}
    \item \textit{One-dimensional structures and mixing-length convection.} All models are plane-parallel and static, and convection is treated with local ML2 theory. Three-dimensional simulations show that convective overshoot can alter the upper atmosphere temperature structure. The most important consequences are for the Balmer line profiles of cool DA stars \citep[e.g.][]{Tremblay2013}. The default 1D models in \textsc{OpenWD} match other 1D codes but do not reproduce the cores of observed Balmer lines (especially H$\alpha$) well at $T_{\rm eff} \lesssim 10$\,kK. \textsc{OpenWD} includes a 3D line-profile mode (Section~\ref{sec:da}) which significantly reduces these residuals by applying a mean-3D temperature correction from \citet{Tremblay2013}. Limitations of this correction are discussed in Appendix~\ref{app:da_3d}.

    \item \textit{Trace-metal approximations.} In the DZ module, metals contribute electrons and opacity but are not included in the pressure, density, and thermodynamic derivatives. This treatment is appropriate only while metals  remain minor constituents. In hot DA/DAO WDs and sdBs, NLTE metals are solved on a fixed H/He host and do not enter its energy balance, so metal blanketing of the temperature structure is neglected.

    \item \textit{Line broadening in dense helium.} Unified profiles for metals perturbed by helium are calculated for only a few strong lines (e.g.\ Mg~I, Mg~II, and Ca~I and II); most other lines use impact approximations. \textsc{OpenWD} currently performs ``OK'' for cool DZs (Figure~\ref{fig:dz_cool_validation}), but there is room for improvement. 

    \item \textit{Simplified NLTE structures for hot stars.} The DO/DAO module uses restricted H and He model atoms and takes the electron density from the LTE equation of state, without feedback from the NLTE ionization. PG~1159 models are converged to looser tolerances than the other modules. sdB models use LTE atmosphere structure, with NLTE populations modeled only for spectral synthesis; this is likely to become inaccurate above $\sim 40,000$\,K. 

    \item \textit{Simplified magnetic transfer.} The DAH comparisons use scalar Stokes-$I$ synthesis on a nonmagnetic structure, with approximate Stark kernels that do not describe simultaneous Stark and Zeeman perturbations (an optional H$\alpha$ kernel includes the motional Stark effect). Only hydrogen is treated; magnetic helium and metal-line atmospheres are not yet supported.

    \item \textit{Limited validation.} Each module has been tested against a modest number of stars and/or reference grids, always at published parameters that were themselves derived with other codes. Agreement therefore demonstrates consistency with earlier analyses more than independent accuracy, and performance outside the parameter ranges covered by our tests is uncertain.

\end{itemize}

\subsection{AI use}
Essentially every line of \textsc{OpenWD} was written by a large language model (LLM): at various points in development, we used OpenAI's GPT Sol (5.6, 6.1) and Astra (6.0) models, and Anthropic's Opus (5.0, 5.5) model. Significant human intervention was still required: over the course of development, we exchanged approximately 5000 messages\footnote{Not all of them were polite.} with these models. Most of the text of this manuscript was written by the authors, but LLMs were used to draft descriptions of some boilerplate material (e.g. atomic data).  
The \textsc{OpenWD} GitHub repository includes a guide for using \textsc{OpenWD} with an AI agent to run models, inspect their outputs, and add new modules. 

\subsection{Future development}
\textsc{OpenWD} remains in development by the authors, and we encourage community members to contribute by raising a GitHub issue, submitting a pull request, or developing their own branches of the repository. Modules which either do not yet exist or do not yet perform reliably include DAHe WDs, cool DQs, and accreting objects such as CVs; these could all be developed in the future. \textsc{OpenWD} is guaranteed to contain bugs, which will become apparent as it is tested on new problems. 

LLMs provide an efficient mechanism to interact with and edit \textsc{OpenWD}, as they can understand the code's structure and make modifications quickly. We provide a ``for the agents'' guide distributed with the package, which contains various implementation details humans may not wish to interact with directly.

The modular framework of \textsc{OpenWD} allows users to modify the code, such as adding species and physical treatments as new observations require. For example, the atmosphere of HS~0209+0832 shows signs of accretion from a candidate second-generation planet \citep{Williams2026}. Following the detection of Nb~III and Nb~IV in its spectrum, we added niobium to the code (Table~\ref{tab:line_lists}). Users can similarly add other species when the atomic data are available, test alternative opacities, and share these extensions with the community.

Calculating an atmosphere with \textsc{OpenWD} currently takes minutes to several hours, depending on the model. Faster calculations would make larger grids and spectral fitting easier. Possible improvements include reusing converged atmospheres as starting points (``warm starts''), precomputed tables of the EOS and continuum opacities, algorithmic improvements to the solver, or restructuring the code to run on GPUs \citep[e.g.][]{Ting2026}. These changes could reduce the computational cost while preserving the physics and numerical accuracy.

\section*{acknowledgments}
We thank the organizers and participants of EuroWD 2026 for the lively discussions that motivated \textsc{OpenWD}, which began at that meeting. We are particularly grateful to Xander Byrne for initiating these discussions. 

We thank Detlev Koester, Boris Gänsicke, JJ Hermes, Nadia Zakamska, Mukremin Kilic, Pier-Emmanuel Tremblay, Siyi Xu, Jay Farihi, Aakash Bhat, Amy Bonsor, and Soumyadeep Bhattacharjee for helpful comments and discussions.

We are indebted to the researchers who have developed WD atmosphere and spectral models over many decades. This work would not have been possible without their calculations, published methods, and publicly available model grids  and atomic data. We are particularly grateful to those who have maintained and shared the Montreal, Kiel, Warwick, and Tübingen models and associated resources. OpenWD builds extensively on this collective body of work.

This work was supported by NSF grant AST-2508988 and Scialog grant \#SA-LSST-2024-084a, funded by the Research Corporation for Science Advancement and the Heising-Simons Foundation.
C.S. acknowledges support from the Department of Energy Computational Science Graduate Fellowship under Award Number DE-SC0026073.
\newpage

\newpage
\bibliography{manuscript}
\bibliographystyle{mnras}

\appendix

\section{Unified profiles of the Lyman lines}
\label{app:lyman_unified}

This appendix describes the unified H--H and H--H$^+$ profiles of Ly$\alpha$--Ly$\gamma$ used in the DA module at $T_{\rm eff}>13{,}000\,$K (Section~\ref{sec:da}).

\subsection{General expression for the spectrum in an adiabatic representation}

The theory of spectral line shapes, especially the unified approach of \citet{Allard1999}, makes possible accurate models of stellar spectra that account both for the centers of spectral lines and for their extreme wings in one consistent treatment. A unified treatment of the shape of pressure-broadened absorption lines from near resonance to the far wing is obtained using an autocorrelation formalism. This treatment includes the finite duration of collisions, because the impact approximation, which assumes that collisions occur instantaneously, causes the Lorentz theory to fail not far from the line center.

The spectrum $I(\Delta\omega)$ can be written as the Fourier transform (FT) of the dipole autocorrelation function $\Phi(s)$,
\begin{equation}
I(\Delta\omega)=\frac{1}{\pi}\,{\rm Re}\int_0^{+\infty}\Phi(s)\,e^{-i\Delta\omega s}\,{\rm d}s,
\label{eq:lyman_spectrum}
\end{equation}
where $s$ is time. The FT in Equation~\ref{eq:lyman_spectrum} is taken such that $I(\Delta\omega)$ is normalized to unity when integrated over all frequencies, and $\Delta\omega$ is measured relative to the unperturbed line. Here the correlation function $\Phi$ is not for a single isolated atom, but for an ensemble of sources, each experiencing a different microscopic environment with a different temporal history during the radiative process. The theory of spectral line shapes allows us to compute the function
\begin{equation}
\Phi(s)=e^{-n_p g(s)},
\label{eq:lyman_phi}
\end{equation}
in which the density of perturbers $n_p$ is expressed explicitly, and the function $g(s)$ depends only on single collisions. Complete details and the derivation of the theory are given by \citet{Allard1999}.

The decay of the autocorrelation function $\Phi(s)$ with time leads to atomic line broadening. It depends on the density of perturbing atoms $n_p$ and on their interaction with the radiating atom. In principle, a spectrum can be calculated in this way for any neutral atom, given the temperature, density, and composition of the gas in which it is found. In radiative collision transitions, it is the difference potential $\Delta V(R)$ between the final and initial states that determines the frequency and energy of the photon emitted or absorbed. The potentials and radiative dipole transition moments are input data, which are now known with high accuracy from ab initio calculations.

\subsection{Opacity tables}

For the implementation of unified line profiles perturbed by H, H$^+$, He, or H$_2$ in atmosphere codes, the line opacity is calculated by splitting the profile into a core component, described with a Lorentzian profile, and the line wings, computed using an expansion of the autocorrelation function in powers of density.

When $n_p$ is high, the spectrum is evaluated by computing the FT in Equation~\ref{eq:lyman_spectrum}. The real part of $n_p g(s)$ damps $\Phi(s)$ at large $s$, but this calculation is not feasible at low density because of the very slow decrease of the autocorrelation function. An alternative is to use the expansion of the spectrum $I(\Delta\omega)$ in powers of the density described by \citet{Royer1971}. This method gives the same results as the FT of the general autocorrelation function (Equation~\ref{eq:lyman_spectrum} without a density expansion) at higher densities, and has the advantage of including multiperturber effects at very low density, where the general calculation is not feasible. The impact approximation determines the asymptotic behavior of the unified line-shape correlation function. In this way, the results are applicable to line profile and opacity evaluation for the same perturbers at any layer of a photosphere or planetary atmosphere.

We use the density expansion described in Section~3.3 of \citet{Allard2019}. When the expansion is stopped at first order, it is equivalent to the one-perturber approximation. In the Lyman tables used here, the expansion is stopped at second order.

\subsection{Potentials and dipole moments}

The adiabatic interaction of a neutral hydrogen atom with a proton or with another neutral hydrogen atom is described by the potential energies $V_e(R)$ of each electronic state of the H$_2^+$ or H$_2$ molecule. Our calculations are based on accurate theoretical H$_2^+$ and H$_2$ molecular potentials: those of \citet{Madsen1971} for H--H$^+$ collisions, and those of \citet{Detmer1998} and P.~Schmelcher (2000, private communication) for H--H collisions. The dipole transition moments of H$_2^+$ and H$_2$ were calculated by \citet{Ramaker1972} and \citet{Spielfiedel2003}, respectively. The temperature dependence of the resulting Ly$\alpha$ wings in cool hydrogen-rich WD atmospheres is discussed by \citet{Allard2004}.

\section{One- and three-dimensional Balmer profiles of cool DAs}
\label{app:da_3d}

Here we describe the optional 3D line-profile mode (Section~\ref{sec:3D_line_profiles}) and the tests against observed spectra that motivated it.

\subsection{Motivation}

\begin{figure*}[p]
    \centering
    \includegraphics[width=0.98\textwidth,height=0.9\textheight,keepaspectratio]{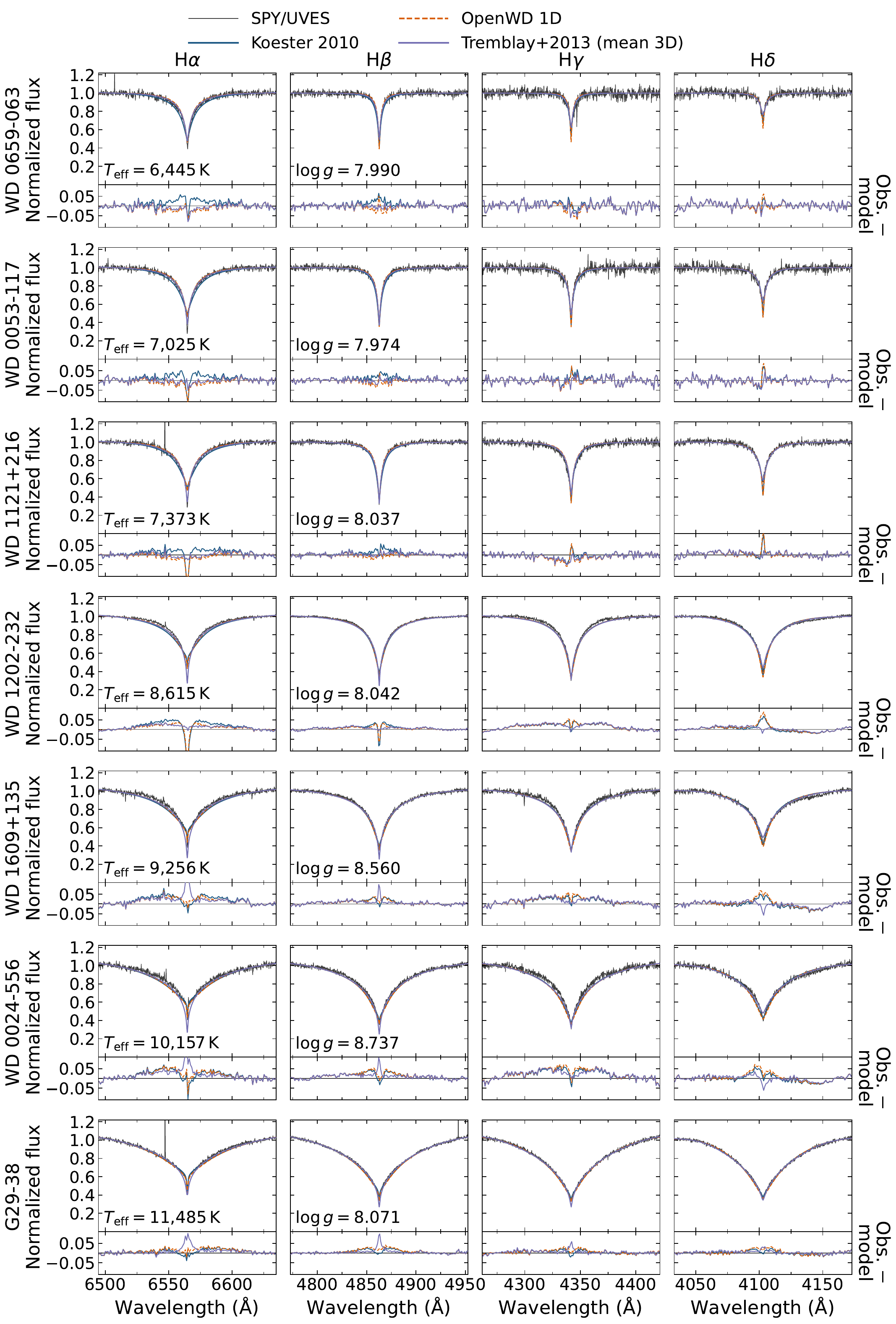}
    \caption{Locally normalized Balmer profiles of seven SPY DAs (gray), compared with the \citet{Koester2010} grid (blue), the default 1D \textsc{OpenWD} models (orange dashed) and the mean-3D spectra of \citet{Tremblay2013} (purple), all at the fixed parameters labeled in each row. The narrow panel below each row shows residuals in 1\,\AA{} bins. Below about 7500\,K the Koester wings are too broad; below 9000\,K the 1D \textsc{OpenWD} H$\alpha$ and H$\beta$ cores are too shallow; above 9000\,K the mean-3D H$\alpha$ and H$\beta$ cores are too deep.}
    \label{fig:da_3d_profiles}
\end{figure*}

Comparison of 1D \textsc{OpenWD} models to data and to the 1D \citet{Koester2010} models revealed that the predicted Balmer profiles match those of other 1D codes well over a wide temperature range, and that they reproduce observations reasonably well for $T_{\rm eff}\gtrsim10{,}000\,$K. However, at lower temperatures, the models do not accurately reproduce observations, especially in the narrow line cores and inner wings of H$\alpha$ and H$\beta$. This is illustrated in Figure~\ref{fig:da_3d_profiles}, which compares observed Balmer line profiles of several DAs from the SPY survey to 1D \textsc{OpenWD} models (orange dashed) and \citet{Koester2010} models (blue).

3D radiation-hydrodynamic calculations show that convective overshoot changes the temperature structure of the upper atmosphere, and thus the Balmer profiles, of cool DAs \citep{Tremblay2013a,Tremblay2013}. The purple lines in  Figure~\ref{fig:da_3d_profiles} show models based on the mean-3D calculations of \citet{Tremblay2013}, which account for these effects. At $T_{\rm eff} \lesssim 9000$\,K, the 3D models fit the observed line profiles significantly better than the 1D models. However, they fit less well at higher temperatures, predicting line cores that are too broad and deep. This suggests the need for a switch near 9000\,K between the behavior of 1D and 3D models.

\subsection{Implementation}

We digitized the 3D minus 1D temperature difference, $\Delta T(\tau_{\rm R})$, for the twelve $\log g=8$ models of \citet[][their Figure~7]{Tremblay2013a}, which span $6000$--$13000\,$K over $-4\leq\log\tau_{\rm R}\leq0.5$. \textsc{OpenWD} interpolates $\Delta T$ linearly in $T_{\rm eff}$ and in $\log\tau_{\rm R}$, and holds it at its edge values outside the tabulated depths. Below $9000\,$K, the correction is applied at all depths. At higher $T_{\rm eff}$, it is multiplied by a logistic weight in $\log\tau_{\rm R}$, centered at $\tau_{\rm R}=10^{-2}$ with a width of $0.15\,$dex. This smoothly suppresses the correction in the uppermost atmosphere. The same $\Delta T$ is used for $|\log g-8|\leq0.75$; outside this range, and outside the tabulated $T_{\rm eff}$, the code falls back to the 1D spectrum. 

The thus-predicted temperature correction is added to the converged 1D model. We then integrate ${\rm d}P/{\rm d}\tau_{\rm R}=g/\kappa_{\rm R}$ with the corrected temperature profile, where $\kappa_{\rm R}$ is the continuum Rosseland mean opacity, and recompute the populations from the EOS. The turbulent pressure of the 3D models is not included. %
After this integration, \textsc{OpenWD} reproduces the H$\alpha$ cores of the public mean-3D spectra of \citet{Tremblay2013} closely. The atmosphere returned in the 3D line profile mode remains the converged 1D structure; only the emergent spectrum is affected by the temperature correction.

\subsection{Comparison with SPY spectra}

\begin{figure*}[p]
    \centering
    \includegraphics[width=0.98\textwidth,height=0.9\textheight,keepaspectratio]{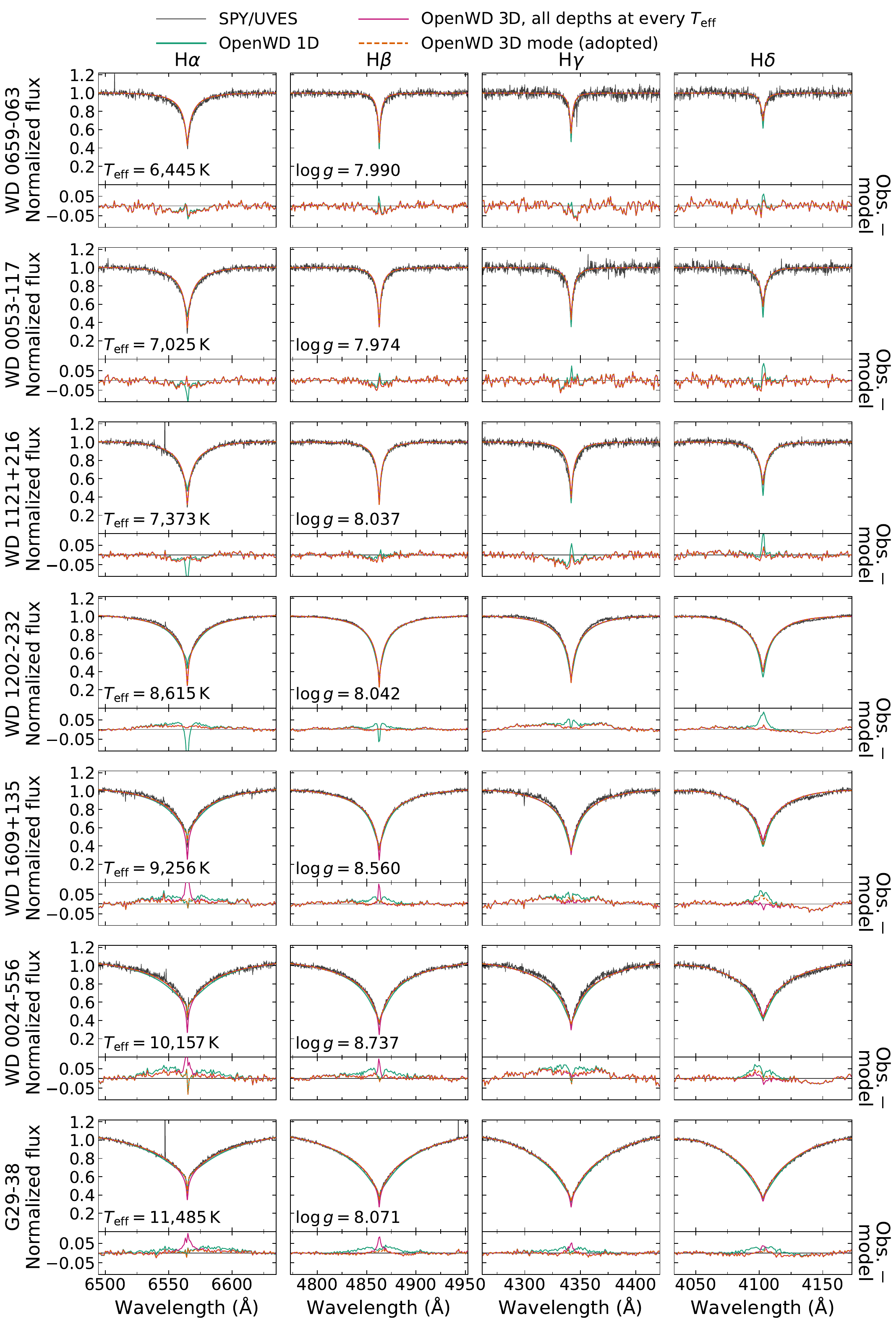}
    \caption{Similar to Figure~\ref{fig:da_3d_profiles}, but comparing three \textsc{OpenWD} calculations on the same converged 1D structures: the default 1D spectra (green), the 3D line-profile mode as adopted (orange dashed), and the same mode without the change of treatment at 9000\,K, i.e.\ with the mean-3D temperature correction applied at all depths at every $T_{\rm eff}$ (magenta). Below 9000\,K the last two curves are identical. Above 9000\,K, the full correction makes the H$\alpha$ and H$\beta$ cores too deep, as do the public mean-3D spectra (Figure~\ref{fig:da_3d_profiles}). Restricting the correction to $\tau_{\rm R}\geq10^{-2}$ keeps the improvement in the inner wings without deepening the cores.}
    \label{fig:da_3d_switch}
\end{figure*}

We tested the 3D line profile mode on 13 DAs with SPY UVES spectra. 
The parameters are held fixed at literature values. Eight stars use the parameters from \citet{KoesterEtAl2009} ($7229$--$11{,}485\,$K). For the five coolest ($6445$--$7630$\,K), whose spectroscopic surface gravities from \citet{KoesterEtAl2009} are $\log g\approx7.0$--$7.4$ and likely unreliable, we instead use photometric parameters based on Gaia parallaxes from \citet{OBrien2024} (WD~0659$-$063, WD~1121+216, and WD~2207+142) and \citet{Kilic2026} (WD~0053$-$117 and WD~1625+093). For each line we compute the rms difference between the normalized model and observed fluxes in three windows: the core ($|\Delta\lambda|<5,$\AA), the inner wings (5--30,\AA), and the outer wings (30,\AA{} to the edge of the 70--90,\AA{} fitting window). We average each line and window over the stars in a group, then over H$\alpha$--H$\delta$, then over the three windows. H$\gamma$ and H$\delta$ of WD~1356-233 and WD~1418-088 are excluded because of artifacts in the blue-arm spectra. Table~\ref{tab:da_3d_rms} summarizes the results, and Figure~\ref{fig:da_3d_switch} compares the \textsc{OpenWD} 3D mode with and without the switch at 9000\,K.

\begin{table}
\centering
\caption{Mean rms residual ($\times10^3$, in normalized flux) of the H$\alpha$--H$\delta$ profiles of SPY DAs at fixed published parameters.}
\label{tab:da_3d_rms}
 \begin{tabular}{lccccc}
\toprule
$T_{\rm eff}$ (K) & $N$ & Koester & \textsc{OpenWD} 1D & mean-3D grid & \textsc{OpenWD} 3D mode \\
\midrule
6445--7630$^a$ & 5 & 56.3 & 55.5 & 50.6 & 52.7 \\
7229--8615 & 3 & 55.4 & 55.3 & 47.7 & 48.3 \\
9256--11{,}485 & 5 & 32.8 & 35.5 & 38.4 & 29.5 \\
All & 13 & 47.4 & 48.1 & 45.6 & 43.2 \\
\bottomrule
\end{tabular}
\\[2pt]
\raggedright\footnotesize Koester: public grid of \citet{Koester2010}. Mean-3D grid: public spectra of \citet{Tremblay2013}. Both are interpolated to the same parameters. $^a$Photometric parameters from \citet{OBrien2024} and \citet{Kilic2026}.
\end{table}

Below $9000\,$K, applying the correction at all depths deepens the H$\alpha$ and H$\beta$ cores and removes most of the 1D core residual. Above $9000\,$K, the same correction makes the H$\alpha$ and H$\beta$ cores deeper than observed, as \citet{Tremblay2013} also found. This suggests that the ``problem'' is in the mean-3D upper layers, or in physics missing from both calculations.

The depth at which the line cores form varies with $T_{\rm eff}$. In a $10{,}700\,$K model, H$\alpha$ within 3\,\AA{} of line center forms at $-5.0\lesssim\log\tau_{\rm R}\lesssim-2.4$, where $\Delta T$ ranges from $-1000$ to $-300\,$K. In a $7000\,$K model, H$\alpha$ at 1--3\,\AA{} from line center forms at $-1.8\lesssim\log\tau_{\rm R}\lesssim-1.3$, where $\Delta T\approx0$, and only the line center forms high enough ($\log\tau_{\rm R}\approx-3.7$) to see the upper-layer cooling.  %
We found no physical criterion that cleanly selects between the two treatments, so the switch is empirical. It yields line profiles that better match observations -- which is desirable when the goal is to fit observed spectra -- but it likely masks shortcomings in both the 1D and 3D models.

\subsection{Flux conservation}

The 3D-corrected structure is not strictly in radiative equilibrium. At $6000\,$K, with the correction applied at all depths, the bolometric flux is 2.5\% below $\sigma T_{\rm eff}^4$. The UV flux also falls significantly relative to the 1D model: the predicted GALEX FUV and NUV fluxes fall by factors of 0.10 and 0.77 (although the UV flux is in any case small at $6000\,$K). The mean-3D spectra of \citet{Tremblay2013} show the same behavior relative to their 1D models; a spatially and temporally averaged 3D structure need not be in radiative equilibrium under 1D transfer. We therefore recommend the 3D mode only for analysis of normalized line profiles.

\end{document}